\documentclass[11pt,a4paper]{article}
\usepackage[a4paper,hmargin=21.5mm,vmargin=20mm,footskip=11mm]{geometry}
\usepackage{setspace}
\usepackage{microtype,xcolor,caption}
\definecolor{refblue}{HTML}{174E96}
\AddToHook{env/table/begin}{\setstretch{1}}
\AtBeginDocument{%
  \setlength{\heavyrulewidth}{.4pt}%
  \setlength{\lightrulewidth}{.4pt}%
  \setlength{\cmidrulewidth}{.35pt}}


\usepackage{amsmath,amssymb,amsthm,bm,booktabs,longtable,array,enumitem}
\usepackage[authoryear,round]{natbib}
\setcitestyle{authoryear,round,aysep={,},yysep={,}}
\usepackage{graphicx,placeins,needspace,float}
\usepackage[colorlinks=true,linkcolor=refblue,citecolor=refblue,urlcolor=refblue,bookmarksnumbered]{hyperref}
\newcommand{\tr}{\operatorname{tr}}
\newcommand{\diag}{\operatorname{diag}}
\newcommand{\papertitle}{A covariance-weighted F-type test for the high-dimensional two-sample Behrens--Fisher problem}
\newtheorem{theorem}{Theorem}

\newtheorem{corollary}[theorem]{Corollary}
\setlist{nosep,leftmargin=*}
\makeatletter
\renewcommand{\@maketitle}{%
  \begin{center}
    {\LARGE\bfseries\@title\par}
    \vspace{.8\baselineskip}
    {\large\@author\par}
    \vspace{.3\baselineskip}
    {\small\@date\par}
  \end{center}
  \vspace{.5\baselineskip}}
\makeatother
\author{Pengfei Wang\\[3pt]\normalfont\small National Institute of Education, Nanyang Technological University, Singapore}
\date{1 December 2026}

\usepackage{tikz}
\title{\papertitle}
\hypersetup{pdfauthor={Pengfei Wang},pdftitle={A covariance-weighted F-type test for the high-dimensional two-sample Behrens-Fisher problem}}
\begin{document}
\maketitle
\begin{abstract}
We propose a covariance-weighted F-type test for equality of two
high-dimensional mean vectors when the covariance matrices may differ.
We estimate a ridge weight from within-group contrasts and use it in both
the numerator and the denominator. Under the Gaussian null hypothesis,
conditional on the training contrasts, the two quadratic forms are
independent weighted sums of chi-square variables. We give a finite-sample
bound on the tail probability error of the three-cumulant approximation
with known moments and establish asymptotic size for the fitted test
under a diffuse spectrum or a strong common spike. In the common-spike
model, weighting improves local power when a positive limiting fraction
of the squared signal lies outside the spike direction. The original F
test has greater power for sufficiently large shifts along the spike.
Across 81 common-spike simulation settings, mean size-adjusted power was
60.60\% for the weighted test and 27.78\% for the original test. In
random partitions of patient gene expression profiles, a combination
of the two tests attained 45.0\% power for an imposed shift along the
first patient principal component and 80.1\% along the observed
patient--control mean difference, at 5\% empirical size.
\end{abstract}
{\small\noindent\textbf{Keywords.} Behrens--Fisher problem, covariance weighting, high-dimensional means, normal-reference test, three-cumulant approximation.\par}
\section{Introduction}\label{sec:intro}
In gene expression studies, each subject may contribute measurements on
thousands of genes, while each study group contains only a few dozen
subjects. Similar disparities between the dimension $p$ and the sample
size $n$ arise when measurements are taken at many locations in an image
\citep{ChenQin2010,LopesJacobWainwright2011}. Even when the two population means
are equal, sampling variation across the $p$ coordinates can produce a
large distance between the sample means. Correlation among coordinates
determines how much of that variation is concentrated in a few directions.

In the whole-blood RNA-sequencing study of \citet{Thair2021},
62 patients hospitalized with COVID-19 and 24 healthy controls each
provided one expression profile. The count matrix (GSE152641),
distributed with \texttt{HDNRA} \citep{Wang2026HDNRA}, contains
20,460 genes, of which 15,149 pass the expression filter in
Section~\ref{sec:data}. We ask whether the two groups have the same mean
log-expression profile. Both individual gene variances and correlations
between genes may differ between patients and controls. Comparing the
two means under these conditions gives the high-dimensional two-sample
Behrens--Fisher problem \citep{Zhang2021BF}.

Let the two samples be independent. Within group $i$, suppose that
\begin{equation}\label{eq:samples}
 y_{i1},\ldots,y_{in_i}\in\mathbb R^p\ \text{are i.i.d.},\qquad
 E(y_{ij})=\mu_i,\quad \operatorname{Cov}(y_{ij})=\Sigma_i,
 \qquad i=1,2 .
\end{equation}
We wish to test
\begin{equation}\label{eq:mean-null}
 H_0:\mu_1=\mu_2 \qquad\text{versus}\qquad H_1:\mu_1\ne\mu_2 .
\end{equation}
Let $\delta=\mu_1-\mu_2$ and $\bar d=\bar y_1-\bar y_2$, where
$\bar y_i$ and $\widehat\Sigma_i$ denote the sample mean and unbiased
sample covariance in group $i$. Write $n=n_1+n_2$, $c_n=n_1n_2/n$ and
$(a_1,a_2)=(n_2,n_1)/n$. Then
$\operatorname{Cov}(\sqrt{c_n}\,\bar d)=\Omega=a_1\Sigma_1+a_2\Sigma_2$.
For a common population covariance, Hotelling's $T^2$ uses the pooled
within-group covariance estimate \citep{Hotelling1931}. With separate
covariance estimates, the corresponding Wald-type statistic
\citep{James1954,Yao1965} is
\begin{equation}\label{eq:wald}
 c_n\bar d^\top\widehat\Omega^{-1}\bar d,\qquad
 \widehat\Omega=a_1\widehat\Sigma_1+a_2\widehat\Sigma_2 .
\end{equation}
Since $\operatorname{rank}(\widehat\Omega)\le n-2$,
\eqref{eq:wald} is undefined for $p>n-2$.

One way to retain covariance standardization in high dimensions is to
replace the inverse in \eqref{eq:wald} by a diagonal or regularized
inverse. The diagonal test of \citet{SrivastavaKatayamaKano2013}
standardizes each coordinate of the mean difference by its estimated
standard error. Ridge tests add a positive multiple of the identity
to the sample covariance matrix before inversion
\citep{Chen2011RHT,Li2020RHT}. When the mean difference is sparse,
\citet{CaiLiuXia2014} base their test on the largest absolute standardized
coordinate after a precision-matrix transformation. Other approaches
include factor adjustment when a few latent variables account for much of
the covariance \citep{MaLanWang2015}, scale-invariant tests for unequal
covariances \citep{FengZouWangZhu2015}, and random projection before
multivariate testing \citep{LopesJacobWainwright2011}. For a survey of high-dimensional
mean tests, see \citet{Huang2022Overview}.

An alternative to estimating an inverse covariance matrix is to use
the squared Euclidean distance between the sample means
\citep{Dempster1958,BaiSaranadasa1996}. Put $T_{n,p}=c_n\|\bar d\|^2$.
Its null expectation is $\tr(\Omega)$, for which $\tr(\widehat\Omega)$
is unbiased. For example, when each coordinate has unit variance in
both groups, $E_0\|\bar d\|^2=p(1/n_1+1/n_2)$, regardless of the
correlations among coordinates. Two tests for unequal covariances use this estimate in
different ways. The unstandardized statistic of \citet{ChenQin2010}
and the F-type statistic of \citet{Zhu2024F} satisfy, respectively,
\begin{align}
 c_n U_{\rm CQ}&=T_{n,p}-\tr(\widehat\Omega),\qquad
 E(U_{\rm CQ})=\|\delta\|^2, \label{eq:distance-cq}\\
 F_{n,p}&=T_{n,p}/\tr(\widehat\Omega). \label{eq:ordinary-F}
\end{align}
The normal approximation of \citet{ChenQin2010} permits arbitrary relative
growth of $p$ and $n$ under a trace condition. For a common covariance
$\Sigma$, this condition reduces to
$\tr(\Sigma^4)/\{\tr(\Sigma^2)\}^2\to0$. For a covariance with
eigenvalues $(\beta+\gamma p,\beta,\ldots,\beta)$, $\beta,\gamma>0$,
this ratio tends to one.

The normal-reference approach accounts for such spectral effects in
the choice of critical value. Under Gaussian sampling and $H_0$,
$T_{n,p}\overset d=\sum_{j=1}^p\lambda_j Z_j^2$, where $\lambda_j$
are the eigenvalues of $\Omega$ and the $Z_j$ are independent standard
normals. \citet{ZhangGuo2020} studied this distance under a common
covariance. For unequal covariances, \citet{Zhang2021BF} match the
first two cumulants of the mixture, and \citet{ZhangZhu2022CQ} match
three cumulants of the Gaussian reference for the centered statistic
in \eqref{eq:distance-cq}. Approximate randomization \citep{WangXu2022}
and a weighted bootstrap \citep{ChenShiYanZhang2026} give further
calibrations for the Chen--Qin statistic. For \eqref{eq:ordinary-F},
\citet{Zhu2024F} use the independence of its numerator and denominator
under Gaussian sampling and $H_0$. Separate Welch--Satterthwaite
fits to these components give an ordinary F reference distribution
\citep{Satterthwaite1946,Welch1947}.

The reference distribution determines the critical value. The Euclidean
distance also determines which alternatives the test can detect. For the
numerator of \eqref{eq:ordinary-F}, Gaussian sampling gives
\[
 E_\delta(T_{n,p})-E_0(T_{n,p})=c_n\|\delta\|^2,\qquad
 \operatorname{Var}_0(T_{n,p})=2\sum_{j=1}^p\lambda_j^2 .
\]
If the means agree along the leading eigenvector, the corresponding
eigenvalue contributes to the null variance although that direction
carries no signal. Downweighting it can improve power. The same weight
can reduce power when the shift lies along that eigenvector.
\citet{AoshimaYata2018} address strong spikes by estimating and
removing leading eigenstructure in a quadratic test.

We extend the F test of \citet{Zhu2024F} by weighting both quadratic
forms with the same estimated covariance weight.
We estimate a weight $A_W$ from one set of within-group residual
contrasts. In group $i$, let $V_i$ contain the remaining $r_i$
orthogonal contrasts as rows. Using all observations to estimate the
mean difference, we form the ratio
\phantomsection\label{sec:stat}
\begin{equation}\label{eq:F}
 F_W=F(A_W),\qquad F(A)=\frac{T(A)}{S(A)}
 =\frac{c_n\bar d^\top A\bar d}
        {\sum_{i=1}^{2}(a_i/r_i)\tr(AV_i^\top V_i)} .
\end{equation}
The weight attenuates directions of high variance in the training data.
Under the Gaussian null hypothesis, the sample mean difference, the training
contrasts and the reserved contrasts are mutually independent. This
follows from orthogonality within each group, a property also used in
Gaussian data decomposition \citep{Dharamshi2026Gaussian}. Conditional on
the training contrasts, the numerator and denominator therefore have
independent chi-square-type mixture distributions. We approximate each
distribution by matching three cumulants and estimate the required traces
from the reserved contrasts. Theorem~\ref{thm:bounded} establishes the
asymptotic level of the fitted test under two alternative sets of conditions.

Theorem~\ref{thm:spike} identifies two signal scales at which weighting
has different effects under a common covariance spike. The comparison
uses the same asymptotic size for both tests. For $c_n\|\delta\|^2$ of order $\sqrt p$, the limiting power
of $F_W$ depends on the fraction of squared signal perpendicular to
the spike, while $F_{n,p}$ has limiting power $\alpha$. For a shift
confined to the spike with $c_n\|\delta\|^2/p\to h_{\parallel}>0$, the original $F_{n,p}$ has limiting power above $\alpha$, whereas
the limiting power of $F_W$ is $\alpha$.

For calibration, Theorem~\ref{thm:ratio-tail} gives a finite-sample
bound on the error in the Gaussian null tail probability of the ratio
when its reference distribution is fitted with population moments. The bound holds at every cutoff and depends explicitly on the
spectral weights of the two conditional mixtures. With estimated moments,
the denominator and the critical value use the same contrasts.
Appendix~\ref{app:ratio-proof} bounds the resulting size error in terms
of the mean squared errors of five trace estimates. The simulations
compare calibrations at a common statistic and compare tests at
a common size, so that a change in the critical value can be
distinguished from a change in power due to the weight.

For studies without a prespecified signal direction, we recommend retaining
both the Euclidean and weighted distances. Section~\ref{sec:combined46}
combines the original F test with the weighted test evaluated in ten
prespecified subject orders. The construction allows arbitrary dependence
among valid component $p$-values \citep{Ruger1978,VovkWang2020}. Its accuracy with fitted reference
tails depends on the calibration of the individual tests. The patient-partition experiment in Section~\ref{sec:data} compares the
combined and individual tests at equal empirical size, with shifts along
the first patient principal component and along the observed
patient--control mean difference.

Section~\ref{sec:method} gives the construction, null distribution
and power of the test. Section~\ref{sec:sim} compares the sizes and
powers of the competing tests in four simulation studies.
Section~\ref{sec:data} returns to the whole-blood data, and
Section~\ref{sec:discussion} gives concluding remarks. Appendix~\ref{app:technical}
gives the trace estimators, proofs and extensions. Appendix~\ref{app:numerical} reports
additional calibration checks, comparisons and sensitivity analyses.

\section{Main results}\label{sec:method}
\subsection{Asymptotic null distribution}\label{sec:setting}
Let $Y_i$ be the $n_i\times p$ data matrix for group $i$, with rows
ordered independently of their values. For $n_i\ge13$, set
\begin{equation}\label{eq:alloc}
 r_{iT}=2\lfloor(n_i-1)/6\rfloor,\qquad r_i=n_i-1-r_{iT},\qquad
 U_i=H_{iT}^\top Y_i,\quad V_i=H_{iD}^\top Y_i .
\end{equation}
In the orthonormal real Fourier basis
$[n_i^{-1/2}\mathbf1_{n_i},H_{iT},H_{iD}]$, $H_{iT}$ contains the
first $r_{iT}/2$ nonconstant sine--cosine pairs and $H_{iD}$ the remaining
$r_i$ columns, including the alternating-sign column for even $n_i$.
The training contrasts $U_i$ determine $A_W$ and the reserved contrasts
$V_i$ enter $S(A_W)$ in \eqref{eq:F}.

Write $W_{iT}=U_i^\top U_i/r_{iT}$, $M=\sum_i a_iW_{iT}$ and
$\lambda=\tr(M)/p$. The squared coefficient of variation of the
eigenvalues of $\Omega$ is $\xi=p\tr(\Omega^2)/(\tr\Omega)^2-1$.
Estimating $\tr(\Omega^2)$ and $(\tr\Omega)^2$ from the training contrasts
by $\widehat Q_T$ and $\widehat T_{2,T}$, respectively, gives
$\hat\xi=p\widehat Q_T/\widehat T_{2,T}-1$ (Appendix~\ref{app:estimators}).
Putting $\hat\xi_+=\max(\hat\xi,0)$, define
\begin{equation}\label{eq:AW}
 \eta=\frac{\hat\xi_+}{1+\hat\xi_+},\qquad
 A_R=\lambda(M+\lambda I_p)^{-1},\qquad
 A_W=(1-\eta^2)I_p+\eta^2 A_R .
\end{equation}
An eigenvector of $M$ with eigenvalue $d$ receives weight
$1-\eta^2d/(d+\lambda)$. The weight equals one at $d=0$ and decreases
with $d$ when $\hat\xi>0$. If $\hat\xi\le0$, then $A_W=I_p$.
The numerator then agrees with that of $F_{n,p}$, while the two
denominators use $r_i$ and $n_i-1$ contrasts per group, respectively.

The choice $\lambda=\tr(M)/p$ expresses each training eigenvalue in
units of their mean and leaves $A_W$ unchanged if all measurements
are multiplied by the same nonzero constant. Near a spherical training spectrum,
$\eta^2=O(\hat\xi_+^2)$, so a small estimated dispersion changes the
identity weight only to second order. Allocating more contrasts to $M$
leaves fewer for estimating the reference moments. The Fourier pairs
give a reserved projection with constant diagonal $r_i/n_i$, used in
the trace correction in Appendix~\ref{app:estimators}. Section~\ref{sec:s-constraints}
compares the finite-sample consequences of these choices.

Under Gaussian sampling and $H_0$, orthogonality gives
$\sqrt{c_n}\,\bar d\sim N_p(0,\Omega)$ independently of the rows of
$V_i$, which are independent $N_p(0,\Sigma_i)$ vectors. These laws
hold conditionally on the order and on $U_1,U_2$. For any positive
semidefinite $A$ determined by the training contrasts, let
$\omega_j$ and $\omega_{ij}$ denote the eigenvalues of
$C=A^{1/2}\Omega A^{1/2}$ and $C_i=A^{1/2}\Sigma_iA^{1/2}$.
The conditional joint law is
\begin{equation}\label{prop:cond}
 \bigl(T(A),S(A)\bigr)\ \overset d=
 \left(\sum_{j=1}^{p}\omega_jZ_j^2,\;
       \sum_{i=1}^2\sum_{j=1}^{p}\frac{a_i\omega_{ij}}{r_i}X_{ij}^{\chi}\right),
\end{equation}
where $Z_j\sim N(0,1)$ and $X_{ij}^{\chi}\sim\chi^2_{r_i}$ are mutually
independent. Thus the two components are conditionally independent,
also for singular $C_i$. For non-Gaussian samples the right-hand
side of \eqref{prop:cond} defines the normal reference.

Put $\kappa_k=\tr(C^k)$ for $k=1,2,3$ and
$\tau_k=\sum_i a_i^k\tr(C_i^k)/r_i^{k-1}$ for $k=2,3$.
Additivity of cumulants \citep{Lancaster1954} gives the first three
reference cumulants as
\begin{equation}\label{eq:component-cumulants}
 (\kappa_1,\,2\kappa_2,\,8\kappa_3)\quad\text{for }T(A),\qquad
 (\kappa_1,\,2\tau_2,\,8\tau_3)\quad\text{for }S(A).
\end{equation}
For $A=I_p$, the skewness of the Gaussian null numerator is therefore
$\sqrt{8}\,\tr(\Omega^3)/\{\tr(\Omega^2)\}^{3/2}$. With one eigenvalue
of order $p$ and all others bounded, it tends to $\sqrt{8}$.

\par\noindent\begin{minipage}{\linewidth}
\pdfbookmark[3]{Conditions C1–C4}{main-assumptions}
\phantomsection\label{sec:assumptions}
Let $N=\min(n_1,n_2)$, $x_{ij}=y_{ij}-\mu_i$,
$N_\Omega=\{\tr(\Omega^2)\}^{1/2}$ and $D_\Omega=\|\Omega\|_{\rm op}$.
As $p,N\to\infty$, we consider two sets of conditions. The first describes a
diffuse covariance spectrum and the second a single common spike.

\begin{enumerate}[label=\textbf{C\arabic*.},ref=C\arabic*,leftmargin=2.65em,
  labelsep=.45em,align=left,itemsep=.35em]
\item\label{cond:diffuse}
$N_\Omega>0$, $D_\Omega/N_\Omega\to0$ and
$(\tr\Omega)^2/(pN_\Omega^2)\ge c$ for some $c>0$.
\item\label{cond:gausspert}
$x_{ij}=g_{ij}+e_{ij}$, where $g_{ij}$ and $e_{ij}$ are independent
centered vectors, $g_{ij}$ is Gaussian, and
$\max_i a_i E\|e_{ij}\|^2=o(N_\Omega)$. The pairs $(g_{ij},e_{ij})$
are i.i.d. within groups and independent across groups.
\item\label{cond:spike}
$\Sigma_i=\beta_i I_p+\gamma_i p uu^\top$ for a deterministic unit
vector $u$ and constants $\beta_i>0$, $\gamma_i\ge0$,
$\gamma_1+\gamma_2>0$. Furthermore,
$n_1/n\to\rho\in(0,1)$, $n/p\to0$ and $p/n^2\to0$.
\item\label{cond:spikebulk}
There exists a deterministic subspace $E\ni u$, with
$\dim E=1+k$, $k=o(\sqrt p)$. With $P_E$ denoting orthogonal projection
onto $E$, $P_{E^\perp}x_{ij}$ is Gaussian and independent of $P_E x_{ij}$.
For each group, $\{(u^\top x_{ij})^2/(\beta_i+\gamma_i p)\}$ is uniformly integrable.
\end{enumerate}
\end{minipage}\par

Under Condition~\ref{cond:diffuse}, the largest eigenvalue contributes a
vanishing fraction of $\tr(\Omega^2)$ through its square, and
$(\tr\Omega)^2/\tr(\Omega^2)\asymp p$.
Examples include bounded spectra with $\tr(\Omega^2)\ge c_0p$ and
the spectrum $(p^{1/3},1,\ldots,1)$. Gaussian samples satisfy Condition~\ref{cond:gausspert}
with $e_{ij}=0$. Conditions~\ref{cond:diffuse} and~\ref{cond:gausspert} allow arbitrary relative
growth of $p$ and $n$. Under Condition~\ref{cond:spike}, $n\ll p\ll n^2$ and the pooled
spike has strength $p\sum_i a_i\gamma_i$. Condition~\ref{cond:spikebulk} permits
non-Gaussian variation on $E$. Write
$\beta=\sum_i a_i\beta_i$ and $\gamma=\lim_n\sum_i a_i\gamma_i>0$.

Let $A=A_W$, $t=\tr(A\Omega)$, $q=\tr\{(A\Omega)^2\}$,
$z_{1-\alpha}=\Phi^{-1}(1-\alpha)$, and let $\widehat c_\alpha$ be the
$(1-\alpha)$ quantile of the fitted law in Section~\ref{sec:implementation}.
Here $\Phi$ is the standard normal distribution function and $p_W$ is the fitted
upper-tail probability in \eqref{eq:pval}. We write $\Rightarrow$ for convergence
in distribution and $\to_P$ for convergence in probability.

\begin{theorem}[Asymptotic null distribution]\label{thm:bounded}\label{thm:null}
Suppose $H_0$ holds and the contrasts are allocated as in \eqref{eq:alloc}.
Assume either \textup{(i)} Conditions~\ref{cond:diffuse} and~\ref{cond:gausspert}
or \textup{(ii)} Conditions~\ref{cond:spike} and~\ref{cond:spikebulk}.
Then, as $p,N\to\infty$, for every fixed $0<\alpha<1$,
\[
 \frac{t(F_W-1)}{\sqrt{2q}}\Rightarrow N(0,1),\qquad
 \frac{t(\widehat c_\alpha-1)}{\sqrt{2q}}\to_P z_{1-\alpha},
 \qquad \Pr(p_W\le\alpha)\to\alpha .
\]
\end{theorem}
In both regimes $S(A)/t\to_P1$ and $(S(A)-t)/\sqrt q\to_P0$.
In case (ii), downweighting $u$ gives $q/(\beta^2p)\to_P1$.

\subsection{Implementation of the proposed test}\label{sec:implementation}\label{sec:calibration}\label{sec:derand}
Approximate the two mixtures in \eqref{prop:cond} by independent
$R_k=\beta_{0k}+\beta_{1k}\chi^2_{d_k}$, $k=T,S$
\citep{Zhang2005,ZhangZhu2022CQ,ZhangZhu2022GLHT}. For a mixture with
cumulants $(m,2v,8m_3)$, moment matching requires
$\beta_0+\beta_1d=m$, $\beta_1^2d=v$, $\beta_1^3d=m_3$. Thus
\begin{equation}\label{eq:3c}
 (\beta_0,\beta_1,d)=
 \left(m-\frac{v^2}{m_3},\;\frac{m_3}{v},\;\frac{v^3}{m_3^2}\right),
 \qquad
 (m,v,m_3)=
 \begin{cases}
  (\kappa_1,\kappa_2,\kappa_3), & k=T,\\[1pt]
  (\kappa_1,\tau_2,\tau_3), & k=S .
 \end{cases}
\end{equation}
With this choice of $d$, the skewness $\sqrt{8/d}$ of the fitted
distribution equals the skewness of the corresponding mixture.

To estimate the parameters in \eqref{eq:3c}, form the reserved Gram matrices
$G_{ij}=V_iA_WV_j^\top$. For example,
$\|G_{12}\|_F^2/(r_1r_2)$ estimates $\tr(C_1C_2)$ in $\kappa_2$.
Appendix~\ref{app:estimators} gives all five trace estimates and the
bounds \eqref{eq:two-caps} for the estimated third traces. Substituting
$(\hat\kappa_1,\hat\kappa_2,\widetilde\kappa_3)$ for the numerator
and $(\hat\kappa_1,\hat\tau_2,\widetilde\tau_3)$ for the denominator
gives $\hat\beta_{0T},\hat\beta_{0S}\ge0$, $\hat d_T\ge1$ and
$\hat d_S\ge\min_i r_i$.

Write $r_*=\min_i r_i$. In both regimes of Theorem~\ref{thm:bounded},
the trace estimates satisfy
\[
 \frac{\hat\kappa_1}{t}\to_P1,\qquad
 \frac{\hat\kappa_2}{q}\to_P1,\qquad
 \frac{\hat\tau_2}{q}=O_P(r_*^{-1}),\qquad
 \frac{\widetilde\kappa_3}{q^{3/2}}\to_P0
\]
(Appendix~\ref{app:derand}). Hence the fitted numerator is asymptotically
normal on the scale $\sqrt{2q}$ and the fitted denominator has negligible
variance on that scale. These limits give the critical-value convergence
in Theorem~\ref{thm:bounded}.

Let $G_d$ denote the $\chi^2_d$ distribution function,
$\bar G_d=1-G_d$, and $f$ the observed value of $F_W$. The fitted upper tail is
\begin{equation}\label{eq:pval}
 p_W=\int_0^\infty \bar G_{\hat d_T}\!\left(
 \frac{f(\hat\beta_{0S}+\hat\beta_{1S}u)-\hat\beta_{0T}}{\hat\beta_{1T}}
 \right)\,dG_{\hat d_S}(u).
\end{equation}
Reject $H_0$ when $p_W\le\alpha$, equivalently when
$F_W\ge\widehat c_\alpha$, the fitted $(1-\alpha)$ quantile.
If both shifts vanish, the fitted ratio has an
$F_{\hat d_T,\hat d_S}$ distribution since the two means agree.
An undefined fit gives $p_W=1$ as specified in Appendix~\ref{app:estimators}.

A row permutation changes the Fourier contrasts and hence the weight.
For a single fit, fix the subject order independently of the measured
responses. For the combined test in Section~\ref{sec:combined46}, sort each
group by a persistent, globally unique subject identifier, retain this order for
the first fit, and use nine further within-group permutations generated
from a prespecified seed. The ten fits then reproduce exactly after a
row shuffle that preserves the subject identifiers.

\subsection{Asymptotic power of the proposed test}\label{sec:theory}\label{sec:spike-subspaces}
Let $s=\sqrt{c_n}\,\delta$ and $g=\sqrt{c_n}(\bar d-\delta)$.
Group translations preserve $A=A_W$, $S(A)$ and $\widehat c_\alpha$, while
\[
 T(A)=g^\top Ag+2s^\top Ag+s^\top As .
\]
Write $\mathcal P_W=\Pr(p_W\le\alpha)$ and
$\mathcal P_F=\Pr(F_{n,p}>c_{F,\alpha})$, where $c_{F,\alpha}$ is the
$(1-\alpha)$ quantile of the true null distribution of $F_{n,p}$.
Theorem~\ref{thm:bounded} thus puts the two tests at the same asymptotic size.
Section~\ref{sec:sim} also evaluates the original F test at its fitted critical value.

\begin{theorem}[Asymptotic power]\label{thm:spike}\label{thm:power}
Let $p,N\to\infty$, with deterministic shifts $s$ and fixed $0<\alpha<1$.
\begin{enumerate}[label=\textup{(\roman*)},leftmargin=2em]
\item Under Conditions~\ref{cond:diffuse} and~\ref{cond:gausspert},
\[
 \begin{aligned}
 s^\top A_Ws/\sqrt{2q}\to_P\kappa<\infty
   &\implies \mathcal P_W\to\Phi(\kappa-z_{1-\alpha}),\\
 \|s\|^2/\sqrt{2\tr(\Omega^2)}\to\kappa_I<\infty
   &\implies \mathcal P_F\to\Phi(\kappa_I-z_{1-\alpha}).
 \end{aligned}
\]
\item Under Conditions~\ref{cond:spike} and~\ref{cond:spikebulk}, if
$\|s\|^2/(\beta\sqrt{2p})\to\kappa<\infty$ and
$1-(u^\top s)^2/\|s\|^2\to\varpi$, then
\[
 (\mathcal P_W,\mathcal P_F)
       \to\bigl(\Phi(\kappa\varpi-z_{1-\alpha}),\,\alpha\bigr).
\]
\item Under Conditions~\ref{cond:spike} and~\ref{cond:spikebulk}, if
$s\parallel u$ and $\|s\|^2/p\to h_{\parallel}>0$, then
\[
 (\mathcal P_W,\mathcal P_F)\to
 \bigl(\alpha,\,\Pr\{\chi^2_1(h_{\parallel}/\gamma)>\chi^2_{1,1-\alpha}\}\bigr).
\]
The second limit is strictly greater than $\alpha$.
\end{enumerate}
\end{theorem}
Here $\varpi$ is the limiting fraction of squared signal perpendicular to
$u$, $\chi^2_1(\lambda)$ denotes a noncentral chi-square variable with one
degree of freedom and noncentrality $\lambda$, and $\chi^2_{1,1-\alpha}$ is the
$(1-\alpha)$ quantile of the central $\chi^2_1$ distribution. In (ii), the limiting power of $F_W$ ranges from $\alpha$ at
$\varpi=0$ to $\Phi(\kappa-z_{1-\alpha})$ at $\varpi=1$. In (iii), the
larger aligned shift gives noncentrality $h_{\parallel}/\gamma$ for $F_{n,p}$.

\subsection{Effect of covariance weighting}\label{sec:weight-effect}\label{sec:weak}
For a fixed $A\succeq0$, the increase in the Gaussian numerator mean,
in units of its null standard deviation, is
\begin{equation}\label{eq:intro-displacement}
 D(A)=\frac{E_\delta T(A)-E_0 T(A)}{\{\operatorname{Var}_0 T(A)\}^{1/2}}
     =\frac{s^\top As}{\{2\tr[(A\Omega)^2]\}^{1/2}},
 \qquad s=\sqrt{c_n}\,\delta ,
\end{equation}
provided $\tr[(A\Omega)^2]>0$. Let $u_1$ be a unit eigenvector for
the largest eigenvalue $\lambda_1$ of $\Omega$, and put
$P=I_p-u_1u_1^\top$. For $s\ne0$ and
$\nu=\lambda_1^2/\tr(\Omega^2)<1$,
\begin{equation}\label{eq:intro-projection}
 \frac{D(P)}{D(I_p)}=\frac{\varpi_p}{\sqrt{1-\nu}},\qquad
 \varpi_p=\frac{\|Ps\|^2}{\|s\|^2}.
\end{equation}
Projection removes a fraction $\nu$ of the null variance and retains a
fraction $\varpi_p$ of the squared signal. Thus $D(P)>D(I_p)$ if and only if
$\varpi_p>\sqrt{1-\nu}$.

For the estimated weight $A_W$, suppose Theorem~\ref{thm:spike}(i)
holds with $\kappa_I>0$. The two standardized signals satisfy
\begin{equation}\label{eq:weight-gain}
 \frac{s^\top A_Ws/\sqrt{2q}}{\|s\|^2/\sqrt{2\tr(\Omega^2)}}
   =\frac{s^\top A_Ws}{\|s\|^2}
      \bigg/\sqrt{\frac{q}{\tr(\Omega^2)}} .
\end{equation}
Weighting gains power if the fraction of squared signal retained exceeds
the fraction of null standard deviation retained in the limit. Specifically,
if \eqref{eq:weight-gain} converges in probability to a finite $L$,
then $\kappa=L\kappa_I$.

A low training rank limits the reduction in null variance. With
$r_T=r_{1T}+r_{2T}$ and $B_A=\Omega^{1/2}(I_p-A_W)\Omega^{1/2}$,
\eqref{eq:AW} gives $0\preceq B_A\preceq\Omega$,
$\operatorname{rank}(B_A)\le r_T$ and
\[
 0\le\tr(\Omega^2)-q=\tr\{B_A(2\Omega-B_A)\}
 \le 2r_T\|\Omega\|_{\rm op}^2 .
\]
If $r_T\|\Omega\|_{\rm op}^2=o\{\tr(\Omega^2)\}$, then
$q/\tr(\Omega^2)\to1$ and $s^\top A_Ws\le\|s\|^2$, so $\kappa\le\kappa_I$.
This includes bounded covariance spectra with $\tr(\Omega^2)\ge c_0p$
and $n/p\to0$ under Condition~\ref{cond:gausspert}.

Appendix~\ref{app:fixed-spikes} allows finitely many spikes with
group-specific eigendirections, non-Gaussian spike scores and an independent
Gaussian bulk. A shift may have components on both scales, with
$\|s_\perp\|^2\asymp\sqrt p$ off the spike subspace and
$\|P_U s\|^2\asymp p$ within it. At their respective null cutoffs the
two statistics have independent limiting fluctuations and the tests have the
powers in \eqref{eq:multi-mixed-power}. The extension retains $n\ll p\ll n^2$.

For a non-Gaussian bulk, Corollary~\ref{thm:spike-mom} gives the
single-spike comparisons under its mixed-moment condition and
$n^{3/2}\ll p\ll n^2$. Theorem~\ref{thm:weak-mom} gives bounded-spectrum
power under projection and radial moment conditions in three growth
regimes. Their sufficiency with dependent coordinates, $n_i\asymp p$ and
nonvanishing spectral dispersion remains open. The $t_4$ simulation in
Section~\ref{sec:sim} lies outside the fourth-moment conditions.

For comparison, consider the population projection underlying the
strongly spiked test of \citet{AoshimaYata2018}. In the Gaussian
common-spike model let $P=I_p-uu^\top$ and let $\widehat\Sigma_i$ be the
usual unbiased sample covariance. With the direction $u$ known, their
projected two-sample statistic, multiplied by $c_n$, is
\[
 G_P=c_n\|P\bar d\|^2-\sum_i a_i\tr(P\widehat\Sigma_i),\qquad
 \operatorname{Var}_0(G_P)=
 2(p-1)\left\{\beta^2+\sum_i\frac{(a_i\beta_i)^2}{n_i-1}\right\}.
\]
Its mean is $\|Ps\|^2$. The first term has distribution
$\beta\chi^2_{p-1}(\|Ps\|^2/\beta)$, independently of the covariance
estimates. Thus if $\|Ps\|^2/(\beta\sqrt{2p})\to\kappa_\perp<\infty$,
the limiting power at the normal cutoff is
$\Phi(\kappa_\perp-z_{1-\alpha})$, as for $F_W$ in
Theorem~\ref{thm:spike}(ii) on its local scale. Estimating separate
projectors requires a further argument. Assumption (A-ix) of
\citet{AoshimaYata2018} requires
$\lambda_{i1}^2/(n_i\sum_{j>1}\lambda_{ij}^2)\to0$ for each
single-spike group, where $\lambda_{ij}$ are ordered covariance
eigenvalues. Here this ratio is of order $p/n_i$ when $\gamma_i>0$.

\subsection{Accuracy of the three-cumulant approximation}\label{sec:accuracy}
Condition on the training contrasts and the subject order, denoted by
$\mathcal U$. For $k=T,S$, let $w_{kj}$ be the positive weights in
\eqref{prop:cond}, with each denominator weight $a_i\omega_{ij}/r_i$
counted $r_i$ times. Put $b_{hk}=\sum_j w_{kj}^h$, $v_k=b_{2k}$ and
\begin{equation}\label{eq:fourth-cumulant-gap}
 \theta_k=b_{3k}/v_k,\qquad
 \Delta_k=b_{4k}-b_{3k}^2/v_k
          =\sum_j w_{kj}^2(w_{kj}-\theta_k)^2 .
\end{equation}
The component and its population three-cumulant fit differ in their
fourth cumulants by $48\Delta_k$. The following bound converts these
two discrepancies into an error for the full ratio. Write
$\Pr_{\mathcal U}$ for conditional probability and
$R=R_T/R_S$ for the ratio of the independent population fits in
\eqref{eq:3c}.

\begin{theorem}[Gaussian ratio tail]\label{thm:ratio-tail}
Under the Gaussian null, condition on any valid training realization
with $v_T,v_S>0$. For $x\ge0$ define
\[
 V_x=v_T+x^2v_S,\quad
 e_x=\frac{\Delta_T+x^4\Delta_S}{V_x^2},\quad
 \ell_x=\max\{\max_j w_{Tj},\,x\max_j w_{Sj}\},\quad
 \nu_x=V_x/\ell_x^2.
\]
Then $|\Pr_{\mathcal U}(F_W>x)-\Pr_{\mathcal U}(R>x)|\le B(x)$, where
\begin{equation}\label{eq:ratio-tail-bound}
 B(x)=\min\!\left\{1,\ \frac{32}{7\pi\sqrt 2}\,e_x^{1/8},\
            \frac{e_x\nu_x^2}{\pi(\nu_x-4)(\nu_x-8)}\right\}.
\end{equation}
The last term is included only for $\nu_x>8$.
\end{theorem}

The bound holds at the population critical value $c_\alpha$, where
$\Pr_{\mathcal U}(R>c_\alpha)=\alpha$. It is zero if all positive
weights are equal within each component. More generally,
$e_x\le\max_{k=T,S}\Delta_k/v_k^2$ and
$\nu_x\ge\min_{k=T,S} v_k/\max_j w_{kj}^2$. Thus a bound uniform in $x$
follows from the two component spectra. For the implemented test,
$\widehat c_\alpha$ and $S(A_W)$ both depend on the reserved contrasts.
Appendix~\ref{app:ratio-proof} bounds the additional size error in terms
of the cutoff perturbation or the mean squared errors of the five trace
estimates.

For illustration, consider a conditional reference spectrum with 20
numerator weights equal to 2 and 20 equal to 1. With equal group sizes and covariances and $r_1=r_2=8$, each
$w_{Tj}/16$ occurs 16 times in the denominator. Here
$e_x\le0.0016$ and $\nu_x\ge25$, giving
$\sup_x B(x)\le 1/(357\pi)<0.000892$. At the population-fit 5\% cutoff
$c_{.05}\simeq1.43934613$, the exact ratio tail is approximately
$0.04992058$ (Appendix~\ref{app:ratio-proof}).

For a spectrum of fixed rank, the discrepancy can persist as the sample sizes grow. With equal
sample sizes and $\Sigma_1=\Sigma_2=\diag(2,1,0,\ldots,0)$,
the limiting numerator weights are $17/28$ and $11/28$ and the
normalized denominator tends to one. At level 5\%, the limiting cutoff
is $3.048058$ and the rejection probability is $0.049202$
(Theorem~\ref{thm:finite-rank}).

\subsection{Inference when the signal direction is unknown}\label{sec:combined46}
For a study with unknown signal direction, we recommend reporting one
combined $p$-value, $p_{\rm both}$. Let $p_F$ be the fitted two-cumulant
tail of the original test of \citet{Zhu2024F}. Order subjects by a
prespecified identifier within each group and compute $F_W$ in this
order and in nine further orders fixed before examining the responses.
Let $p_{W,(5)}$ be the fifth smallest of the ten weighted $p$-values.
Applying the order-statistic combination of \citet{Ruger1978} to these
values and a Bonferroni correction to the two resulting branches gives
\begin{equation}\label{eq:ord46}
 p_{\rm ord}=\min\{1,2p_{W,(5)}\},\qquad
 p_{\rm both}=\min\{1,2\min(p_{\rm ord},p_F)\}.
\end{equation}
Reject at level $\alpha$ when $p_{\rm both}\le\alpha$.
The original branch preserves sensitivity along a dominant covariance
direction. Requiring evidence from at least five orders reduces the
influence of a particular Fourier split. If each input $p$-value satisfies $\Pr_0(p\le t)\le t$ for $0<t<1$,
the combined test controls size under arbitrary dependence. For fitted tails the bound in
Appendix~\ref{app:combined46} includes their marginal calibration errors. For example, with equal
Gaussian group covariances and a common spike accounting asymptotically for
10\% of the trace, the original two-cumulant reference gives
$p_{\rm both}$ a limiting size of 5.86\% at the nominal 5\% cutoff.

\paragraph{An analysis for a prespecified common-spike model.}
A single common spike satisfying Conditions~\ref{cond:spike} and~\ref{cond:spikebulk}
gives a model-specific alternative. Put
$\widehat\ell=\lambda_{\max}(\widehat\Omega)$, and, for $\widehat\ell>0$,
define
\begin{equation}\label{eq:spike-branch46}
 p_S=\bar G_1\!\left(1+\frac{T_{n,p}-\tr(\widehat\Omega)}{\widehat\ell}\right),
 \qquad m_S=\min(p_W,p_S),\qquad p_A=m_S(2-m_S).
\end{equation}
Set $p_A=1$ if $\widehat\ell=0$. Here $p_S$ calibrates the unweighted
statistic by its leading sample eigenvalue. The two component tails
are asymptotically independent and uniform under $H_0$, so
$\Pr_0(p_A\le\alpha)\to\alpha$. Let $v=1-\sqrt{1-\alpha}$ and let
$G_{1,\lambda}$ be the cdf of $\chi^2_1(\lambda)$. Under the
alternatives in Theorem~\ref{thm:spike}, respectively,
\begin{equation}\label{eq:spike-powers46}
 \Pr_\delta(p_A\le\alpha)\ \longrightarrow \begin{cases}
  1-(1-v)\Phi(z_{1-v}-\kappa\varpi),&\text{in part (ii)},\\
  1-(1-v)G_{1,h_{\parallel}/\gamma}(\chi^2_{1,1-v}),&\text{in part (iii)} .
 \end{cases}
\end{equation}
The combination has power above size for either $\kappa\varpi>0$ or
$h_{\parallel}>0$ on its respective scale. The component cutoff $v<\alpha$
quantifies the cost for an alternative detected by only one component.

The single-spike calibration can be inaccurate when the spectrum is
diffuse. For Gaussian observations with $\Sigma_i=\beta_i I_p$,
$n_i\asymp n$ and $n\ll p\ll n^2$, the unscreened $p_S$ rejects with
probability tending to $1/2$ at every fixed level in $(0,1)$ (Appendix~\ref{app:screen47}). Let $\hat\ell_1\ge\hat\ell_2$ be the two largest eigenvalues
of $\widehat\Omega$, taking $\hat\ell_2=0$ for $p=1$, and put
$R=\min(p,n_1-1,n_2-1)$, $\tau=R^{-1/3}$. We use the single-spike
calibration only when exactly one eigenvalue exceeds the prescribed
fraction of the estimated trace, giving
\begin{equation}\label{eq:spike-screen47}
 H=\{\hat\ell_1>\tau\tr(\widehat\Omega)\ge\hat\ell_2\},
 \qquad
 p_A^{\rm scr}=\begin{cases}p_A,&H,\\ p_W,&H^c.\end{cases}
\end{equation}
Under Conditions~\ref{cond:diffuse} and~\ref{cond:gausspert}, the screen
selects $p_W$ with probability tending to one. Under
Conditions~\ref{cond:spike} and~\ref{cond:spikebulk}, it selects $p_A$,
preserving the power limits in \eqref{eq:spike-powers46}. Under the
fixed multiple-spike model of Appendix~\ref{app:fixed-spikes}, it
selects $p_W$ if at least two spikes have positive limiting strength.
These limits hold for each stated model. Calibration when eigenvalue
shares approach the screening threshold remains open. Appendix~\ref{app:screen47} gives
the proof and the unscreened null behavior under isotropy.

\section{Simulation studies}\label{sec:sim}
Simulations~1 and~2 compare empirical size and power in the two
covariance designs of \citet{Zhu2024F}, a common spike and unequal
marginal variances. In both designs we compare $F_W$ with the original
$F_{n,p}$, the two-cumulant test of \citet{Zhang2021BF} based on
$T_{n,p}$ (NR--2c), the three-cumulant test of \citet{ZhangZhu2022CQ}
(NR--3c) and the normal test of \citet{ChenQin2010} (CQ), with
statistic $T_{\rm CQ}$. Simulation~3 asks how power changes when a shift of
fixed strength is rotated relative to the leading eigendirections.
Simulation~4 compares finite-sample power with the limit in
Theorem~\ref{thm:spike}(ii) as $n$ and $p$ increase.

The two independent samples have the form
$y_{ij}=\mu_i+\Sigma_i^{1/2}z_{ij}$, $j=1,\ldots,n_i$, $i=1,2$.
The coordinates of $z_{ij}$ are independent and identically distributed.
Simulations~1 and~2 use three innovation laws, each with zero mean
and unit variance,
\[
 \mathrm{Model~1}:\ N(0,1),\qquad
 \mathrm{Model~2}:\ t_4/\sqrt{2},\qquad
 \mathrm{Model~3}:\ (\chi_1^2-1)/\sqrt{2}.
\]
The non-Gaussian models use the symmetric covariance square root.
Model~2 has an infinite fourth moment. Simulations~3 and~4 use Model~1.

The two benchmark covariance designs are
\begin{align*}
 \mathrm{D1}:\quad
 &\Sigma_i=\sigma_i^2\{(1-\rho_i)I_p+\rho_i\mathbf 1_p\mathbf 1_p^\top\},
 \qquad (\sigma_1^2,\sigma_2^2)=(1,2),\\
 \mathrm{D2}:\quad
 &\Sigma_i=DR_iD,\qquad D=\operatorname{diag}_{1\le j\le p}\{(p-j+1)/p\},
 \quad (R_i)_{jk}=(-1)^{j+k}\rho_i^{|j-k|/10}.
\end{align*}
Design D1 has a common leading direction and D2 has decreasing
marginal variances. In each design, set $\rho_1=0.1$ and cross
$\rho_2\in\{0.1,0.5,0.9\}$ with $p\in\{50,500,1000\}$ and
$(n_1,n_2)\in\{(30,50),(120,200),(240,400)\}$. Each covariance
design thus has 81 settings across the three innovation laws. Set
$\mu_2-\mu_1=\delta_*h$ with $h=(1,\ldots,p)^\top/
\|(1,\ldots,p)^\top\|$. Under $H_0$, $\delta_*=0$. Under $H_1$,
the shift lengths for the three sample-size pairs, in the order given,
are $(1.5,0.7,0.5)$ at $p=50$, $(4.0,2.0,1.3)$ at $p=500$ and
$(5.4,2.5,1.9)$ at $p=1000$, as in the first design of \citet{Zhu2024F}.

The nominal level is $\alpha=0.05$. For each test, empirical size and
nominal power are the rejection proportions under $H_0$ and $H_1$ at
the nominal cutoff. For empirical sizes $\widehat\alpha_1,\ldots,
\widehat\alpha_J$, the average relative error is
$\mathrm{ARE}=100(J\alpha)^{-1}\sum_{j=1}^J|\widehat\alpha_j-\alpha|$.
The four primary tests use 10,000 replications per setting. At 5\% size
the binomial Monte Carlo standard error is 0.22 percentage points.
For size-adjusted power, split the replications into two equal folds.
Apply each test's empirical 5\% cutoff from one fold's null samples to
the other fold's shifted samples, randomize ties at the cutoff, and
pool the rejection counts. Simulations~3 and~4 instead use 2,000
independent null samples for calibration and 2,000 further samples for
evaluation. Within each comparison, tests and shift directions share
the same evaluation observations.

\makeatletter\@fpsep=13pt\makeatother
Table~\ref{tab:grid-overview} summarizes the four tests over the 81
settings in each design. In D1, mean empirical size was 4.74\% for
$F_W$ and 5.69\% for $F_{n,p}$, while mean size-adjusted power was
60.60\% and 27.78\%, respectively. In D2, all four tests attained
mean adjusted power above 98\% at the original shift lengths.
Sections~\ref{sec:sim-d1} and~\ref{sec:sim-d2} give the individual results.

\begin{table}[!htbp]\centering\small
\caption{Mean empirical size, average relative size error (ARE) and power (in \%, Simulations~1 and~2).}
\label{tab:grid-overview}
\begin{tabular*}{\linewidth}{@{\extracolsep{\fill}}llrrrr@{}}\toprule
Design & Measure & $T_{n,p}$ & $F_{n,p}$ & NR--3c & $F_W$ \\
\midrule
D1, common spike & Size & 5.80 & 5.69 & 5.04 & 4.74 \\
 & ARE & 16.15 & 14.24 & 6.04 & 6.28 \\
 & Nominal power & 30.00 & 29.73 & 27.76 & 59.69 \\
 & Size-adjusted power & 27.78 & 27.78 & 27.79 & 60.60 \\
\midrule
D2, unequal marginal scales & Size & 5.49 & 5.37 & 4.89 & 4.94 \\
 & ARE & 9.82 & 7.65 & 3.89 & 3.73 \\
 & Nominal power & 99.10 & 98.98 & 98.75 & 100.00 \\
 & Size-adjusted power & 98.66 & 98.66 & 98.69 & 100.00 \\
\bottomrule\end{tabular*}
\par\smallskip\begin{minipage}{\linewidth}\footnotesize
Each design average gives equal weight to its 81 settings. The nominal level is 5\%.
Size-adjusted power uses the two-fold empirical cutoff for each method and setting.
\end{minipage}
\end{table}

Table~\ref{tab:matched-main} compares all five tests on the same first
1,000 replications of every setting. CQ and $F_W$
have mean sizes of 6.98\% and 4.81\% in D1 and 6.53\% and 4.85\% in D2.
Their nominal powers are 32.51\% and 59.94\% in D1 and 99.89\% and
100\% in D2. Table~\ref{tab:s-cq-cellwise} gives the CQ results in each
setting.

\begin{table}[!htbp]\centering\small
\captionsetup{width=.80\linewidth}\caption{Mean empirical size and nominal power (\%) of five tests on the same 1,000 evaluations in each of the 81 settings per design.}\label{tab:matched-main}
\begin{tabular*}{.80\linewidth}{@{\extracolsep{\fill}}lrrrr@{}}\toprule
 & \multicolumn{2}{c}{Simulation 1} & \multicolumn{2}{c}{Simulation 2} \\
\cmidrule(lr){2-3}\cmidrule(l){4-5}
Test & Size & Power & Size & Power \\\midrule
$T_{\rm CQ}$ & 6.98 & 32.51 & 6.53 & 99.89 \\
$T_{n,p}$ (NR--2c) & 5.86 & 30.11 & 5.44 & 99.08 \\
$F_{n,p}$ & 5.73 & 29.84 & 5.33 & 98.96 \\
NR--3c & 5.09 & 27.85 & 4.85 & 98.74 \\
$F_W$ & 4.81 & 59.94 & 4.85 & 100.00 \\
\bottomrule\end{tabular*}\end{table}

\FloatBarrier

\subsection{Simulation 1. A common covariance spike}\label{sec:sim-d1}
In D1 the group covariances differ even at $\rho_1=\rho_2$. For the
unit spike direction $u=p^{-1/2}\mathbf 1_p$, the fraction of the squared
signal perpendicular to $u$ is $1-(u^\top h)^2=(p-1)/(4p+2)$.

Table~\ref{tab:baseline-d1-size} gives empirical size at the nominal
5\% cutoff. The AREs of $F_W$ and NR--3c are 6.28\% and 6.04\%,
compared with 14.24\% for $F_{n,p}$. At $\rho_1=\rho_2=0.1$ and
$(n_1,n_2)=(240,400)$, the nine $F_W$ sizes average 4.37\%.
Even with the population weight and moments, the Gaussian null rejection
probabilities are 4.30--4.48\% at the three dimensions (Section~\ref{sec:s-d1}).

\begin{table}[H]\centering
\caption{Empirical sizes for the common-spike design (in \%, Simulation~1).}\label{tab:baseline-d1-size}
\fontsize{9}{9.7}\selectfont\setlength{\tabcolsep}{1.45pt}\setlength{\arrayrulewidth}{.25pt}\renewcommand{\arraystretch}{1.14}
\begin{tabular*}{\linewidth}{@{\extracolsep{\fill}}lrrrrrrrrrrrrrr@{}}\toprule
Model & $p$ & $(n_1,n_2)$ & \multicolumn{4}{c}{$\rho_2=0.1$} & \multicolumn{4}{c}{$\rho_2=0.5$} & \multicolumn{4}{c}{$\rho_2=0.9$} \\
\cmidrule(lr){4-7}\cmidrule(lr){8-11}\cmidrule(lr){12-15}
 &  &  & $T_{n,p}$ & $F_{n,p}$ & NR--3c & $F_W$ & $T_{n,p}$ & $F_{n,p}$ & NR--3c & $F_W$ & $T_{n,p}$ & $F_{n,p}$ & NR--3c & $F_W$ \\
\midrule
 &  & $(30,50)$ & 5.49 & 5.33 & 4.86 & 4.97 & 6.03 & 5.79 & 5.20 & 4.96 & 5.64 & 5.24 & 5.18 & 4.62 \\
 & 50 & $(120,200)$ & 5.04 & 5.04 & 4.36 & 4.51 & 5.05 & 5.02 & 4.57 & 4.33 & 5.01 & 4.94 & 4.80 & 4.70 \\
 &  & $(240,400)$ & 5.20 & 5.16 & 4.38 & 4.35 & 5.10 & 5.10 & 4.59 & 4.45 & 5.22 & 5.17 & 4.84 & 4.47 \\
\noalign{\vskip 1pt}\cline{2-15}\noalign{\vskip 1pt}
 &  & $(30,50)$ & 6.69 & 6.56 & 5.16 & 4.88 & 6.54 & 6.32 & 5.68 & 5.31 & 5.86 & 5.48 & 5.37 & 5.06 \\
1 ($N$) & 500 & $(120,200)$ & 6.21 & 6.16 & 4.79 & 4.54 & 6.24 & 6.19 & 5.59 & 4.61 & 4.99 & 4.87 & 4.79 & 4.85 \\
 &  & $(240,400)$ & 6.39 & 6.38 & 4.87 & 4.35 & 5.82 & 5.80 & 5.15 & 4.54 & 5.25 & 5.23 & 5.01 & 4.77 \\
\noalign{\vskip 1pt}\cline{2-15}\noalign{\vskip 1pt}
 &  & $(30,50)$ & 6.37 & 6.26 & 4.89 & 4.92 & 6.19 & 5.92 & 5.21 & 4.88 & 6.14 & 5.83 & 5.75 & 4.95 \\
 & 1000 & $(120,200)$ & 6.41 & 6.36 & 5.00 & 4.35 & 5.84 & 5.81 & 5.04 & 4.85 & 5.54 & 5.42 & 5.25 & 4.78 \\
 &  & $(240,400)$ & 6.27 & 6.25 & 4.78 & 4.58 & 6.17 & 6.17 & 5.50 & 5.11 & 5.16 & 5.11 & 4.82 & 4.72 \\
\specialrule{.35pt}{1.5pt}{1.5pt}
 &  & $(30,50)$ & 5.05 & 4.88 & 4.39 & 4.71 & 6.01 & 5.74 & 5.20 & 5.00 & 5.80 & 5.45 & 5.40 & 5.00 \\
 & 50 & $(120,200)$ & 5.09 & 5.02 & 4.27 & 4.30 & 5.63 & 5.57 & 5.10 & 4.73 & 5.77 & 5.63 & 5.45 & 4.73 \\
 &  & $(240,400)$ & 4.77 & 4.75 & 4.14 & 4.22 & 5.32 & 5.27 & 4.68 & 4.45 & 5.04 & 4.98 & 4.78 & 4.47 \\
\noalign{\vskip 1pt}\cline{2-15}\noalign{\vskip 1pt}
 &  & $(30,50)$ & 6.43 & 6.28 & 4.75 & 4.81 & 6.15 & 5.94 & 5.26 & 4.70 & 6.03 & 5.69 & 5.65 & 4.92 \\
2 ($t_4$) & 500 & $(120,200)$ & 6.21 & 6.19 & 4.82 & 4.58 & 5.80 & 5.75 & 5.06 & 4.57 & 5.31 & 5.24 & 5.05 & 4.98 \\
 &  & $(240,400)$ & 5.95 & 5.95 & 4.76 & 4.16 & 6.08 & 6.04 & 5.32 & 4.85 & 5.20 & 5.16 & 4.96 & 4.47 \\
\noalign{\vskip 1pt}\cline{2-15}\noalign{\vskip 1pt}
 &  & $(30,50)$ & 6.51 & 6.40 & 5.02 & 4.80 & 6.94 & 6.69 & 5.98 & 5.15 & 5.88 & 5.50 & 5.49 & 5.11 \\
 & 1000 & $(120,200)$ & 6.68 & 6.65 & 5.12 & 4.71 & 5.80 & 5.77 & 5.02 & 4.60 & 5.38 & 5.32 & 5.06 & 4.78 \\
 &  & $(240,400)$ & 5.75 & 5.75 & 4.48 & 4.09 & 5.51 & 5.49 & 4.79 & 4.56 & 5.95 & 5.93 & 5.63 & 4.92 \\
\specialrule{.35pt}{1.5pt}{1.5pt}
 &  & $(30,50)$ & 4.74 & 4.56 & 4.13 & 4.44 & 6.02 & 5.85 & 5.27 & 5.16 & 6.26 & 5.84 & 5.78 & 5.32 \\
 & 50 & $(120,200)$ & 5.37 & 5.34 & 4.60 & 4.69 & 5.74 & 5.68 & 5.18 & 4.67 & 5.40 & 5.28 & 5.06 & 4.84 \\
 &  & $(240,400)$ & 5.09 & 5.09 & 4.48 & 4.51 & 5.29 & 5.26 & 4.59 & 4.34 & 5.40 & 5.37 & 5.13 & 4.75 \\
\noalign{\vskip 1pt}\cline{2-15}\noalign{\vskip 1pt}
 &  & $(30,50)$ & 6.38 & 6.27 & 4.95 & 5.11 & 6.13 & 5.93 & 5.42 & 4.83 & 6.02 & 5.72 & 5.62 & 4.76 \\
3 ($\chi^2_1$) & 500 & $(120,200)$ & 6.57 & 6.55 & 5.03 & 4.63 & 5.83 & 5.77 & 5.01 & 4.71 & 5.61 & 5.49 & 5.34 & 5.19 \\
 &  & $(240,400)$ & 6.59 & 6.55 & 4.95 & 4.69 & 5.72 & 5.71 & 4.93 & 4.72 & 5.35 & 5.25 & 4.99 & 4.70 \\
\noalign{\vskip 1pt}\cline{2-15}\noalign{\vskip 1pt}
 &  & $(30,50)$ & 6.83 & 6.77 & 5.35 & 5.19 & 6.06 & 5.90 & 5.15 & 5.11 & 5.49 & 5.17 & 5.11 & 4.71 \\
 & 1000 & $(120,200)$ & 6.01 & 5.96 & 4.59 & 4.37 & 6.08 & 6.03 & 5.34 & 5.00 & 5.78 & 5.68 & 5.46 & 4.92 \\
 &  & $(240,400)$ & 6.19 & 6.18 & 4.92 & 4.35 & 6.14 & 6.12 & 5.43 & 5.13 & 5.42 & 5.37 & 5.16 & 5.15 \\
\midrule
\multicolumn{3}{l}{ARE (\%)} & 19.45 & 18.71 & 6.31 & 8.73 & 17.95 & 16.02 & 5.90 & 5.64 & 11.05 & 7.99 & 5.90 & 4.46 \\
\bottomrule\end{tabular*}
\par\smallskip
\begin{minipage}{\linewidth}\footnotesize The nominal level is 5\%. Each entry uses 10,000 replications. ARE is the average relative error of the 27 sizes in each column.\end{minipage}
\end{table}

Table~\ref{tab:baseline-d1-power} gives power at the nominal cutoff.
Table~\ref{tab:current-1-crossfit_alt_reject} gives power at the
two-fold empirical cutoffs. In the Gaussian model at $p=500$ and
$\rho_2=0.5$, the three sample-size pairs have respective shift lengths
$4.0$, $2.0$ and $1.3$. The adjusted powers of $F_W$ are 48.17\%,
64.72\% and 55.61\%, compared with 18.82\%, 17.78\% and 16.89\%
for $F_{n,p}$. At $p=1000$, $(n_1,n_2)=(30,50)$ and $\rho_2=0.9$,
the two tests have nominal powers of 96.40\% and 13.76\%, and adjusted
powers of 96.35\% and 12.00\%, respectively.

\begingroup\setstretch{1}
\fontsize{9}{9.7}\selectfont\setlength{\tabcolsep}{1.45pt}\setlength{\arrayrulewidth}{.25pt}
\setlength{\LTcapwidth}{\linewidth}\setlength{\LTpre}{8pt}\setlength{\LTpost}{8pt}
\begin{longtable}{@{\extracolsep{\fill}}lrrrrrrrrrrrrrrr@{}}
\caption{Power at the nominal cutoff for the linear mean shift (in \%, Simulation~1).}\label{tab:baseline-d1-power} \\
\toprule
Model & $p$ & $(n_1,n_2)$ & $\delta_*$ & \multicolumn{4}{c}{$\rho_2=0.1$} & \multicolumn{4}{c}{$\rho_2=0.5$} & \multicolumn{4}{c}{$\rho_2=0.9$} \\
\cmidrule(lr){5-8}\cmidrule(lr){9-12}\cmidrule(lr){13-16}
 &  &  &  & $T_{n,p}$ & $F_{n,p}$ & NR--3c & $F_W$ & $T_{n,p}$ & $F_{n,p}$ & NR--3c & $F_W$ & $T_{n,p}$ & $F_{n,p}$ & NR--3c & $F_W$ \\
\midrule
\endfirsthead
\multicolumn{16}{@{}l}{\small\textbf{Table~\thetable} (continued)} \\[2pt]
\toprule
Model & $p$ & $(n_1,n_2)$ & $\delta_*$ & \multicolumn{4}{c}{$\rho_2=0.1$} & \multicolumn{4}{c}{$\rho_2=0.5$} & \multicolumn{4}{c}{$\rho_2=0.9$} \\
\cmidrule(lr){5-8}\cmidrule(lr){9-12}\cmidrule(lr){13-16}
 &  &  &  & $T_{n,p}$ & $F_{n,p}$ & NR--3c & $F_W$ & $T_{n,p}$ & $F_{n,p}$ & NR--3c & $F_W$ & $T_{n,p}$ & $F_{n,p}$ & NR--3c & $F_W$ \\
\midrule
\endhead
\bottomrule\endfoot
\bottomrule
\multicolumn{16}{@{}l@{}}{\makebox[0pt][l]{\parbox[t]{.98\linewidth}{\footnotesize The nominal level is 5\%. Each entry uses 10,000 replications.}}} \\
\endlastfoot
1 ($N$) & 50 & $(30,50)$ & 1.5 & 57.31 & 56.82 & 55.01 & 54.48 & 27.47 & 26.90 & 25.37 & 28.88 & 18.01 & 16.95 & 16.85 & 25.29 \\*
 &  & $(120,200)$ & 0.7 & 50.00 & 49.90 & 47.70 & 47.51 & 23.31 & 23.23 & 21.41 & 23.97 & 15.46 & 15.20 & 14.92 & 21.00 \\*
 &  & $(240,400)$ & 0.5 & 50.65 & 50.59 & 48.10 & 47.78 & 23.84 & 23.76 & 22.10 & 24.67 & 16.16 & 16.03 & 15.53 & 21.86 \\
\noalign{\vskip 1pt}\cline{2-16}\noalign{\vskip 1pt}
1 ($N$) & 500 & $(30,50)$ & 4.0 & 58.95 & 58.56 & 53.92 & 61.33 & 22.55 & 21.95 & 20.46 & 49.91 & 14.47 & 13.82 & 13.73 & 84.47 \\*
 &  & $(120,200)$ & 2.0 & 58.10 & 58.01 & 53.00 & 63.62 & 21.02 & 20.88 & 19.24 & 63.45 & 15.02 & 14.83 & 14.41 & 90.48 \\*
 &  & $(240,400)$ & 1.3 & 50.61 & 50.53 & 45.71 & 54.73 & 18.63 & 18.56 & 17.10 & 53.48 & 12.93 & 12.88 & 12.52 & 80.66 \\
\noalign{\vskip 1pt}\cline{2-16}\noalign{\vskip 1pt}
1 ($N$) & 1000 & $(30,50)$ & 5.4 & 55.60 & 55.38 & 50.53 & 63.41 & 20.82 & 20.40 & 19.03 & 61.58 & 14.51 & 13.76 & 13.57 & 96.40 \\*
 &  & $(120,200)$ & 2.5 & 47.87 & 47.79 & 42.90 & 62.64 & 18.22 & 18.15 & 16.53 & 74.77 & 11.41 & 11.27 & 10.87 & 96.80 \\*
 &  & $(240,400)$ & 1.9 & 54.72 & 54.69 & 49.48 & 73.80 & 20.11 & 20.04 & 18.52 & 86.09 & 13.31 & 13.28 & 12.84 & 98.96 \\
\specialrule{.35pt}{1.5pt}{1.5pt}
2 ($t_4$) & 50 & $(30,50)$ & 1.5 & 55.65 & 54.96 & 52.99 & 54.04 & 27.54 & 26.86 & 25.24 & 28.83 & 18.92 & 17.99 & 17.94 & 26.71 \\*
 &  & $(120,200)$ & 0.7 & 50.60 & 50.47 & 48.08 & 48.26 & 24.65 & 24.52 & 22.81 & 24.93 & 16.20 & 15.96 & 15.32 & 21.62 \\*
 &  & $(240,400)$ & 0.5 & 50.14 & 50.08 & 47.54 & 47.88 & 24.77 & 24.73 & 22.94 & 25.25 & 15.44 & 15.40 & 14.99 & 21.49 \\
\noalign{\vskip 1pt}\cline{2-16}\noalign{\vskip 1pt}
2 ($t_4$) & 500 & $(30,50)$ & 4.0 & 57.97 & 57.57 & 52.73 & 60.60 & 22.28 & 21.83 & 20.41 & 50.97 & 15.19 & 14.43 & 14.28 & 84.41 \\*
 &  & $(120,200)$ & 2.0 & 58.29 & 58.24 & 53.20 & 64.09 & 21.95 & 21.83 & 20.04 & 64.45 & 14.49 & 14.28 & 13.86 & 91.01 \\*
 &  & $(240,400)$ & 1.3 & 49.22 & 49.20 & 44.34 & 53.21 & 18.38 & 18.34 & 17.15 & 53.38 & 12.71 & 12.61 & 12.15 & 81.02 \\
\noalign{\vskip 1pt}\cline{2-16}\noalign{\vskip 1pt}
2 ($t_4$) & 1000 & $(30,50)$ & 5.4 & 56.08 & 55.73 & 50.94 & 64.46 & 21.05 & 20.57 & 19.15 & 61.54 & 14.26 & 13.52 & 13.38 & 96.21 \\*
 &  & $(120,200)$ & 2.5 & 48.18 & 48.08 & 43.46 & 63.12 & 18.00 & 17.90 & 16.42 & 74.42 & 11.80 & 11.57 & 11.30 & 97.02 \\*
 &  & $(240,400)$ & 1.9 & 55.39 & 55.36 & 50.24 & 75.15 & 20.11 & 20.07 & 18.40 & 85.30 & 13.55 & 13.42 & 13.06 & 99.22 \\
\specialrule{.35pt}{1.5pt}{1.5pt}
3 ($\chi^2_1$) & 50 & $(30,50)$ & 1.5 & 55.09 & 54.45 & 52.61 & 53.54 & 26.77 & 26.14 & 24.49 & 27.58 & 17.92 & 17.02 & 17.02 & 26.06 \\*
 &  & $(120,200)$ & 0.7 & 50.19 & 50.07 & 47.82 & 47.94 & 23.96 & 23.80 & 22.05 & 24.46 & 15.38 & 15.12 & 14.70 & 21.64 \\*
 &  & $(240,400)$ & 0.5 & 50.93 & 50.85 & 48.54 & 48.38 & 24.20 & 24.14 & 22.28 & 24.90 & 15.06 & 14.94 & 14.58 & 20.89 \\
\noalign{\vskip 1pt}\cline{2-16}\noalign{\vskip 1pt}
3 ($\chi^2_1$) & 500 & $(30,50)$ & 4.0 & 58.43 & 58.17 & 53.36 & 59.94 & 22.59 & 22.07 & 20.34 & 48.89 & 14.33 & 13.61 & 13.45 & 83.95 \\*
 &  & $(120,200)$ & 2.0 & 57.75 & 57.63 & 52.58 & 63.87 & 20.78 & 20.69 & 19.09 & 62.78 & 14.09 & 13.88 & 13.47 & 90.45 \\*
 &  & $(240,400)$ & 1.3 & 51.05 & 51.03 & 46.10 & 54.40 & 17.79 & 17.74 & 16.45 & 52.54 & 12.36 & 12.28 & 11.81 & 81.41 \\
\noalign{\vskip 1pt}\cline{2-16}\noalign{\vskip 1pt}
3 ($\chi^2_1$) & 1000 & $(30,50)$ & 5.4 & 56.07 & 55.74 & 50.67 & 63.40 & 20.60 & 20.06 & 18.55 & 60.00 & 13.92 & 13.10 & 12.97 & 96.24 \\*
 &  & $(120,200)$ & 2.5 & 49.29 & 49.15 & 44.09 & 63.06 & 17.58 & 17.43 & 16.03 & 72.89 & 12.21 & 11.96 & 11.59 & 96.75 \\*
 &  & $(240,400)$ & 1.9 & 55.20 & 55.19 & 50.26 & 74.08 & 20.05 & 19.97 & 18.36 & 85.65 & 12.42 & 12.30 & 11.98 & 98.88 \\
\end{longtable}\endgroup

\begingroup\setstretch{1}
\fontsize{9}{9.7}\selectfont\setlength{\tabcolsep}{1.45pt}\setlength{\arrayrulewidth}{.25pt}
\setlength{\LTcapwidth}{\linewidth}\setlength{\LTpre}{8pt}\setlength{\LTpost}{8pt}
\begin{longtable}{@{\extracolsep{\fill}}lrrrrrrrrrrrrrrr@{}}
\caption{Size-adjusted power for the linear mean shift (in \%, Simulation~1).}\label{tab:current-1-crossfit_alt_reject} \\
\toprule
Model & $p$ & $(n_1,n_2)$ & $\delta_*$ & \multicolumn{4}{c}{$\rho_2=0.1$} & \multicolumn{4}{c}{$\rho_2=0.5$} & \multicolumn{4}{c}{$\rho_2=0.9$} \\
\cmidrule(lr){5-8}\cmidrule(lr){9-12}\cmidrule(lr){13-16}
 &  &  &  & $T_{n,p}$ & $F_{n,p}$ & NR--3c & $F_W$ & $T_{n,p}$ & $F_{n,p}$ & NR--3c & $F_W$ & $T_{n,p}$ & $F_{n,p}$ & NR--3c & $F_W$ \\
\midrule
\endfirsthead
\multicolumn{16}{@{}l}{\small\textbf{Table~\thetable} (continued)} \\[2pt]
\toprule
Model & $p$ & $(n_1,n_2)$ & $\delta_*$ & \multicolumn{4}{c}{$\rho_2=0.1$} & \multicolumn{4}{c}{$\rho_2=0.5$} & \multicolumn{4}{c}{$\rho_2=0.9$} \\
\cmidrule(lr){5-8}\cmidrule(lr){9-12}\cmidrule(lr){13-16}
 &  &  &  & $T_{n,p}$ & $F_{n,p}$ & NR--3c & $F_W$ & $T_{n,p}$ & $F_{n,p}$ & NR--3c & $F_W$ & $T_{n,p}$ & $F_{n,p}$ & NR--3c & $F_W$ \\
\midrule
\endhead
\bottomrule\noalign{\vskip 5pt}\endfoot
\bottomrule
\multicolumn{16}{@{}l@{}}{\makebox[0pt][l]{\parbox[t]{.98\linewidth}{\footnotesize Each of 10,000 shifted samples uses the test-specific 5\% cutoff estimated from the opposite null fold.}}} \\
\endlastfoot
1 ($N$) & 50 & $(30,50)$ & 1.5 & 55.54 & 55.52 & 55.48 & 54.56 & 24.58 & 24.58 & 24.58 & 29.07 & 16.47 & 16.49 & 16.61 & 26.58 \\*
 &  & $(120,200)$ & 0.7 & 49.74 & 49.73 & 49.78 & 49.16 & 23.08 & 23.07 & 23.11 & 26.16 & 15.36 & 15.33 & 15.33 & 21.91 \\*
 &  & $(240,400)$ & 0.5 & 50.16 & 50.16 & 50.09 & 50.09 & 23.26 & 23.26 & 23.32 & 26.36 & 15.70 & 15.70 & 15.69 & 23.73 \\
\noalign{\vskip 1pt}\cline{2-16}\noalign{\vskip 1pt}
1 ($N$) & 500 & $(30,50)$ & 4.0 & 53.16 & 53.16 & 53.18 & 61.88 & 18.85 & 18.82 & 18.77 & 48.17 & 12.88 & 12.85 & 12.85 & 84.31 \\*
 &  & $(120,200)$ & 2.0 & 53.96 & 53.96 & 53.97 & 65.34 & 17.78 & 17.78 & 17.73 & 64.72 & 14.98 & 15.00 & 14.91 & 90.90 \\*
 &  & $(240,400)$ & 1.3 & 46.42 & 46.42 & 46.39 & 56.71 & 16.88 & 16.89 & 16.79 & 55.61 & 12.27 & 12.27 & 12.25 & 81.55 \\
\noalign{\vskip 1pt}\cline{2-16}\noalign{\vskip 1pt}
1 ($N$) & 1000 & $(30,50)$ & 5.4 & 50.91 & 50.94 & 50.84 & 63.70 & 18.59 & 18.61 & 18.56 & 62.37 & 12.04 & 12.00 & 11.99 & 96.35 \\*
 &  & $(120,200)$ & 2.5 & 42.58 & 42.58 & 42.69 & 65.28 & 16.38 & 16.38 & 16.38 & 75.59 & 10.55 & 10.55 & 10.57 & 96.93 \\*
 &  & $(240,400)$ & 1.9 & 50.38 & 50.38 & 50.35 & 75.67 & 17.08 & 17.08 & 17.10 & 85.83 & 12.93 & 12.93 & 12.93 & 99.01 \\
\specialrule{.35pt}{1.5pt}{1.5pt}
2 ($t_4$) & 50 & $(30,50)$ & 1.5 & 55.48 & 55.48 & 55.12 & 54.68 & 24.52 & 24.52 & 24.60 & 28.99 & 16.77 & 16.77 & 16.77 & 26.74 \\*
 &  & $(120,200)$ & 0.7 & 50.36 & 50.36 & 50.38 & 50.47 & 22.38 & 22.38 & 22.45 & 25.78 & 14.22 & 14.21 & 14.26 & 22.70 \\*
 &  & $(240,400)$ & 0.5 & 50.57 & 50.57 & 50.62 & 50.48 & 23.54 & 23.54 & 23.51 & 27.49 & 15.44 & 15.44 & 15.46 & 23.19 \\
\noalign{\vskip 1pt}\cline{2-16}\noalign{\vskip 1pt}
2 ($t_4$) & 500 & $(30,50)$ & 4.0 & 53.49 & 53.48 & 53.52 & 61.59 & 19.96 & 19.98 & 20.03 & 52.82 & 13.10 & 13.14 & 13.08 & 84.67 \\*
 &  & $(120,200)$ & 2.0 & 54.17 & 54.17 & 54.08 & 65.74 & 19.74 & 19.74 & 19.80 & 66.35 & 13.79 & 13.80 & 13.76 & 90.96 \\*
 &  & $(240,400)$ & 1.3 & 45.52 & 45.52 & 45.53 & 56.36 & 16.51 & 16.51 & 16.48 & 54.09 & 12.25 & 12.25 & 12.23 & 82.23 \\
\noalign{\vskip 1pt}\cline{2-16}\noalign{\vskip 1pt}
2 ($t_4$) & 1000 & $(30,50)$ & 5.4 & 50.90 & 50.87 & 50.87 & 65.03 & 16.55 & 16.59 & 16.63 & 60.28 & 12.40 & 12.37 & 12.40 & 95.90 \\*
 &  & $(120,200)$ & 2.5 & 42.85 & 42.86 & 42.88 & 64.36 & 16.36 & 16.36 & 16.33 & 75.99 & 11.01 & 11.01 & 11.02 & 97.12 \\*
 &  & $(240,400)$ & 1.9 & 52.90 & 52.90 & 52.99 & 78.64 & 18.97 & 18.96 & 19.00 & 86.66 & 12.09 & 12.09 & 12.12 & 99.25 \\
\specialrule{.35pt}{1.5pt}{1.5pt}
3 ($\chi^2_1$) & 50 & $(30,50)$ & 1.5 & 55.68 & 55.67 & 55.73 & 55.53 & 23.21 & 23.15 & 23.27 & 26.97 & 15.28 & 15.28 & 15.28 & 24.48 \\*
 &  & $(120,200)$ & 0.7 & 49.23 & 49.24 & 49.15 & 49.16 & 21.69 & 21.70 & 21.67 & 25.63 & 14.39 & 14.39 & 14.50 & 22.30 \\*
 &  & $(240,400)$ & 0.5 & 50.37 & 50.37 & 50.46 & 50.37 & 23.36 & 23.36 & 23.30 & 27.12 & 14.24 & 14.23 & 14.32 & 21.42 \\
\noalign{\vskip 1pt}\cline{2-16}\noalign{\vskip 1pt}
3 ($\chi^2_1$) & 500 & $(30,50)$ & 4.0 & 53.62 & 53.60 & 53.61 & 59.87 & 19.28 & 19.31 & 19.47 & 49.81 & 11.80 & 11.83 & 11.87 & 84.76 \\*
 &  & $(120,200)$ & 2.0 & 52.42 & 52.42 & 52.46 & 65.00 & 19.00 & 19.02 & 18.98 & 63.83 & 12.95 & 12.95 & 12.96 & 90.12 \\*
 &  & $(240,400)$ & 1.3 & 45.90 & 45.90 & 45.93 & 55.70 & 16.35 & 16.35 & 16.36 & 53.90 & 11.88 & 11.88 & 11.88 & 81.79 \\
\noalign{\vskip 1pt}\cline{2-16}\noalign{\vskip 1pt}
3 ($\chi^2_1$) & 1000 & $(30,50)$ & 5.4 & 49.65 & 49.64 & 49.73 & 62.56 & 18.08 & 18.12 & 18.12 & 59.29 & 12.72 & 12.81 & 12.70 & 96.52 \\*
 &  & $(120,200)$ & 2.5 & 45.48 & 45.48 & 45.40 & 66.16 & 15.21 & 15.19 & 15.19 & 72.63 & 10.73 & 10.74 & 10.73 & 96.82 \\*
 &  & $(240,400)$ & 1.9 & 50.57 & 50.57 & 50.57 & 76.45 & 17.26 & 17.25 & 17.24 & 85.25 & 11.65 & 11.66 & 11.64 & 98.86 \\
\end{longtable}\endgroup

Averaged over the 27 settings at each dimension, the adjusted-power
gain over $F_{n,p}$ is 3.95, 40.36 and 54.13 percentage points at
$p=50,500,1000$, respectively. All seven settings favoring $F_{n,p}$
occur at $p=50$ and $\rho_2=0.1$, with differences of at most 0.96
points.
\FloatBarrier

\subsection{Simulation 2. Unequal marginal variances}\label{sec:sim-d2}
In D2 the marginal standard deviations decrease from 1 to $1/p$ as
the coordinates of $h$ increase. The covariances coincide at
$\rho_2=0.1$ and differ at $\rho_2=0.5,0.9$. Table~\ref{tab:baseline-d2-size}
gives the empirical sizes. Across the 81 settings, $F_W$ and NR--3c
have AREs of 3.73\% and 3.89\%, compared with 7.65\% for $F_{n,p}$.

\begingroup\setstretch{1}
\fontsize{9}{9.7}\selectfont\setlength{\tabcolsep}{1.45pt}\setlength{\arrayrulewidth}{.25pt}\renewcommand{\arraystretch}{1.14}
\setlength{\LTcapwidth}{\linewidth}\setlength{\LTpre}{8pt}\setlength{\LTpost}{8pt}
\begin{longtable}{@{\extracolsep{\fill}}lrrrrrrrrrrrrrr@{}}
\caption{Empirical sizes for unequal marginal variances (in \%, Simulation~2).}\label{tab:baseline-d2-size} \\
\toprule
Model & $p$ & $(n_1,n_2)$ & \multicolumn{4}{c}{$\rho_2=0.1$} & \multicolumn{4}{c}{$\rho_2=0.5$} & \multicolumn{4}{c}{$\rho_2=0.9$} \\
\cmidrule(lr){4-7}\cmidrule(lr){8-11}\cmidrule(lr){12-15}
 &  &  & $T_{n,p}$ & $F_{n,p}$ & NR--3c & $F_W$ & $T_{n,p}$ & $F_{n,p}$ & NR--3c & $F_W$ & $T_{n,p}$ & $F_{n,p}$ & NR--3c & $F_W$ \\
\midrule
\endfirsthead
\multicolumn{15}{@{}l}{\small\textbf{Table~\thetable} (continued)} \\[2pt]
\toprule
Model & $p$ & $(n_1,n_2)$ & \multicolumn{4}{c}{$\rho_2=0.1$} & \multicolumn{4}{c}{$\rho_2=0.5$} & \multicolumn{4}{c}{$\rho_2=0.9$} \\
\cmidrule(lr){4-7}\cmidrule(lr){8-11}\cmidrule(lr){12-15}
 &  &  & $T_{n,p}$ & $F_{n,p}$ & NR--3c & $F_W$ & $T_{n,p}$ & $F_{n,p}$ & NR--3c & $F_W$ & $T_{n,p}$ & $F_{n,p}$ & NR--3c & $F_W$ \\
\midrule
\endhead
\bottomrule\noalign{\vskip 5pt}\endfoot
\bottomrule
\multicolumn{15}{@{}l@{}}{\makebox[0pt][l]{\parbox[t]{.98\linewidth}{\footnotesize The nominal level is 5\%. Each entry uses 10,000 replications. ARE is the average relative error of the 27 sizes in each column.}}} \\
\endlastfoot
1 ($N$) & 50 & $(30,50)$ & 5.97 & 5.69 & 5.45 & 5.23 & 5.69 & 5.41 & 5.23 & 5.11 & 5.84 & 5.41 & 5.32 & 5.39 \\*
 &  & $(120,200)$ & 5.25 & 5.17 & 4.76 & 4.85 & 5.04 & 4.98 & 4.66 & 4.33 & 5.50 & 5.33 & 5.12 & 4.92 \\*
 &  & $(240,400)$ & 5.63 & 5.58 & 5.14 & 5.19 & 5.27 & 5.20 & 4.82 & 4.72 & 5.51 & 5.47 & 5.29 & 5.21 \\
\noalign{\vskip 1pt}\cline{2-15}\noalign{\vskip 1pt}
1 ($N$) & 500 & $(30,50)$ & 5.84 & 5.68 & 5.27 & 5.07 & 5.69 & 5.46 & 4.99 & 5.19 & 6.31 & 6.02 & 5.31 & 5.35 \\*
 &  & $(120,200)$ & 5.55 & 5.49 & 5.03 & 5.16 & 5.56 & 5.52 & 4.96 & 5.17 & 5.36 & 5.28 & 4.42 & 5.01 \\*
 &  & $(240,400)$ & 5.57 & 5.54 & 5.02 & 5.21 & 5.47 & 5.46 & 4.80 & 4.84 & 5.44 & 5.42 & 4.62 & 4.79 \\
\noalign{\vskip 1pt}\cline{2-15}\noalign{\vskip 1pt}
1 ($N$) & 1000 & $(30,50)$ & 5.62 & 5.48 & 5.15 & 5.11 & 5.48 & 5.33 & 4.89 & 5.07 & 5.99 & 5.79 & 4.86 & 4.86 \\*
 &  & $(120,200)$ & 5.14 & 5.11 & 4.69 & 4.74 & 5.26 & 5.23 & 4.60 & 4.62 & 5.77 & 5.69 & 4.72 & 4.87 \\*
 &  & $(240,400)$ & 5.11 & 5.08 & 4.73 & 4.90 & 5.21 & 5.19 & 4.86 & 4.68 & 5.50 & 5.48 & 4.54 & 4.76 \\
\specialrule{.35pt}{1.5pt}{1.5pt}
2 ($t_4$) & 50 & $(30,50)$ & 5.55 & 5.26 & 5.07 & 5.08 & 5.59 & 5.22 & 5.06 & 4.85 & 5.73 & 5.39 & 5.35 & 5.17 \\*
 &  & $(120,200)$ & 5.54 & 5.45 & 5.03 & 5.11 & 5.17 & 5.06 & 4.68 & 4.76 & 5.23 & 5.14 & 4.87 & 4.27 \\*
 &  & $(240,400)$ & 5.04 & 4.96 & 4.63 & 4.76 & 5.21 & 5.16 & 4.81 & 4.88 & 4.99 & 4.96 & 4.78 & 4.60 \\
\noalign{\vskip 1pt}\cline{2-15}\noalign{\vskip 1pt}
2 ($t_4$) & 500 & $(30,50)$ & 5.69 & 5.44 & 4.84 & 5.18 & 5.99 & 5.75 & 5.28 & 5.30 & 5.65 & 5.41 & 4.78 & 4.66 \\*
 &  & $(120,200)$ & 5.28 & 5.22 & 4.86 & 5.00 & 5.51 & 5.46 & 4.94 & 4.94 & 5.32 & 5.21 & 4.37 & 4.96 \\*
 &  & $(240,400)$ & 5.41 & 5.38 & 4.89 & 4.69 & 5.63 & 5.63 & 4.99 & 4.91 & 5.49 & 5.47 & 4.79 & 4.81 \\
\noalign{\vskip 1pt}\cline{2-15}\noalign{\vskip 1pt}
2 ($t_4$) & 1000 & $(30,50)$ & 5.12 & 4.89 & 4.65 & 4.96 & 5.34 & 5.20 & 4.77 & 5.10 & 6.09 & 5.83 & 4.99 & 5.10 \\*
 &  & $(120,200)$ & 5.43 & 5.37 & 5.07 & 5.20 & 5.42 & 5.37 & 4.79 & 4.83 & 5.74 & 5.72 & 4.75 & 4.90 \\*
 &  & $(240,400)$ & 5.53 & 5.49 & 4.94 & 5.03 & 5.56 & 5.54 & 5.01 & 4.91 & 6.07 & 6.01 & 4.91 & 5.02 \\
\specialrule{.35pt}{1.5pt}{1.5pt}
3 ($\chi^2_1$) & 50 & $(30,50)$ & 5.42 & 5.08 & 4.89 & 5.19 & 5.36 & 5.00 & 4.79 & 5.06 & 5.48 & 5.09 & 5.05 & 5.11 \\*
 &  & $(120,200)$ & 5.03 & 4.90 & 4.54 & 4.51 & 5.41 & 5.33 & 4.96 & 4.86 & 5.16 & 5.09 & 4.85 & 4.62 \\*
 &  & $(240,400)$ & 5.03 & 4.99 & 4.61 & 4.40 & 5.29 & 5.27 & 4.98 & 4.79 & 5.09 & 5.07 & 4.82 & 4.79 \\
\noalign{\vskip 1pt}\cline{2-15}\noalign{\vskip 1pt}
3 ($\chi^2_1$) & 500 & $(30,50)$ & 5.58 & 5.44 & 5.10 & 5.12 & 5.52 & 5.25 & 4.83 & 5.03 & 5.70 & 5.48 & 4.92 & 4.63 \\*
 &  & $(120,200)$ & 5.56 & 5.51 & 5.00 & 5.01 & 5.66 & 5.64 & 5.07 & 4.98 & 5.81 & 5.71 & 4.83 & 5.23 \\*
 &  & $(240,400)$ & 5.39 & 5.37 & 4.88 & 5.32 & 5.43 & 5.40 & 4.86 & 4.83 & 5.60 & 5.59 & 4.78 & 4.74 \\
\noalign{\vskip 1pt}\cline{2-15}\noalign{\vskip 1pt}
3 ($\chi^2_1$) & 1000 & $(30,50)$ & 5.43 & 5.24 & 4.91 & 5.10 & 5.40 & 5.24 & 4.87 & 5.03 & 5.86 & 5.67 & 4.84 & 4.94 \\*
 &  & $(120,200)$ & 4.92 & 4.88 & 4.56 & 4.64 & 5.58 & 5.56 & 4.99 & 5.02 & 5.51 & 5.47 & 4.53 & 4.93 \\*
 &  & $(240,400)$ & 5.20 & 5.16 & 4.82 & 4.90 & 5.61 & 5.57 & 5.01 & 4.94 & 5.66 & 5.64 & 4.66 & 5.19 \\
\midrule
\multicolumn{3}{l}{ARE (\%)} & 8.14 & 6.38 & 3.80 & 3.67 & 9.15 & 7.01 & 2.83 & 3.27 & 12.16 & 9.57 & 5.04 & 4.24 \\
\end{longtable}\endgroup

At the original shift lengths, $F_W$ rejects every shifted sample at
both cutoffs (Tables~\ref{tab:current-2-alt_reject}
and~\ref{tab:current-2-crossfit_alt_reject}). At $p=50$ the adjusted powers of $F_{n,p}$ average
95.99\% over 27 settings, but in the Gaussian model with
$(n_1,n_2)=(120,200)$ and $\rho_2=0.9$ the nominal and adjusted
powers are 88.87\% and 83.60\%. At $p=500$ and $1000$, the minimum
adjusted powers over all four tests are 99.96\% and 99.97\%,
respectively (Table~\ref{tab:current-2-crossfit_alt_reject}).

\begingroup\setstretch{1}
\fontsize{9}{9.7}\selectfont\setlength{\tabcolsep}{1.45pt}\setlength{\arrayrulewidth}{.25pt}
\setlength{\LTcapwidth}{\linewidth}\setlength{\LTpre}{8pt}\setlength{\LTpost}{8pt}
\begin{longtable}{@{\extracolsep{\fill}}lrrrrrrrrrrrrrrr@{}}
\caption{Power at the nominal cutoff for the linear mean shift (in \%, Simulation~2).}\label{tab:current-2-alt_reject} \\
\toprule
Model & $p$ & $(n_1,n_2)$ & $\delta_*$ & \multicolumn{4}{c}{$\rho_2=0.1$} & \multicolumn{4}{c}{$\rho_2=0.5$} & \multicolumn{4}{c}{$\rho_2=0.9$} \\
\cmidrule(lr){5-8}\cmidrule(lr){9-12}\cmidrule(lr){13-16}
 &  &  &  & $T_{n,p}$ & $F_{n,p}$ & NR--3c & $F_W$ & $T_{n,p}$ & $F_{n,p}$ & NR--3c & $F_W$ & $T_{n,p}$ & $F_{n,p}$ & NR--3c & $F_W$ \\
\midrule
\endfirsthead
\multicolumn{16}{@{}l}{\small\textbf{Table~\thetable} (continued)} \\[2pt]
\toprule
Model & $p$ & $(n_1,n_2)$ & $\delta_*$ & \multicolumn{4}{c}{$\rho_2=0.1$} & \multicolumn{4}{c}{$\rho_2=0.5$} & \multicolumn{4}{c}{$\rho_2=0.9$} \\
\cmidrule(lr){5-8}\cmidrule(lr){9-12}\cmidrule(lr){13-16}
 &  &  &  & $T_{n,p}$ & $F_{n,p}$ & NR--3c & $F_W$ & $T_{n,p}$ & $F_{n,p}$ & NR--3c & $F_W$ & $T_{n,p}$ & $F_{n,p}$ & NR--3c & $F_W$ \\
\midrule
\endhead
\bottomrule\endfoot
\bottomrule
\multicolumn{16}{@{}l@{}}{\makebox[0pt][l]{\parbox[t]{.98\linewidth}{\footnotesize The nominal level is 5\%. Each entry uses 10,000 replications.}}} \\
\endlastfoot
1 ($N$) & 50 & $(30,50)$ & 1.5 & 100.00 & 100.00 & 99.99 & 100.00 & 99.74 & 99.63 & 99.55 & 100.00 & 96.45 & 94.95 & 94.92 & 100.00 \\*
 &  & $(120,200)$ & 0.7 & 100.00 & 100.00 & 100.00 & 100.00 & 99.63 & 99.54 & 99.14 & 100.00 & 89.83 & 88.87 & 86.44 & 100.00 \\*
 &  & $(240,400)$ & 0.5 & 100.00 & 100.00 & 100.00 & 100.00 & 99.91 & 99.91 & 99.73 & 100.00 & 93.87 & 93.55 & 90.76 & 100.00 \\
\noalign{\vskip 1pt}\cline{2-16}\noalign{\vskip 1pt}
1 ($N$) & 500 & $(30,50)$ & 4.0 & 100.00 & 100.00 & 100.00 & 100.00 & 100.00 & 100.00 & 100.00 & 100.00 & 100.00 & 100.00 & 100.00 & 100.00 \\*
 &  & $(120,200)$ & 2.0 & 100.00 & 100.00 & 100.00 & 100.00 & 100.00 & 100.00 & 100.00 & 100.00 & 100.00 & 100.00 & 100.00 & 100.00 \\*
 &  & $(240,400)$ & 1.3 & 100.00 & 100.00 & 100.00 & 100.00 & 100.00 & 100.00 & 100.00 & 100.00 & 100.00 & 100.00 & 100.00 & 100.00 \\
\noalign{\vskip 1pt}\cline{2-16}\noalign{\vskip 1pt}
1 ($N$) & 1000 & $(30,50)$ & 5.4 & 100.00 & 100.00 & 100.00 & 100.00 & 100.00 & 100.00 & 100.00 & 100.00 & 100.00 & 100.00 & 100.00 & 100.00 \\*
 &  & $(120,200)$ & 2.5 & 100.00 & 100.00 & 100.00 & 100.00 & 100.00 & 100.00 & 100.00 & 100.00 & 100.00 & 100.00 & 100.00 & 100.00 \\*
 &  & $(240,400)$ & 1.9 & 100.00 & 100.00 & 100.00 & 100.00 & 100.00 & 100.00 & 100.00 & 100.00 & 100.00 & 100.00 & 100.00 & 100.00 \\
\specialrule{.35pt}{1.5pt}{1.5pt}
2 ($t_4$) & 50 & $(30,50)$ & 1.5 & 99.64 & 99.52 & 99.54 & 100.00 & 98.96 & 98.69 & 98.59 & 100.00 & 95.18 & 93.46 & 93.48 & 100.00 \\*
 &  & $(120,200)$ & 0.7 & 99.88 & 99.86 & 99.78 & 100.00 & 98.85 & 98.68 & 98.09 & 100.00 & 88.86 & 87.99 & 85.85 & 100.00 \\*
 &  & $(240,400)$ & 0.5 & 99.91 & 99.91 & 99.90 & 100.00 & 99.73 & 99.71 & 99.39 & 100.00 & 92.71 & 92.30 & 89.30 & 100.00 \\
\noalign{\vskip 1pt}\cline{2-16}\noalign{\vskip 1pt}
2 ($t_4$) & 500 & $(30,50)$ & 4.0 & 100.00 & 100.00 & 100.00 & 100.00 & 99.96 & 99.96 & 99.96 & 100.00 & 99.96 & 99.96 & 99.96 & 100.00 \\*
 &  & $(120,200)$ & 2.0 & 99.99 & 99.99 & 99.99 & 100.00 & 99.99 & 99.99 & 99.99 & 100.00 & 99.99 & 99.99 & 99.99 & 100.00 \\*
 &  & $(240,400)$ & 1.3 & 100.00 & 100.00 & 100.00 & 100.00 & 100.00 & 100.00 & 100.00 & 100.00 & 99.98 & 99.98 & 99.98 & 100.00 \\
\noalign{\vskip 1pt}\cline{2-16}\noalign{\vskip 1pt}
2 ($t_4$) & 1000 & $(30,50)$ & 5.4 & 99.99 & 99.99 & 99.99 & 100.00 & 99.99 & 99.98 & 99.98 & 100.00 & 100.00 & 99.99 & 99.99 & 100.00 \\*
 &  & $(120,200)$ & 2.5 & 100.00 & 100.00 & 100.00 & 100.00 & 99.97 & 99.97 & 99.97 & 100.00 & 100.00 & 100.00 & 99.99 & 100.00 \\*
 &  & $(240,400)$ & 1.9 & 100.00 & 100.00 & 100.00 & 100.00 & 100.00 & 100.00 & 100.00 & 100.00 & 99.99 & 99.99 & 99.99 & 100.00 \\
\specialrule{.35pt}{1.5pt}{1.5pt}
3 ($\chi^2_1$) & 50 & $(30,50)$ & 1.5 & 99.89 & 99.85 & 99.81 & 100.00 & 99.17 & 98.87 & 98.73 & 100.00 & 94.93 & 93.34 & 93.26 & 100.00 \\*
 &  & $(120,200)$ & 0.7 & 99.99 & 99.99 & 99.96 & 100.00 & 99.19 & 99.11 & 98.52 & 100.00 & 88.66 & 87.62 & 85.34 & 100.00 \\*
 &  & $(240,400)$ & 0.5 & 100.00 & 100.00 & 99.97 & 100.00 & 99.86 & 99.83 & 99.59 & 100.00 & 92.53 & 92.24 & 89.51 & 100.00 \\
\noalign{\vskip 1pt}\cline{2-16}\noalign{\vskip 1pt}
3 ($\chi^2_1$) & 500 & $(30,50)$ & 4.0 & 100.00 & 100.00 & 100.00 & 100.00 & 100.00 & 100.00 & 100.00 & 100.00 & 100.00 & 100.00 & 100.00 & 100.00 \\*
 &  & $(120,200)$ & 2.0 & 100.00 & 100.00 & 100.00 & 100.00 & 100.00 & 100.00 & 100.00 & 100.00 & 100.00 & 100.00 & 100.00 & 100.00 \\*
 &  & $(240,400)$ & 1.3 & 100.00 & 100.00 & 100.00 & 100.00 & 100.00 & 100.00 & 100.00 & 100.00 & 100.00 & 100.00 & 100.00 & 100.00 \\
\noalign{\vskip 1pt}\cline{2-16}\noalign{\vskip 1pt}
3 ($\chi^2_1$) & 1000 & $(30,50)$ & 5.4 & 100.00 & 100.00 & 100.00 & 100.00 & 100.00 & 100.00 & 100.00 & 100.00 & 100.00 & 100.00 & 100.00 & 100.00 \\*
 &  & $(120,200)$ & 2.5 & 100.00 & 100.00 & 100.00 & 100.00 & 100.00 & 100.00 & 100.00 & 100.00 & 100.00 & 100.00 & 100.00 & 100.00 \\*
 &  & $(240,400)$ & 1.9 & 100.00 & 100.00 & 100.00 & 100.00 & 100.00 & 100.00 & 100.00 & 100.00 & 100.00 & 100.00 & 100.00 & 100.00 \\
\end{longtable}\endgroup

\begingroup\setstretch{1}
\fontsize{9}{9.7}\selectfont\setlength{\tabcolsep}{1.45pt}\setlength{\arrayrulewidth}{.25pt}
\setlength{\LTcapwidth}{\linewidth}\setlength{\LTpre}{8pt}\setlength{\LTpost}{8pt}
\begin{longtable}{@{\extracolsep{\fill}}lrrrrrrrrrrrrrrr@{}}
\caption{Size-adjusted power for the linear mean shift (in \%, Simulation~2).}\label{tab:current-2-crossfit_alt_reject} \\
\toprule
Model & $p$ & $(n_1,n_2)$ & $\delta_*$ & \multicolumn{4}{c}{$\rho_2=0.1$} & \multicolumn{4}{c}{$\rho_2=0.5$} & \multicolumn{4}{c}{$\rho_2=0.9$} \\
\cmidrule(lr){5-8}\cmidrule(lr){9-12}\cmidrule(lr){13-16}
 &  &  &  & $T_{n,p}$ & $F_{n,p}$ & NR--3c & $F_W$ & $T_{n,p}$ & $F_{n,p}$ & NR--3c & $F_W$ & $T_{n,p}$ & $F_{n,p}$ & NR--3c & $F_W$ \\
\midrule
\endfirsthead
\multicolumn{16}{@{}l}{\small\textbf{Table~\thetable} (continued)} \\[2pt]
\toprule
Model & $p$ & $(n_1,n_2)$ & $\delta_*$ & \multicolumn{4}{c}{$\rho_2=0.1$} & \multicolumn{4}{c}{$\rho_2=0.5$} & \multicolumn{4}{c}{$\rho_2=0.9$} \\
\cmidrule(lr){5-8}\cmidrule(lr){9-12}\cmidrule(lr){13-16}
 &  &  &  & $T_{n,p}$ & $F_{n,p}$ & NR--3c & $F_W$ & $T_{n,p}$ & $F_{n,p}$ & NR--3c & $F_W$ & $T_{n,p}$ & $F_{n,p}$ & NR--3c & $F_W$ \\
\midrule
\endhead
\bottomrule\noalign{\vskip 5pt}\endfoot
\bottomrule
\multicolumn{16}{@{}l@{}}{\makebox[0pt][l]{\parbox[t]{.98\linewidth}{\footnotesize Each of 10,000 shifted samples uses the test-specific 5\% cutoff estimated from the opposite null fold.}}} \\
\endlastfoot
1 ($N$) & 50 & $(30,50)$ & 1.5 & 99.98 & 99.98 & 99.98 & 100.00 & 99.34 & 99.33 & 99.38 & 100.00 & 92.86 & 92.85 & 93.07 & 100.00 \\*
 &  & $(120,200)$ & 0.7 & 100.00 & 100.00 & 100.00 & 100.00 & 99.57 & 99.57 & 99.62 & 100.00 & 83.61 & 83.60 & 83.68 & 100.00 \\*
 &  & $(240,400)$ & 0.5 & 100.00 & 100.00 & 100.00 & 100.00 & 99.83 & 99.83 & 99.87 & 100.00 & 86.38 & 86.39 & 86.61 & 100.00 \\
\noalign{\vskip 1pt}\cline{2-16}\noalign{\vskip 1pt}
1 ($N$) & 500 & $(30,50)$ & 4.0 & 100.00 & 100.00 & 100.00 & 100.00 & 100.00 & 100.00 & 100.00 & 100.00 & 100.00 & 100.00 & 100.00 & 100.00 \\*
 &  & $(120,200)$ & 2.0 & 100.00 & 100.00 & 100.00 & 100.00 & 100.00 & 100.00 & 100.00 & 100.00 & 100.00 & 100.00 & 100.00 & 100.00 \\*
 &  & $(240,400)$ & 1.3 & 100.00 & 100.00 & 100.00 & 100.00 & 100.00 & 100.00 & 100.00 & 100.00 & 100.00 & 100.00 & 100.00 & 100.00 \\
\noalign{\vskip 1pt}\cline{2-16}\noalign{\vskip 1pt}
1 ($N$) & 1000 & $(30,50)$ & 5.4 & 100.00 & 100.00 & 100.00 & 100.00 & 100.00 & 100.00 & 100.00 & 100.00 & 100.00 & 100.00 & 100.00 & 100.00 \\*
 &  & $(120,200)$ & 2.5 & 100.00 & 100.00 & 100.00 & 100.00 & 100.00 & 100.00 & 100.00 & 100.00 & 100.00 & 100.00 & 100.00 & 100.00 \\*
 &  & $(240,400)$ & 1.9 & 100.00 & 100.00 & 100.00 & 100.00 & 100.00 & 100.00 & 100.00 & 100.00 & 100.00 & 100.00 & 100.00 & 100.00 \\
\specialrule{.35pt}{1.5pt}{1.5pt}
2 ($t_4$) & 50 & $(30,50)$ & 1.5 & 99.51 & 99.49 & 99.51 & 100.00 & 98.45 & 98.39 & 98.52 & 100.00 & 90.55 & 90.45 & 91.01 & 100.00 \\*
 &  & $(120,200)$ & 0.7 & 99.76 & 99.76 & 99.78 & 100.00 & 98.63 & 98.62 & 98.63 & 100.00 & 85.67 & 85.76 & 85.92 & 100.00 \\*
 &  & $(240,400)$ & 0.5 & 99.92 & 99.92 & 99.92 & 100.00 & 99.58 & 99.58 & 99.59 & 100.00 & 91.37 & 91.38 & 91.43 & 100.00 \\
\noalign{\vskip 1pt}\cline{2-16}\noalign{\vskip 1pt}
2 ($t_4$) & 500 & $(30,50)$ & 4.0 & 100.00 & 100.00 & 100.00 & 100.00 & 99.96 & 99.96 & 99.96 & 100.00 & 99.96 & 99.96 & 99.96 & 100.00 \\*
 &  & $(120,200)$ & 2.0 & 99.99 & 99.99 & 99.99 & 100.00 & 99.99 & 99.99 & 99.99 & 100.00 & 99.99 & 99.99 & 99.99 & 100.00 \\*
 &  & $(240,400)$ & 1.3 & 100.00 & 100.00 & 100.00 & 100.00 & 100.00 & 100.00 & 100.00 & 100.00 & 99.98 & 99.98 & 99.98 & 100.00 \\
\noalign{\vskip 1pt}\cline{2-16}\noalign{\vskip 1pt}
2 ($t_4$) & 1000 & $(30,50)$ & 5.4 & 99.99 & 99.99 & 99.99 & 100.00 & 99.99 & 99.98 & 99.99 & 100.00 & 99.99 & 99.99 & 99.99 & 100.00 \\*
 &  & $(120,200)$ & 2.5 & 100.00 & 100.00 & 100.00 & 100.00 & 99.97 & 99.97 & 99.97 & 100.00 & 99.99 & 99.99 & 99.99 & 100.00 \\*
 &  & $(240,400)$ & 1.9 & 100.00 & 100.00 & 100.00 & 100.00 & 100.00 & 100.00 & 100.00 & 100.00 & 99.99 & 99.99 & 99.99 & 100.00 \\
\specialrule{.35pt}{1.5pt}{1.5pt}
3 ($\chi^2_1$) & 50 & $(30,50)$ & 1.5 & 99.85 & 99.82 & 99.85 & 100.00 & 98.88 & 98.87 & 98.89 & 100.00 & 93.00 & 92.96 & 93.27 & 100.00 \\*
 &  & $(120,200)$ & 0.7 & 99.98 & 99.98 & 99.98 & 100.00 & 98.56 & 98.55 & 98.59 & 100.00 & 86.09 & 86.07 & 86.60 & 100.00 \\*
 &  & $(240,400)$ & 0.5 & 100.00 & 100.00 & 100.00 & 100.00 & 99.50 & 99.50 & 99.50 & 100.00 & 91.09 & 91.08 & 91.16 & 100.00 \\
\noalign{\vskip 1pt}\cline{2-16}\noalign{\vskip 1pt}
3 ($\chi^2_1$) & 500 & $(30,50)$ & 4.0 & 100.00 & 100.00 & 100.00 & 100.00 & 100.00 & 100.00 & 100.00 & 100.00 & 100.00 & 100.00 & 100.00 & 100.00 \\*
 &  & $(120,200)$ & 2.0 & 100.00 & 100.00 & 100.00 & 100.00 & 100.00 & 100.00 & 100.00 & 100.00 & 100.00 & 100.00 & 100.00 & 100.00 \\*
 &  & $(240,400)$ & 1.3 & 100.00 & 100.00 & 100.00 & 100.00 & 100.00 & 100.00 & 100.00 & 100.00 & 100.00 & 100.00 & 100.00 & 100.00 \\
\noalign{\vskip 1pt}\cline{2-16}\noalign{\vskip 1pt}
3 ($\chi^2_1$) & 1000 & $(30,50)$ & 5.4 & 100.00 & 100.00 & 100.00 & 100.00 & 100.00 & 100.00 & 100.00 & 100.00 & 100.00 & 100.00 & 100.00 & 100.00 \\*
 &  & $(120,200)$ & 2.5 & 100.00 & 100.00 & 100.00 & 100.00 & 100.00 & 100.00 & 100.00 & 100.00 & 100.00 & 100.00 & 100.00 & 100.00 \\*
 &  & $(240,400)$ & 1.9 & 100.00 & 100.00 & 100.00 & 100.00 & 100.00 & 100.00 & 100.00 & 100.00 & 100.00 & 100.00 & 100.00 & 100.00 \\
\end{longtable}\endgroup

Table~\ref{tab:s-d2-strength} gives power for weaker linear shifts
under Gaussian sampling at $p=500$ and $(n_1,n_2)=(30,50)$. When
the standardized displacement in \eqref{eq:intro-displacement} is
$D(I_p)=0.50$, the gain of $F_W$ over
$F_{n,p}$ is 0.45 percentage points at $\rho_2=0.1$ and 41.15
points at $\rho_2=0.9$, with paired standard errors of 0.55 and
1.13 points, respectively.

\begin{table}[!htbp]\centering
\captionsetup{width=.91\linewidth}\caption{Rejection rates at empirical cutoffs for four strengths of the linear mean shift (in \%, Simulation~2).}
\label{tab:s-d2-strength}
\small\begin{tabular*}{.91\linewidth}{@{\extracolsep{\fill}}rrrrrrr@{}}\toprule
 & & \multicolumn{3}{c}{Rejection rate (\%)} &
     \multicolumn{2}{c}{Difference (pp)} \\
\cmidrule(lr){3-5}\cmidrule(l){6-7}
$\rho_2$ & $D(I_p)$ & $F_{n,p}$ & NR--3c & $F_W$ & $F_W-F_{n,p}$ & Paired SE \\
\midrule
0.1 & 0    &  4.45 &  4.55 &  4.15 & $-0.30$ & 0.42 \\
    & 0.25 &  6.80 &  6.95 &  6.55 & $-0.25$ & 0.47 \\
    & 0.50 & 10.00 & 10.15 & 10.45 &   $0.45$ & 0.55 \\
    & 1    & 18.55 & 18.70 & 26.35 &   $7.80$ & 0.73 \\
\addlinespace
0.9 & 0    &  5.90 &  5.90 &  6.15 &   $0.25$ & 0.62 \\
    & 0.25 &  7.75 &  7.70 & 20.60 &  $12.85$ & 0.89 \\
    & 0.50 & 10.10 & 10.05 & 51.25 &  $41.15$ & 1.13 \\
    & 1    & 18.00 & 17.90 & 98.60 &  $80.60$ & 0.88 \\
\bottomrule\end{tabular*}
\par\smallskip\begin{minipage}{.91\linewidth}\footnotesize
$D(I_p)=c_n\|\mu_2-\mu_1\|^2/\sqrt{2\tr(\Omega^2)}$.
The Gaussian samples have $p=500$, $(n_1,n_2)=(30,50)$ and $\rho_1=0.1$.
Each test uses its 5\% cutoff from 2,000 null samples and the same 2,000
independent evaluation samples at every strength. The rows with $D(I_p)=0$
give size. The last two columns give the power or size difference in percentage
points and its paired Monte Carlo standard error conditional on the cutoffs.
\end{minipage}
\end{table}

\FloatBarrier

\paragraph{External comparisons in the two original designs.}
Table~\ref{tab:s-cq-cellwise} gives the CQ sizes and nominal powers for
all 162 settings. At $(n_1,n_2)=(30,50)$ the five-method comparison
extends to all 10,000 replications at each of the 27 settings per design
(Table~\ref{tab:paired-comparison}). After size adjustment, CQ and $F_W$
have mean powers of 29.15\% and 58.43\% in D1 and 99.08\% and 100\% in D2.
\begingroup\setstretch{1}
\fontsize{10}{11}\selectfont\setlength{\tabcolsep}{1.25pt}
\setlength{\LTcapwidth}{\linewidth}\setlength{\LTpre}{8pt}\setlength{\LTpost}{8pt}
\begin{longtable}{@{\extracolsep{\fill}}lrrrrrrrrrrrrrrr@{}}
\caption{Empirical size and nominal power of $T_{\rm CQ}$ on 1,000 matched evaluations per setting (in \%, Simulations~1 and~2).}\label{tab:s-cq-cellwise} \\
\toprule
Model & $p$ & $(n_1,n_2)$ & $\delta_*$ & \multicolumn{4}{c}{$\rho_2=0.1$} & \multicolumn{4}{c}{$\rho_2=0.5$} & \multicolumn{4}{c}{$\rho_2=0.9$} \\
\cmidrule(lr){5-8}\cmidrule(lr){9-12}\cmidrule(lr){13-16}
 &  &  &  & \multicolumn{2}{c}{D1} & \multicolumn{2}{c}{D2} & \multicolumn{2}{c}{D1} & \multicolumn{2}{c}{D2} & \multicolumn{2}{c}{D1} & \multicolumn{2}{c}{D2} \\
 &  &  &  & Size & Power & Size & Power & Size & Power & Size & Power & Size & Power & Size & Power \\
\midrule
\endfirsthead
\multicolumn{16}{@{}l}{\small\textbf{Table~\thetable} (continued)} \\[2pt]
\toprule
Model & $p$ & $(n_1,n_2)$ & $\delta_*$ & \multicolumn{4}{c}{$\rho_2=0.1$} & \multicolumn{4}{c}{$\rho_2=0.5$} & \multicolumn{4}{c}{$\rho_2=0.9$} \\
\cmidrule(lr){5-8}\cmidrule(lr){9-12}\cmidrule(lr){13-16}
 &  &  &  & \multicolumn{2}{c}{D1} & \multicolumn{2}{c}{D2} & \multicolumn{2}{c}{D1} & \multicolumn{2}{c}{D2} & \multicolumn{2}{c}{D1} & \multicolumn{2}{c}{D2} \\
 &  &  &  & Size & Power & Size & Power & Size & Power & Size & Power & Size & Power & Size & Power \\
\midrule
\endhead
\bottomrule\endfoot
\bottomrule
\multicolumn{16}{@{}l@{}}{\makebox[0pt][l]{\parbox[t]{.98\linewidth}{\footnotesize D1 and D2 denote Simulations~1 and~2. Both use nominal level 5\%. Power uses the linear shift of length $\delta_*$. Models 1, 2 and 3 use Gaussian, standardized $t_4$ and standardized $\chi^2_1$ innovations, respectively.}}} \\
\endlastfoot
1 & 50 & $(30,50)$ & 1.5 & 6.1 & 60.4 & 6.6 & 100.0 & 7.3 & 31.7 & 8.4 & 100.0 & 7.5 & 19.8 & 7.5 & 99.0 \\*
 &  & $(120,200)$ & 0.7 & 6.5 & 52.2 & 5.8 & 100.0 & 6.5 & 29.1 & 7.2 & 100.0 & 6.8 & 17.1 & 8.1 & 98.6 \\*
 &  & $(240,400)$ & 0.5 & 6.3 & 54.6 & 8.1 & 100.0 & 5.9 & 27.0 & 6.0 & 100.0 & 6.8 & 20.1 & 5.5 & 99.6 \\
\cmidrule(l){2-16}
1 & 500 & $(30,50)$ & 4.0 & 7.8 & 63.1 & 5.3 & 100.0 & 8.2 & 24.1 & 6.6 & 100.0 & 6.4 & 15.6 & 7.6 & 100.0 \\*
 &  & $(120,200)$ & 2.0 & 7.6 & 59.7 & 6.8 & 100.0 & 7.3 & 23.9 & 5.1 & 100.0 & 7.0 & 16.9 & 6.9 & 100.0 \\*
 &  & $(240,400)$ & 1.3 & 6.2 & 52.9 & 6.3 & 100.0 & 6.3 & 18.7 & 6.4 & 100.0 & 5.8 & 15.7 & 6.0 & 100.0 \\
\cmidrule(l){2-16}
1 & 1000 & $(30,50)$ & 5.4 & 5.9 & 58.3 & 6.1 & 100.0 & 7.5 & 24.4 & 5.2 & 100.0 & 7.3 & 16.2 & 6.2 & 100.0 \\*
 &  & $(120,200)$ & 2.5 & 6.1 & 47.7 & 5.9 & 100.0 & 7.7 & 21.1 & 5.2 & 100.0 & 7.1 & 15.8 & 5.8 & 100.0 \\*
 &  & $(240,400)$ & 1.9 & 6.5 & 54.7 & 5.4 & 100.0 & 7.1 & 24.5 & 6.0 & 100.0 & 7.5 & 16.9 & 6.5 & 100.0 \\
\midrule
2 & 50 & $(30,50)$ & 1.5 & 5.4 & 60.5 & 7.8 & 100.0 & 7.9 & 29.2 & 7.4 & 99.8 & 5.9 & 20.4 & 6.6 & 98.9 \\*
 &  & $(120,200)$ & 0.7 & 6.0 & 54.0 & 8.2 & 100.0 & 7.3 & 29.2 & 6.8 & 99.7 & 8.2 & 18.1 & 6.7 & 98.2 \\*
 &  & $(240,400)$ & 0.5 & 5.8 & 51.4 & 6.3 & 100.0 & 7.5 & 26.4 & 5.9 & 100.0 & 6.8 & 18.7 & 6.1 & 99.6 \\
\cmidrule(l){2-16}
2 & 500 & $(30,50)$ & 4.0 & 7.8 & 58.6 & 6.9 & 100.0 & 8.5 & 26.8 & 6.8 & 100.0 & 7.0 & 18.1 & 7.0 & 100.0 \\*
 &  & $(120,200)$ & 2.0 & 4.9 & 61.5 & 6.8 & 100.0 & 6.9 & 24.6 & 6.1 & 100.0 & 7.4 & 17.4 & 7.5 & 100.0 \\*
 &  & $(240,400)$ & 1.3 & 6.4 & 51.0 & 6.0 & 100.0 & 6.5 & 20.7 & 7.5 & 100.0 & 6.2 & 15.6 & 7.5 & 100.0 \\
\cmidrule(l){2-16}
2 & 1000 & $(30,50)$ & 5.4 & 7.6 & 58.1 & 6.5 & 100.0 & 9.1 & 23.5 & 6.2 & 100.0 & 7.2 & 17.5 & 7.5 & 100.0 \\*
 &  & $(120,200)$ & 2.5 & 7.8 & 51.3 & 6.0 & 100.0 & 6.6 & 21.6 & 5.5 & 100.0 & 6.0 & 13.2 & 6.3 & 100.0 \\*
 &  & $(240,400)$ & 1.9 & 7.1 & 54.0 & 6.8 & 100.0 & 5.7 & 20.2 & 6.1 & 100.0 & 6.3 & 15.6 & 7.5 & 100.0 \\
\midrule
3 & 50 & $(30,50)$ & 1.5 & 6.7 & 60.7 & 5.9 & 100.0 & 5.2 & 30.2 & 7.4 & 100.0 & 8.0 & 21.3 & 6.8 & 99.2 \\*
 &  & $(120,200)$ & 0.7 & 6.8 & 52.3 & 5.2 & 100.0 & 7.5 & 28.3 & 5.6 & 99.9 & 7.3 & 19.0 & 6.1 & 98.7 \\*
 &  & $(240,400)$ & 0.5 & 6.3 & 53.2 & 7.1 & 100.0 & 5.8 & 26.7 & 6.5 & 100.0 & 6.9 & 17.8 & 5.5 & 99.5 \\
\cmidrule(l){2-16}
3 & 500 & $(30,50)$ & 4.0 & 8.1 & 62.7 & 6.5 & 100.0 & 6.3 & 24.2 & 6.9 & 100.0 & 8.3 & 16.0 & 6.3 & 100.0 \\*
 &  & $(120,200)$ & 2.0 & 8.6 & 58.8 & 7.0 & 100.0 & 8.2 & 21.9 & 7.0 & 100.0 & 8.7 & 15.9 & 7.5 & 100.0 \\*
 &  & $(240,400)$ & 1.3 & 7.7 & 55.8 & 7.4 & 100.0 & 6.4 & 19.2 & 5.7 & 100.0 & 6.7 & 15.2 & 7.1 & 100.0 \\
\cmidrule(l){2-16}
3 & 1000 & $(30,50)$ & 5.4 & 7.3 & 56.4 & 5.9 & 100.0 & 8.2 & 23.6 & 6.5 & 100.0 & 7.6 & 16.3 & 6.2 & 100.0 \\*
 &  & $(120,200)$ & 2.5 & 6.2 & 48.0 & 5.7 & 100.0 & 6.3 & 20.5 & 5.2 & 100.0 & 8.7 & 15.6 & 6.4 & 100.0 \\*
 &  & $(240,400)$ & 1.9 & 6.8 & 56.0 & 6.7 & 100.0 & 7.4 & 22.9 & 6.4 & 100.0 & 6.6 & 15.7 & 7.7 & 100.0 \\
\end{longtable}\endgroup

Table~\ref{tab:benchmark49} compares $F_{n,p}$, $F_W$ and CQ with
the coordinate-standardized test of \citet{SrivastavaKatayamaKano2013}
(SKK), the spike-adjusted test of \citet{AoshimaYata2018} (AY),
the randomization test of \citet{WangXu2022} (WX) and the weighted
bootstrap of \citet{ChenShiYanZhang2026} (Chen WB). At the original
linear shifts, we cross $p=50,500$ with $\rho_2=0.1,0.9$ under
Gaussian sampling at $(n_1,n_2)=(30,50)$. At each setting the seven
methods share the calibration and evaluation samples.
\begin{table}[!htbp]\centering\small
\captionsetup{width=.94\linewidth}\caption{Rejection rates (\%) on the same 10,000 evaluations per setting for the five tests at $(n_1,n_2)=(30,50)$.}\label{tab:paired-comparison}
\begin{tabular*}{.94\linewidth}{@{\extracolsep{\fill}}lrrrrrr@{}}\toprule
 & \multicolumn{3}{c}{Simulation 1 (shared spike)} & \multicolumn{3}{c}{Simulation 2 (unequal scales)} \\
\cmidrule(lr){2-4}\cmidrule(l){5-7}
Test & Size & Power & Adjusted power & Size & Power & Adjusted power \\\midrule
$T_{\rm CQ}$ & 7.15 & 34.46 & 29.15 & 6.75 & 99.87 & 99.08 \\
$T_{n,p}$ (NR--2c) & 6.06 & 32.01 & 29.09 & 5.66 & 99.40 & 98.97 \\
$F_{n,p}$ & 5.83 & 31.42 & 29.10 & 5.41 & 99.19 & 98.96 \\
NR--3c & 5.23 & 29.59 & 29.10 & 5.02 & 99.18 & 99.01 \\
$F_W$ & 4.94 & 58.26 & 58.43 & 5.07 & 100.00 & 100.00 \\
\bottomrule\end{tabular*}
\par\smallskip\begin{minipage}{.94\linewidth}\footnotesize Each design averages 27 settings formed by three innovation laws, three dimensions and three correlations. Size and nominal power use the 5\% cutoff. Adjusted power uses the two-fold calibration described in Section~\ref{sec:s-grid}.\end{minipage}
\end{table}

\begingroup\setstretch{1}
\small\setlength{\tabcolsep}{2pt}
\setlength{\LTcapwidth}{\linewidth}\setlength{\LTpre}{8pt}\setlength{\LTpost}{8pt}
\begin{longtable}{@{\extracolsep{\fill}}lrrlrrrrrrr@{}}
\caption{Empirical size and power of seven tests for the original linear alternatives (in \%, Simulations~1 and~2).}\label{tab:benchmark49} \\
\toprule
Design & $p$ & $\rho_2$ & Measure, cutoff & $F_{n,p}$ & $F_W$ & CQ & SKK & AY & WX & Chen WB \\ \midrule
\endfirsthead
\multicolumn{11}{@{}l}{\small\textbf{Table~\thetable} (continued)} \\[2pt]
\toprule
Design & $p$ & $\rho_2$ & Measure, cutoff & $F_{n,p}$ & $F_W$ & CQ & SKK & AY & WX & Chen WB \\ \midrule
\endhead
\bottomrule\noalign{\vskip 55pt}\endfoot
\bottomrule
\multicolumn{11}{@{}l@{}}{\makebox[0pt][l]{\parbox[t]{.98\linewidth}{\footnotesize Model 1, $(n_1,n_2)=(30,50)$ and $\rho_1=0.1$. The linear shift has length $\delta_*=1.5$ at $p=50$ and $4.0$ at $p=500$. Each setting uses 2,000 independent null draws for calibration and 2,000 further samples for evaluation. All methods use the same evaluation samples before and after the shift. Nominal entries use the 5\% cutoff. Adjusted entries use each method's empirical cutoff, with randomized ties. The Monte Carlo standard error conditional on the cutoff is 0.49 percentage points at 5\% and 1.12 at 50\%.}}} \\
\endlastfoot
D1 & 50 & 0.1 & Size, nominal & 4.80 & 4.35 & 5.55 & 5.60 & 6.05 & 4.85 & 4.25 \\*
 &  &  & Size, adjusted & 5.10 & 5.25 & 5.15 & 5.05 & 4.45 & 5.45 & 5.15 \\*
 &  &  & Power, nominal & 55.60 & 52.90 & 58.05 & 56.65 & 26.90 & 54.30 & 54.20 \\*
 &  &  & Power, adjusted & 56.90 & 56.30 & 56.90 & 55.25 & 21.70 & 56.00 & 56.40 \\
\addlinespace[2pt]
D1 & 50 & 0.9 & Size, nominal & 6.65 & 5.80 & 8.80 & 3.50 & 8.00 & 6.75 & 6.50 \\*
 &  &  & Size, adjusted & 6.45 & 5.95 & 6.50 & 6.50 & 6.20 & 6.05 & 6.50 \\*
 &  &  & Power, nominal & 19.10 & 27.80 & 22.35 & 12.15 & 43.65 & 18.75 & 18.75 \\*
 &  &  & Power, adjusted & 18.75 & 28.05 & 18.75 & 18.85 & 37.70 & 17.30 & 18.80 \\
\addlinespace[2pt]
D1 & 500 & 0.1 & Size, nominal & 6.40 & 5.10 & 7.05 & 6.00 & 5.00 & 5.60 & 5.25 \\*
 &  &  & Size, adjusted & 3.35 & 4.65 & 3.45 & 3.50 & 6.15 & 3.90 & 3.60 \\*
 &  &  & Power, nominal & 57.45 & 60.20 & 59.15 & 56.30 & 55.30 & 53.45 & 53.60 \\*
 &  &  & Power, adjusted & 46.75 & 57.90 & 47.20 & 46.80 & 59.55 & 49.65 & 46.50 \\
\addlinespace[2pt]
D1 & 500 & 0.9 & Size, nominal & 5.30 & 4.75 & 6.75 & 0.85 & 2.85 & 5.25 & 5.00 \\*
 &  &  & Size, adjusted & 5.05 & 3.80 & 5.10 & 4.90 & 3.95 & 5.20 & 4.80 \\*
 &  &  & Power, nominal & 15.35 & 84.10 & 18.80 & 4.25 & 67.55 & 15.45 & 15.15 \\*
 &  &  & Power, adjusted & 14.90 & 81.00 & 15.00 & 14.70 & 74.65 & 15.05 & 14.75 \\
\midrule
D2 & 50 & 0.1 & Size, nominal & 5.60 & 5.05 & 7.30 & 4.40 & 4.30 & 5.50 & 5.45 \\*
 &  &  & Size, adjusted & 4.85 & 5.00 & 4.80 & 4.30 & 4.10 & 5.05 & 5.40 \\*
 &  &  & Power, nominal & 100.00 & 100.00 & 100.00 & 100.00 & 100.00 & 100.00 & 100.00 \\*
 &  &  & Power, adjusted & 100.00 & 100.00 & 100.00 & 100.00 & 100.00 & 99.95 & 100.00 \\
\addlinespace[2pt]
D2 & 50 & 0.9 & Size, nominal & 5.55 & 4.70 & 6.90 & 2.40 & 4.55 & 5.45 & 5.10 \\*
 &  &  & Size, adjusted & 5.65 & 5.05 & 5.65 & 5.60 & 4.65 & 6.00 & 5.05 \\*
 &  &  & Power, nominal & 94.90 & 100.00 & 99.25 & 100.00 & 100.00 & 91.40 & 93.65 \\*
 &  &  & Power, adjusted & 95.90 & 100.00 & 96.25 & 100.00 & 100.00 & 94.20 & 93.45 \\
\addlinespace[2pt]
D2 & 500 & 0.1 & Size, nominal & 5.20 & 4.90 & 6.10 & 5.15 & 7.95 & 4.50 & 4.40 \\*
 &  &  & Size, adjusted & 4.30 & 4.40 & 4.30 & 4.10 & 5.60 & 4.95 & 4.00 \\*
 &  &  & Power, nominal & 100.00 & 100.00 & 100.00 & 100.00 & 100.00 & 100.00 & 100.00 \\*
 &  &  & Power, adjusted & 100.00 & 100.00 & 100.00 & 100.00 & 100.00 & 100.00 & 100.00 \\
\addlinespace[2pt]
D2 & 500 & 0.9 & Size, nominal & 5.65 & 4.85 & 6.80 & 2.80 & 10.10 & 5.55 & 5.05 \\*
 &  &  & Size, adjusted & 3.60 & 4.00 & 3.75 & 3.25 & 4.05 & 4.60 & 3.50 \\*
 &  &  & Power, nominal & 100.00 & 100.00 & 100.00 & 100.00 & 100.00 & 100.00 & 100.00 \\*
 &  &  & Power, adjusted & 100.00 & 100.00 & 100.00 & 100.00 & 100.00 & 100.00 & 100.00 \\
\end{longtable}\endgroup
In D1 at $\rho_2=0.9$, the ordering of $F_W$ and AY changed with
dimension. At $p=50$, AY attained 37.70\% adjusted power and $F_W$
28.05\%, with adjusted sizes of 6.20\% and 5.95\%.
At $p=500$, AY and $F_W$ attained 74.65\% and 81.00\% adjusted
power, with held-out null rejection rates of 3.95\% and 3.80\%.
Adjusted power ranged from 14.70\% to 15.05\% for the other five tests. In D2 the original shift gave
100\% adjusted power for all seven tests at $p=500$. The weaker
shifts in Section~\ref{sec:sim-direction} distinguish the tests more clearly.

\FloatBarrier

\makeatletter\@fpsep=8pt plus 2fil\makeatother

\subsection{Simulation 3. Direction of the mean difference}\label{sec:sim-direction}
Take $p=500$, $(n_1,n_2)=(30,50)$ and $\mu_2-\mu_1=\delta_*h$, where
$\|h\|=1$ and $c_n\delta_*^2=\{2\tr(\Omega^2)\}^{1/2}$. For every
direction $h$ the shift therefore increases the mean of the unweighted
numerator by one null standard deviation. We use D1 with $\rho_2=0.9$,
D2 with $\rho_2=0.1,0.9$, and three further covariance designs. D0 has $(\Sigma_1,\Sigma_2)=(I_p,2I_p)$. Let $v_1=p^{-1/2}\mathbf1_p$
and let $v_2,v_3,w$ complete an orthonormal set. With
$(\sigma_1^2,\sigma_2^2)=(1,2)$, the spiked designs are
\[
\begin{aligned}
 \mathrm{D3}:\quad &\Sigma_i=\sigma_i^2\bigl(I_p+p\textstyle\sum_{j=1}^3
 c_{ij}v_jv_j^\top\bigr),\quad c_1=(.4,.2,.1),\quad c_2=(.8,.4,.2),\\
 \mathrm{D4}:\quad &\Sigma_1=I_p+.5p\,v_1v_1^\top,\qquad
 \Sigma_2=2(I_p+.5p\,ww^\top).
\end{aligned}
\]
The shared-spike shift follows $v_1$ and a perpendicular shift is
orthogonal to every spike in its design. In D2, the standard-deviation-scaled (SD-scaled) shift has
$h_j\propto\varepsilon_jD_{jj}$ with independent random signs drawn
once and held fixed. Section~\ref{sec:s-direction} gives the harmonic vectors.

We evaluate $F_W$, $F_{n,p}$, NR--3c, SKK, AY, WX, Chen WB and
the adaptive ridge test of \citet{Li2020RHT} (ARHT).
WX uses 999 random sign vectors and Chen WB uses 1,000 Gaussian
multiplier draws per sample.

Table~\ref{tab:s-external-sizes} gives null rejection rates at nominal
and empirical cutoffs. Tables~\ref{tab:s-external-powers}
and~\ref{tab:direction} give the corresponding powers for all 13 shifts.

\begin{table}[!htbp]\centering
\caption{Empirical sizes at the nominal and empirical cutoffs (in \%, Simulation~3).}\label{tab:s-external-sizes}
\small\setlength{\tabcolsep}{2.5pt}
\begin{tabular*}{\linewidth}{@{\extracolsep{\fill}}lrlrrrrrrrr@{}}\toprule
 &  &  & \multicolumn{2}{c}{F-type tests} & \multicolumn{6}{c}{Other tests} \\
\cmidrule(lr){4-5}\cmidrule(l){6-11}
Design & $\rho_2$ & Cutoff & $F_{n,p}$ & $F_W$ & NR--3c & SKK & AY & ARHT & WX & Chen WB \\
\midrule
D0 &  & Nominal & 4.90 & 4.85 & 4.90 & 8.55 & 5.85 & 0.00 & 4.75 & 4.65 \\
 &  & Empirical & 4.80 & 4.80 & 4.80 & 4.80 & 4.90 & 5.55 & 4.95 & 5.00 \\
\addlinespace[2.5pt]
D1 & 0.9 & Nominal & 6.25 & 4.50 & 6.25 & 1.20 & 2.90 & 100.00 & 6.00 & 5.80 \\
 &  & Empirical & 5.65 & 4.15 & 5.55 & 5.20 & 4.75 & --- & 5.35 & 5.25 \\
\addlinespace[2.5pt]
D2 & 0.1 & Nominal & 4.85 & 5.05 & 4.55 & 5.50 & 8.15 & 5.70 & 4.70 & 4.40 \\
 &  & Empirical & 4.45 & 4.15 & 4.55 & 4.70 & 4.60 & 4.70 & 4.65 & 4.35 \\
\addlinespace[2.5pt]
 & 0.9 & Nominal & 5.90 & 5.30 & 4.90 & 3.05 & 10.75 & 100.00 & 5.10 & 5.40 \\
 &  & Empirical & 5.90 & 6.15 & 5.90 & 4.60 & 6.15 & --- & 5.15 & 5.70 \\
\addlinespace[2.5pt]
D3 &  & Nominal & 5.10 & 5.10 & 4.85 & 1.80 & 0.20 & 0.80 & 4.85 & 4.55 \\
 &  & Empirical & 4.30 & 4.80 & 4.30 & 4.55 & 6.05 & 4.55 & 4.60 & 4.55 \\
\addlinespace[2.5pt]
D4 &  & Nominal & 6.50 & 5.90 & 5.85 & 4.00 & 34.55 & 1.65 & 5.70 & 5.75 \\
 &  & Empirical & 4.05 & 4.80 & 4.15 & 4.30 & 4.40 & 4.35 & 4.00 & 4.10 \\
\bottomrule\end{tabular*}
\par\smallskip\begin{minipage}{\linewidth}\footnotesize $p=500$, $(n_1,n_2)=(30,50)$ and $\alpha=0.05$. Each entry uses 2,000 evaluation samples. Empirical cutoffs use 2,000 independent null samples. A dash marks an ARHT setting in which all calibration $p$-values were zero.\end{minipage}
\end{table}

\begin{table}[!htbp]\centering
\caption{Empirical powers by shift direction at the nominal cutoff (in \%, Simulation~3).}\label{tab:s-external-powers}
\small\setlength{\tabcolsep}{2.5pt}
\begin{tabular*}{\linewidth}{@{\extracolsep{\fill}}lrlrrrrrrrr@{}}\toprule
 &  &  & \multicolumn{2}{c}{F-type tests} & \multicolumn{6}{c}{Other tests} \\
\cmidrule(lr){4-5}\cmidrule(l){6-11}
Design & $\rho_2$ & Direction & $F_{n,p}$ & $F_W$ & NR--3c & SKK & AY & ARHT & WX & Chen WB \\
\midrule
D0 &  & Linear & 26.80 & 26.75 & 26.90 & 35.45 & 29.55 & 0.05 & 26.85 & 25.40 \\
\addlinespace[2.5pt]
D1 & 0.9 & Linear & 23.10 & 99.55 & 23.05 & 7.70 & 95.15 & 100.00 & 22.55 & 22.75 \\
 &  & Shared spike & 24.75 & 17.00 & 24.65 & 8.90 & 6.95 & 100.00 & 24.30 & 24.30 \\
 &  & Perpendicular & 14.00 & 100.00 & 13.90 & 2.75 & 100.00 & 100.00 & 14.95 & 13.85 \\
\addlinespace[2.5pt]
D2 & 0.1 & Linear & 19.70 & 29.45 & 18.60 & 100.00 & 29.70 & 90.15 & 18.75 & 17.90 \\
 &  & SD-scaled & 20.30 & 28.25 & 19.50 & 33.05 & 31.05 & 64.10 & 19.55 & 18.60 \\
\addlinespace[2.5pt]
 & 0.9 & Linear & 17.70 & 97.85 & 15.50 & 100.00 & 84.55 & 100.00 & 15.85 & 16.25 \\
 &  & SD-scaled & 18.35 & 93.75 & 15.80 & 16.95 & 81.90 & 100.00 & 16.40 & 16.65 \\
\addlinespace[2.5pt]
D3 &  & Shared spike & 24.95 & 18.75 & 24.15 & 14.20 & 0.50 & 7.50 & 24.75 & 24.00 \\
 &  & Perpendicular & 15.65 & 100.00 & 14.05 & 5.25 & 100.00 & 100.00 & 14.40 & 14.35 \\
\addlinespace[2.5pt]
D4 &  & Group 1 spike & 24.90 & 26.00 & 22.60 & 18.40 & 60.65 & 8.80 & 22.30 & 22.40 \\
 &  & Group 2 spike & 26.95 & 20.05 & 25.05 & 19.35 & 59.25 & 9.15 & 24.00 & 24.65 \\
 &  & Perpendicular & 18.25 & 88.85 & 15.60 & 9.90 & 99.95 & 99.25 & 15.40 & 15.15 \\
\bottomrule\end{tabular*}
\par\smallskip\begin{minipage}{\linewidth}\footnotesize $p=500$, $(n_1,n_2)=(30,50)$ and $\alpha=0.05$. Each entry uses 2,000 evaluation samples. The shift length is constant within each design. For an SD-scaled shift, the absolute coordinates are proportional to the marginal standard deviations.\end{minipage}
\end{table}

\begin{table}[!htbp]\centering
\caption{Size-adjusted powers by shift direction (in \%, Simulation~3).}\label{tab:direction}
\small\setlength{\tabcolsep}{2.5pt}
\begin{tabular*}{\linewidth}{@{\extracolsep{\fill}}lrlrrrrrrrr@{}}\toprule
 &  &  & \multicolumn{2}{c}{F-type tests} & \multicolumn{6}{c}{Other tests} \\
\cmidrule(lr){4-5}\cmidrule(l){6-11}
Design & $\rho_2$ & Direction & $F_{n,p}$ & $F_W$ & NR--3c & SKK & AY & ARHT & WX & Chen WB \\
\midrule
D0 &  & Linear & 26.70 & 26.75 & 26.65 & 25.45 & 27.15 & 24.75 & 27.40 & 26.35 \\
\addlinespace[2.5pt]
D1 & 0.9 & Linear & 21.80 & 99.50 & 21.80 & 21.05 & 96.90 & --- & 21.15 & 20.95 \\
 &  & Shared spike & 24.00 & 16.40 & 23.85 & 23.30 & 10.20 & --- & 22.85 & 22.85 \\
 &  & Perpendicular & 13.05 & 100.00 & 12.85 & 13.00 & 100.00 & --- & 13.25 & 12.50 \\
\addlinespace[2.5pt]
D2 & 0.1 & Linear & 18.55 & 26.35 & 18.70 & 100.00 & 20.60 & 87.30 & 18.60 & 17.45 \\
 &  & SD-scaled & 19.50 & 25.55 & 19.55 & 29.85 & 21.15 & 59.80 & 19.30 & 18.25 \\
\addlinespace[2.5pt]
 & 0.9 & Linear & 18.00 & 98.60 & 17.90 & 100.00 & 68.65 & --- & 16.15 & 17.80 \\
 &  & SD-scaled & 18.60 & 95.30 & 18.60 & 24.10 & 67.45 & --- & 16.80 & 18.70 \\
\addlinespace[2.5pt]
D3 &  & Shared spike & 22.75 & 17.90 & 22.70 & 23.25 & 7.30 & 21.65 & 24.10 & 23.75 \\
 &  & Perpendicular & 12.60 & 100.00 & 12.30 & 13.75 & 100.00 & 100.00 & 13.45 & 13.95 \\
\addlinespace[2.5pt]
D4 &  & Group 1 spike & 19.35 & 23.85 & 19.35 & 18.95 & 19.55 & 19.45 & 19.10 & 18.95 \\
 &  & Group 2 spike & 20.80 & 17.90 & 20.95 & 20.65 & 20.15 & 19.80 & 19.85 & 20.50 \\
 &  & Perpendicular & 11.15 & 84.95 & 11.10 & 11.10 & 94.50 & 99.95 & 10.90 & 10.35 \\
\bottomrule\end{tabular*}
\par\smallskip\begin{minipage}{\linewidth}\footnotesize $p=500$, $(n_1,n_2)=(30,50)$ and $\alpha=0.05$. Each entry uses 2,000 evaluation samples. Empirical cutoffs use 2,000 independent null samples. A dash marks an ARHT setting in which all calibration $p$-values were zero. The shift length is constant within each design. For an SD-scaled shift, the absolute coordinates are proportional to the marginal standard deviations.\end{minipage}
\end{table}

Across the six covariance settings, nominal sizes range from 4.50\%
to 5.90\% for $F_W$, from 4.70\% to 6.00\% for WX and from 4.40\%
to 5.80\% for Chen WB. In D1, after size adjustment, WX and Chen WB
each attain 22.85\% power along the spike, compared with 16.40\%
for $F_W$. For the perpendicular shift their respective powers are
13.25\%, 12.50\% and 100\%.
The published ARHT calibration assumes
equal covariance matrices. All its calibration $p$-values were
zero in D1 and D2 at $\rho_2=0.9$. Table~\ref{tab:arht-score-diagnostic}
gives the empirical size and power obtained by applying a cutoff
directly to the continuous ARHT statistic in these two settings.
\begin{table}[!htbp]\centering
\captionsetup{width=.83\linewidth}\caption{Empirical cutoffs, rejection counts and rejection rates for the continuous ARHT statistic when all bootstrap calibration $p$-values are zero (Simulation~3).}
\label{tab:arht-score-diagnostic}
\small\begin{tabular*}{.83\linewidth}{@{\extracolsep{\fill}}llrrr@{}}\toprule
Design & Direction & Score cutoff & Rejections & Rate (\%) \\
\midrule
D1 & Null            & 9.5466 &   89 & 4.45 \\
   & Linear          &        & 1999 & 99.95 \\
   & Shared spike    &        &  112 & 5.60 \\
   & Perpendicular   &        & 2000 & 100.00 \\
\addlinespace
D2 & Null            & 11.4738 &   91 & 4.55 \\
   & Linear          &         & 2000 & 100.00 \\
   & SD-scaled       &         & 2000 & 100.00 \\
\bottomrule\end{tabular*}
\par\smallskip\begin{minipage}{.83\linewidth}\footnotesize
Both designs have $\rho_2=0.9$. The cutoff is the 100th largest continuous score from 2,000 null calibration samples. Counts use the same 2,000 independent evaluation samples per design as the other directional comparisons.
\end{minipage}
\end{table}

On the same 2,000 D4 null samples, applying the fitted AY statistic
at the design's known common mean yields 54 rejections (2.70\%),
compared with 691 (34.55\%) at the empirical center used in the
microarray analysis of \citet{AoshimaYata2018} (their Section~S3).
The paired difference is 31.85 percentage points (standard error 1.04).
At empirical cutoffs, AY and $F_W$ both attain 100\% power
perpendicular to the common spikes in D1 and D3. In D4 the perpendicular
shift favors AY (94.50\% versus 84.95\%, paired Monte Carlo standard
error of the difference 0.79 percentage points). The held-out null rates
at these cutoffs are 4.40\% and 4.80\%, respectively. For the SD-scaled
shift in D2 at $\rho_2=0.9$, $F_W$ attains 95.30\% power and AY 67.45\%
(paired standard error 1.01 points).

The two F tests have nearly equal power under isotropy. In D1 and D3
the weighted test has greater power perpendicular to the shared spikes
and lower power along the leading spike. This reversal also occurs
when both ratios use the same contrasts and calibration. In D1,
replacing the identity weight in $F(I_p)$ by $A_W$ increases adjusted
power from 12.95\% to 100\% for a perpendicular shift and reduces it
from 22.45\% to 16.40\% for the aligned shift (Section~\ref{sec:s-direction}).
The two F tests also reverse order between the group-specific spikes
in D4. Along the first spike $F_W$ exceeds $F_{n,p}$ by 4.50 points
at $p=500$. For a shift of this strength along either spike,
the fixed-rank limit in \eqref{eq:multi-mixed-power} gives $F_W$
limiting power $\alpha$ and $F_{n,p}$ limiting power above $\alpha$.

In D2 the largest coordinates of the linear shift have the smallest
marginal variances. At $\rho_2=0.1$, SKK and $F_W$ have nominal sizes
of 5.50\% and 5.05\%, and adjusted powers of 100\% and 26.35\%.
At $\rho_2=0.9$ their adjusted powers reach 100\% and 98.60\%. For
$|h_j|\propto D_{jj}$ at $\rho_2=0.1$, ARHT has the highest adjusted
power (59.80\%). Under $\rho_2=0.9$, an empirical cutoff applied
directly to its continuous statistic gives 100\% power for this
scaled shift and a held-out null rejection rate of 4.55\%.

Section~\ref{sec:s-direction} gives the centering comparison for AY and details of the
external calibrations. In a separate check
of the published equal-correlation example of \citet{ChenShiYanZhang2026},
the Gaussian-multiplier estimate of power was 20.51\%, compared with
the reported 25.9\%.

Table~\ref{tab:s-default47} compares the recommended ten-order test
with the original F test and the single-order weighted test at nominal
and independently calibrated cutoffs.
Under isotropy, $p_{\rm both}$ rejected 2.70\% of the null samples at
the nominal cutoff. With independent null calibration, all three tests
attained about 27\% power for the linear shift.
At the empirical cutoffs in D1 with $(n_1,n_2)=(30,50)$, power for
an aligned shift was 16.40\% for $F_W$, 22.75\% for $p_{\rm both}$ and
24.00\% for $F_{n,p}$. The combined and weighted tests both attained
100\% power for a perpendicular shift at both sample sizes. The perpendicular shift in D4 favored weighting alone.
$F_W$ attained 84.95\% power and $p_{\rm both}$ 69.40\%.
Section~\ref{sec:s-direction} checks these comparisons at exactly matched empirical size.

\begin{table}[!htbp]\centering\small
\captionsetup{width=.93\linewidth}\caption{Null rejection rates and directional power for the two F tests and their ten-order combination (in \%, Simulation~3).}
\label{tab:s-default47}
\begin{tabular*}{.93\linewidth}{@{\extracolsep{\fill}}lllrrrrrr@{}}\toprule
 & & & \multicolumn{3}{c}{Nominal cutoff} & \multicolumn{3}{c}{Independent null calibration} \\
\cmidrule(lr){4-6}\cmidrule(l){7-9}
Design & $(n_1,n_2)$ & Shift & $F_{n,p}$ & $F_W$ & $p_{\rm both}$ & $F_{n,p}$ & $F_W$ & $p_{\rm both}$ \\ \midrule
D0 & $(30,50)$ & Null & 4.90 & 4.85 & 2.70 & 4.80 & 4.80 & 4.80 \\
 &  & Linear & 26.80 & 26.75 & 17.20 & 26.70 & 26.75 & 26.70 \\
\addlinespace[2pt]
D1 & $(30,50)$ & Null & 6.25 & 4.50 & 4.40 & 5.65 & 4.15 & 5.35 \\
 &  & Linear & 23.10 & 99.55 & 99.20 & 21.80 & 99.50 & 99.45 \\
 &  & Aligned & 24.75 & 17.00 & 19.45 & 24.00 & 16.40 & 22.75 \\
 &  & Perpendicular & 14.00 & 100.00 & 100.00 & 13.05 & 100.00 & 100.00 \\
\addlinespace[2pt]
D1 & $(60,100)$ & Null & 4.70 & 4.70 & 3.75 & 4.05 & 3.20 & 4.10 \\
 &  & Linear & 19.40 & 99.95 & 99.60 & 16.00 & 99.80 & 99.65 \\
 &  & Aligned & 21.25 & 15.70 & 15.75 & 18.05 & 13.25 & 16.80 \\
 &  & Perpendicular & 11.60 & 100.00 & 100.00 & 8.90 & 100.00 & 100.00 \\
\addlinespace[2pt]
D4 & $(30,50)$ & Null & 6.50 & 5.90 & 4.35 & 4.05 & 4.80 & 4.10 \\
 &  & Spike 1 & 24.90 & 26.00 & 20.40 & 19.35 & 23.85 & 19.70 \\
 &  & Spike 2 & 26.95 & 20.05 & 21.60 & 20.80 & 17.90 & 20.45 \\
 &  & Perpendicular & 18.25 & 88.85 & 72.55 & 11.15 & 84.95 & 69.40 \\
\bottomrule\end{tabular*}
\par\smallskip\begin{minipage}{.93\linewidth}\footnotesize Nominal cutoffs use the fitted $p$-values at 5\%. Independently calibrated cutoffs use ranks among 2,000 null draws. All entries use the same 2,000 evaluation draws within a panel, at $p=500$. The ten orders were fixed in advance. Each nonzero shift has standardized strength one.\end{minipage}\end{table}

\paragraph{Checking the single-spike calibration.}
Under isotropy the single-spike reference uses the largest sample
eigenvalue to calibrate fluctuations across all $p$ directions. At
$p=500$, increasing $(n_1,n_2)$
from $(30,50)$ to $(90,150)$ raised the null rejection rate of $p_A$
from 5.65\% to 22.10\% (Table~\ref{tab:stress47-main}).
At $p=2000$ and $(n_1,n_2)=(30,50)$ the same test was conservative.
The screen returned $p_W$ in every one of these samples.
In D1 all 2,000 evaluations retained the single-spike calibration,
with 4.60\% null rejection and powers of 18.70\% along the spike and
100\% perpendicular to it. In the three-spike D3 design it still
selected the single-spike branch on 30.20\% of samples. In D2 with equal covariances at
$(60,100)$, $p_A$ rejected 8.95\% of null samples and
$p_A^{\rm scr}$ rejected 5.15\%. Section~\ref{sec:s-direction} examines
selection near the threshold.

\begin{table}[!htbp]\centering\small
\caption{Null rejection rates and selection frequencies for the single-spike procedure (in \%, Simulation~3).}\label{tab:stress47-main}
\setlength{\tabcolsep}{3pt}
\begin{tabular*}{\linewidth}{@{\extracolsep{\fill}}llrrrrrrrl@{}}\toprule
 & & & \multicolumn{5}{c}{Null rejection at nominal 5\%} & & \\
\cmidrule(lr){4-8}
Design & $(n_1,n_2)$ & $p$ & $p_F$ & $p_W$ & $p_S$ & $p_A$ & $p_A^{\rm scr}$ & Selected & 95\% CI \\ \midrule
D0 & $(30,50)$ & 500 & 5.15 & 5.10 & 12.80 & 5.65 & 5.10 & 0.00 & (4.22, 6.15) \\
D0 & $(60,100)$ & 500 & 4.75 & 4.60 & 24.40 & 16.80 & 4.60 & 0.00 & (3.77, 5.61) \\
D0 & $(90,150)$ & 500 & 5.30 & 5.45 & 29.50 & 22.10 & 5.45 & 0.00 & (4.54, 6.53) \\
D0 & $(30,50)$ & 2000 & 3.95 & 4.10 & 3.30 & 2.15 & 4.10 & 0.00 & (3.32, 5.06) \\
\midrule
D1 & $(30,50)$ & 500 & 6.25 & 4.50 & 6.15 & 4.60 & 4.60 & 100.00 & (3.77, 5.61) \\
D2, $\rho_2=.1$ & $(30,50)$ & 500 & 4.85 & 5.05 & 11.45 & 5.70 & 5.05 & 0.00 & (4.17, 6.10) \\
D2, $\rho_2=.9$ & $(30,50)$ & 500 & 5.90 & 5.30 & 6.65 & 5.10 & 5.30 & 0.00 & (4.40, 6.37) \\
D3 & $(30,50)$ & 500 & 5.10 & 5.10 & 5.25 & 4.00 & 4.80 & 30.20 & (3.95, 5.83) \\
D4 & $(30,50)$ & 500 & 6.50 & 5.90 & 7.50 & 4.85 & 5.90 & 0.00 & (4.95, 7.02) \\
D2, $\rho_2=.1$ & $(60,100)$ & 500 & 4.70 & 5.15 & 14.70 & 8.95 & 5.15 & 0.00 & (4.26, 6.21) \\
D2, $\rho_2=.9$ & $(60,100)$ & 500 & 4.85 & 4.55 & 5.75 & 4.75 & 4.55 & 0.45 & (3.72, 5.55) \\
\bottomrule\end{tabular*}
\par\smallskip\begin{minipage}{\linewidth}\footnotesize
Each row uses the same 2,000 Gaussian null draws for every method.
Selected is the percentage of draws in which the screen retained $p_A$.
The interval is a pointwise 95\% Wilson interval for the screened rejection rate.
The four D0 rows use fresh draws. The other $(30,50)$ rows reuse the directional
experiment's evaluation samples, and the two $(60,100)$ D2 rows use fresh samples.
\end{minipage}\end{table}

Section~\ref{sec:s-constraints} varies the gate, ridge multiplier, training fraction and
choice of Fourier frequencies, one at a time. Across the seven choices
and three designs, nominal size ranges from 4.50\% to 5.45\%. Replacing
the squared gate by a linear gate lowers aligned power by 2.90 points in
Gaussian D1 (paired standard error 0.73), whereas increasing the training
fraction to two fifths raises linear-direction power by 3.20 points in
equal-correlation D2 (1.13).

Holding the statistic and the first two fitted moments fixed isolates
the contribution of the third cumulant. Matching numerator skewness
changed nominal size from 6.65\% to 5.10\% in D3 and from 7.30\% to
5.90\% in D4, but from 5.25\% to 4.50\% in D1. For either numerator fit, none of the 12,000 null decisions at
the 5\% level changed when denominator skewness was also matched. The largest adjusted-power difference between the joint
two-cumulant and three-cumulant fits was 0.60 percentage points
over the 13 shifts (Section~\ref{sec:s-direction}).

\FloatBarrier
\subsection{Simulation 4. Local power}\label{sec:local33}
For a local shift in D1, Theorem~\ref{thm:spike}(ii) gives limiting
power $\Phi(\kappa\varpi-z_{1-\alpha})$, where $\varpi$ is the fraction
of squared signal perpendicular to the spike. Set
$(\rho_1,\rho_2)=(0.1,0.9)$, $n_1/n=3/8$ and $\kappa=2$. Then
$\beta=0.6375$. For $u=p^{-1/2}\mathbf1_p$ and
$v_j=(-1)^j/\sqrt p$, the scaled shift applied to the second group is
\[
 \sqrt{c_n}(\mu_2-\mu_1)=\sqrt{2\beta\sqrt{2p}}\{\sqrt{1-\varpi}\,u+\sqrt\varpi\,v\},
 \qquad \varpi=0,0.25,0.50,0.75,1 .
\]
The triples $(n_1,n_2,p)=(30,50,500),(60,100,1414),(90,150,2598)$
lie on the sequence $p=2\operatorname{round}\{250(n/80)^{3/2}\}$,
which satisfies the growth conditions of the theorem.

\begin{figure}[!htbp]\centering
\includegraphics[width=.82\linewidth]{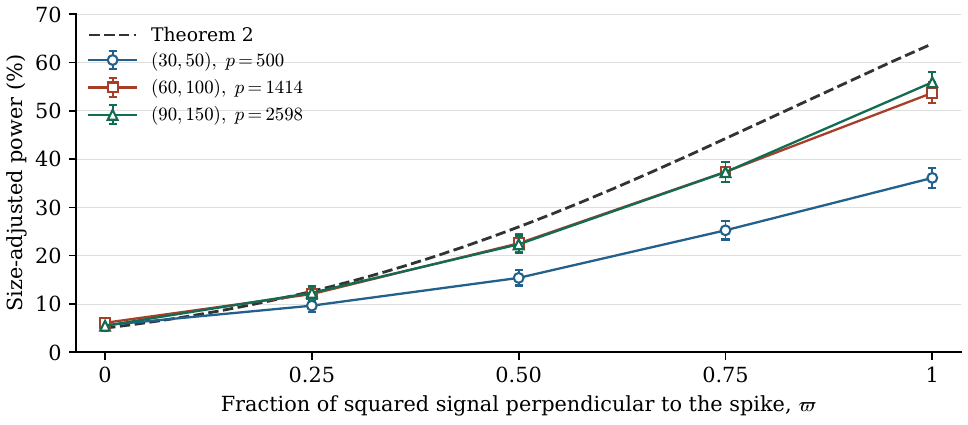}
\caption{Simulation 4. Size-adjusted power of $F_W$ by perpendicular
signal fraction $\varpi$. The dashed curve is the limit
$\Phi(2\varpi-z_{.95})$. Vertical bars extend $1.96$ Monte Carlo standard
errors on either side of each estimate, conditional on cutoffs
estimated from 2,000 independent null samples. Each estimate uses
2,000 evaluation samples.}
\label{fig:local33}
\end{figure}

Table~\ref{tab:s-local33} reports null rejection rates and power at
both cutoffs for $F_{n,p}$ and $F_W$. Figure~\ref{fig:local33} compares
the adjusted powers of $F_W$ with the limiting curve.

\begin{table}[!htbp]\centering
\caption{Empirical sizes and local powers for a common covariance spike (in \%, Simulation~4).}\label{tab:s-local33}
\small\setlength{\tabcolsep}{3pt}
\begin{tabular*}{\linewidth}{@{\extracolsep{\fill}}lrllrrrrrr@{}}\toprule
 & & & & & \multicolumn{5}{c}{Power at perpendicular signal fraction $\varpi$}\\
\cmidrule(l){6-10}
$(n_1,n_2)$ & $p$ & Cutoff & Test & Size & 0 & 0.25 & 0.50 & 0.75 & 1\\
\midrule
$(30,50)$ & 500 & Nominal & $F_{n,p}$ & 6.25 & 7.95 & 7.75 & 7.50 & 7.15 & 6.50\\
 &  &  & $F_W$ & 4.50 & 6.05 & 10.30 & 16.35 & 26.75 & 37.80\\
 &  & Empirical & $F_{n,p}$ & 5.65 & 7.60 & 7.35 & 7.00 & 6.60 & 6.10\\
 &  &  & $F_W$ & 4.15 & 5.60 & 9.65 & 15.40 & 25.25 & 36.10\\
\addlinespace[3pt]
$(60,100)$ & 1414 & Nominal & $F_{n,p}$ & 5.30 & 6.50 & 6.30 & 5.95 & 5.60 & 5.40\\
 &  &  & $F_W$ & 5.00 & 5.80 & 10.95 & 21.25 & 35.70 & 51.80\\
 &  & Empirical & $F_{n,p}$ & 4.85 & 6.05 & 5.75 & 5.35 & 5.20 & 5.05\\
 &  &  & $F_W$ & 5.55 & 6.10 & 12.05 & 22.55 & 37.35 & 53.70\\
\addlinespace[3pt]
$(90,150)$ & 2598 & Nominal & $F_{n,p}$ & 5.85 & 6.45 & 6.25 & 6.00 & 6.20 & 5.90\\
 &  &  & $F_W$ & 5.00 & 5.30 & 11.85 & 21.40 & 36.35 & 54.95\\
 &  & Empirical & $F_{n,p}$ & 5.55 & 6.05 & 6.10 & 5.80 & 5.95 & 5.85\\
 &  &  & $F_W$ & 5.10 & 5.50 & 12.30 & 22.35 & 37.30 & 55.90\\
\midrule
\multicolumn{3}{@{}l}{Asymptotic limit} & $F_{n,p}$ & 5.00 & 5.00 & 5.00 & 5.00 & 5.00 & 5.00\\
\multicolumn{3}{l}{} & $F_W$ & 5.00 & 5.00 & 12.61 & 25.95 & 44.24 & 63.88\\
\bottomrule\end{tabular*}
\par\smallskip\begin{minipage}{\linewidth}\footnotesize $\kappa=2$ and $\alpha=0.05$. Each empirical rate uses 2,000 evaluation samples. Empirical cutoffs use 2,000 independent null samples. The column $\varpi=0$ corresponds to a nonzero shift along the spike.\end{minipage}
\end{table}

Power for $F_W$ increases with $\varpi$ at all three sample sizes. Along the spike, adjusted powers for $F_W$
are 5.50--6.10\%, close to the limiting 5\%. Perpendicular to the
spike, adjusted power rises from 36.10\% to 53.70\% and 55.90\%,
still below the limiting 63.88\%. For $F_{n,p}$ the range is
5.05--7.60\% over all 15 combinations, with limiting power 5\%
at matched size.

On this sequence the spike estimation term $\sqrt p/n$ takes the
values $0.280$, $0.235$ and $0.212$ and decays as $n^{-1/4}$.
This term controls leakage of the spike into the weighted quadratic
form. The theorem gives a limit for power and does not give a rate for
the full difference between finite-sample and limiting power.

\FloatBarrier
\section{Application to whole-blood gene expression data}\label{sec:data}
\subsection{Comparison of patients and controls}\label{sec:clinical-observed}
The GSE152641 study introduced in Section~\ref{sec:intro} compares
whole-blood expression profiles from 24 healthy controls and 62 patients
sampled within 24 hours of hospital admission for COVID-19 \citep{Thair2021}.
We test whether the two groups have the same mean expression profile.
Let $b_{jk}$ be the read count for subject $j$ and gene $k$. We use
log counts per million (log CPM),
\[
 L_j=\sum_{k=1}^{20{,}460}b_{jk},\qquad
 y_{jk}=\log_2(1+10^6 b_{jk}/L_j),\qquad
 k\in\mathcal G=\left\{g:\sum_{j=1}^{86}\mathbf 1\{b_{jg}\ge10\}\ge24\right\}.
\]
The library sizes range from 6.77 to 23.38 million reads. The filter
retains $p=15{,}149$ genes, with root-mean-square difference
$\|\bar y_1-\bar y_2\|/\sqrt p=0.415$ between the sample mean profiles.
The estimated covariance $\widehat\Omega$ has rank at most 84, and
$\lambda_{\max}^2(\widehat\Omega)/\tr(\widehat\Omega^2)=0.520$.
Thus the leading direction accounts for over half the sum of squared
eigenvalues.

Table~\ref{tab:observed-main} gives results for log CPM and for
unnormalized log counts, $\log_2(1+b_{jk})$, on the same genes.
All five individual tests reject equality of mean profiles at the 5\%
level on both scales. For log CPM in the supplied subject order,
$F_W=6.485$. Before imposing the structural bounds, the fitted
degrees of freedom are 0.852 and 4.356. The bounds raise them to
1 and 17, respectively (Table~\ref{tab:s-patient-trace-bounds}).
The three-cumulant fit gives $p_W=6.96\times10^{-19}$, compared with
$3.04\times10^{-144}$ for the two-cumulant fit to the same ratio.
Both fits reject, as do the weighted tests for all 100 sampled orders.
Here $p/n^2=2.05$ and $\sqrt p/n=1.43$. These ratios and the binding
degrees-of-freedom bounds give little support for using the limiting
common-spike approximation to assign a magnitude to such extreme tails.
The weighted bootstrap of \citet{ChenShiYanZhang2026} yielded zero
exceedances in 10,000 Gaussian multiplier draws on each log scale,
giving a Monte Carlo $p$-value of $1/10{,}001$.

For the ten-order test, we used the original file row identifiers for the
first order and the same nine prespecified permutations on both scales.
On log CPM, $p_F<p_{\rm ord}$ and $p_{\rm both}=2p_F=5.08\times10^{-56}$.
On log counts, $p_{\rm ord}<p_F$ and $p_{\rm both}=2p_{\rm ord}
=5.26\times10^{-19}$. The first two eigenvalues of $\widehat\Omega$ on
log CPM account for 17.27\% and 8.93\% of its trace. Since both shares
are below $23^{-1/3}=0.352$, the screening rule in
\eqref{eq:spike-screen47} returns the single-order $p_W$.

\begin{table}[!htbp]\centering\small
\captionsetup{width=\linewidth}\caption{Tests of equal mean expression in 24 controls and 62 patients (15,149 genes).}\label{tab:observed-main}
\setlength{\tabcolsep}{2pt}\begin{tabular*}{\linewidth}{@{\extracolsep{\fill}}lrrrlrrrl@{}}\toprule
 & \multicolumn{4}{c}{Log CPM} & \multicolumn{4}{c}{Log counts} \\
\cmidrule(lr){2-5}\cmidrule(l){6-9}
Method & Statistic & $\widehat d_T$ & $\widehat d_S$ & $p$-value & Statistic & $\widehat d_T$ & $\widehat d_S$ & $p$-value \\
\midrule
$T_{\rm CQ}$ & 32.186 & --- & --- & $1.39\times10^{-227}$ & 6.416 & --- & --- & $7.00\times10^{-11}$ \\
$T_{n,p}$ & 45226.516 & 25.73 & --- & $2.45\times10^{-64}$ & 76775.926 & 11.46 & --- & $1.55\times10^{-15}$ \\
$F_{n,p}$ & 14.677 & 25.73 & 1464.45 & $2.54\times10^{-56}$ & 8.370 & 11.46 & 412.51 & $9.58\times10^{-14}$ \\
NR--3c & 2435.806 & 3.28 & --- & $2.62\times10^{-27}$ & 3907.193 & 1.63 & --- & $3.23\times10^{-8}$ \\
$F_W$ & 6.485 & 1.00 & 17.00 & $6.96\times10^{-19}$ & 5.323 & 1.00 & 17.00 & $2.92\times10^{-19}$ \\
\midrule
$p_{\rm ord}$ & --- & --- & --- & $7.94\times10^{-27}$ & --- & --- & --- & $2.63\times10^{-19}$ \\
$p_{\rm both}$ & --- & --- & --- & $5.08\times10^{-56}$ & --- & --- & --- & $5.26\times10^{-19}$ \\
\bottomrule\end{tabular*}
\par\smallskip\begin{minipage}{\linewidth}\footnotesize $T_{\rm CQ}$ is the standardized Chen--Qin statistic. $\widehat d_T$ and $\widehat d_S$ are fitted degrees of freedom. $p_{\rm ord}$ aggregates ten weighted fits and $p_{\rm both}$ combines this value with the original F tail. Both scales use the same genes, subject identifiers and ten orders. A dash marks an inapplicable entry.\end{minipage}
\end{table}

\subsection{Directional power in patient partitions}\label{sec:clinical-partitions}
To study power at a known displacement, we randomly partitioned the
62 patient profiles into groups of 24 and 38. We added
$\ell\delta_\star h$ to each profile in the second group, where $h$ is
a unit vector, $\ell\in\{0.5,1.5\}$ and
$c_n\delta_\star^2=\{2\tr(S_P^2)\}^{1/2}$.
Here $c_n=24\cdot38/62$ and $S_P$ is the sample covariance of
the 62 patient profiles.

The centered profiles span 61 dimensions. We formed two directions
from the same Gaussian vector by projecting it either off the first
ten patient principal components (PCs) or onto PCs 11--61, then
normalizing. The first has 99.73\% of its squared length in the null
space of $S_P$. The second lies entirely in the patient span.
The remaining directions are the observed patient minus control mean
difference and patient PC1, whose absolute cosine is 0.607.
We held the four directions fixed across partitions. The eight-method
comparison in Appendix~\ref{sec:s-patient} replaces the PC11--61
direction by a standard-deviation-scaled vector projected off PCs 1--10.

Table~\ref{tab:patient-geometry} compares four tests on the same 1,000
evaluation partitions. We first calibrated each test on 5,000 separately
drawn unshifted partitions. The resulting null rejection rates on the
evaluation partitions ranged from 5.1\% (ARHT) to 6.9\% ($F_W$).
For comparison at equal empirical size, we also ranked each shifted or
unshifted score against the unshifted scores of the other 999 evaluation
partitions. Each method then rejected exactly 50 of the 1,000 unshifted
partitions.

\begin{table}[!htbp]\centering\small
\captionsetup{width=.96\linewidth}\caption{Directional power (\%) on 1,000 evaluation partitions of the 62 patient profiles.}\label{tab:patient-geometry}
\setlength{\tabcolsep}{3pt}\begin{tabular*}{.96\linewidth}{@{\extracolsep{\fill}}lrrrrrrrr@{}}\toprule
 & \multicolumn{4}{c}{Shift length $0.5\delta_\star$} & \multicolumn{4}{c}{Shift length $1.5\delta_\star$} \\
\cmidrule(lr){2-5}\cmidrule(l){6-9}
Shift direction & $F_{n,p}$ & $F_W$ & $p_{\rm both}$ & ARHT & $F_{n,p}$ & $F_W$ & $p_{\rm both}$ & ARHT \\
\midrule
\multicolumn{9}{@{}l}{\itshape Independent rank calibration} \\
Perpendicular to PC1--10 & 8.1 & 24.7 & 12.6 & 94.0 & 63.1 & 100.0 & 100.0 & 100.0 \\
Restricted to PC11--61 & 8.1 & 22.4 & 12.4 & 15.0 & 62.3 & 100.0 & 100.0 & 51.7 \\
Observed mean difference & 8.6 & 12.0 & 9.9 & 12.6 & 51.4 & 90.0 & 82.2 & 100.0 \\
First patient PC & 10.2 & 7.8 & 10.5 & 8.6 & 48.7 & 20.4 & 46.3 & 39.8 \\
\midrule
\multicolumn{9}{@{}l}{\itshape Leave-one-out calibration at equal empirical size} \\
Perpendicular to PC1--10 & 7.6 & 17.2 & 11.4 & 92.2 & 59.3 & 100.0 & 100.0 & 100.0 \\
Restricted to PC11--61 & 7.3 & 16.8 & 11.0 & 14.5 & 58.7 & 99.8 & 99.9 & 49.7 \\
Observed mean difference & 8.2 & 9.1 & 8.9 & 11.7 & 49.2 & 83.9 & 80.1 & 100.0 \\
First patient PC & 10.0 & 5.9 & 9.7 & 7.8 & 47.0 & 15.0 & 45.0 & 38.5 \\
\bottomrule\end{tabular*}
\par\smallskip\begin{minipage}{.96\linewidth}\footnotesize Independent ranks use 5,000 separately drawn unshifted partitions. Held-out null rejection rates for $F_{n,p}$, $F_W$, $p_{\rm both}$ and ARHT are 5.7\%, 6.9\%, 5.8\% and 5.1\%, respectively. Leave-one-out ranks compare each score with the other 999 unshifted evaluation scores. Each method rejects 50 of 1,000 unshifted partitions.\end{minipage}
\end{table}

At 5\% empirical size and $\ell=1.5$, the combined test had 45.0\%
power along PC1, compared with 47.0\% for $F_{n,p}$ and 15.0\% for
$F_W$. Along the observed mean difference the respective powers were
80.1\%, 49.2\% and 83.9\%. At $\ell=0.5$, restricting the perpendicular
shift to the patient span reduced ARHT power from 92.2\% to 14.5\%.
The corresponding changes were from 17.2\% to 16.8\% for $F_W$ and
from 11.4\% to 11.0\% for $p_{\rm both}$. Switching between two sets of
prespecified orders at this same empirical size changed 58 of the 1,000
null decisions for the single-order test, 22 for $p_{\rm ord}$ and six
for $p_{\rm both}$ (Section~\ref{sec:s-order46}). These power and size
estimates are conditional on the observed patient panel and the chosen
directions. The case--control tests in Table~\ref{tab:observed-main}
use their fitted reference distributions.

\section{Concluding remarks}\label{sec:discussion}\label{sec:conclusion}
A large covariance eigenvalue can dominate the null variance of the
squared distance between two sample means. Weighting both components
of the F statistic reduces the contribution of this direction.
Under the common-spike model, Theorem~\ref{thm:spike} quantifies the
resulting gain for local shifts with a perpendicular component and the
loss for sufficiently large aligned shifts. If the spike direction is
known, projection off that direction has the same first-order local
power. Estimating $A_W$ from separate contrasts leaves the two weighted
quadratic forms conditionally independent under the Gaussian null with
unequal covariances. In Simulation~3, moving from two- to three-cumulant
fits at fixed $F_W$ changed size-adjusted power by at most 0.60
percentage points across 13 shifts. Changing the weight reversed the
power comparison between the parallel and perpendicular shifts.

When the signal direction is unknown, we recommend reporting
$p_{\rm both}$ in \eqref{eq:ord46}. Its unweighted component retains
sensitivity along a leading covariance direction, and its weighted
component uses ten prespecified subject orders. The combination
controls size under arbitrary dependence when its marginal $p$-values
are valid. With fitted marginal tails, its size depends on their
calibration. In the common-spike example of Appendix~\ref{app:combined46},
error in the unweighted tail raises the limiting size of the combined
test to 5.86\% at the nominal 5\% level. In the patient partitions at equal empirical size and the
larger shift, the combined test lost 2.0 percentage points relative to
the original F test along PC1 and 3.8 points relative to $F_W$ along
the observed mean difference. The corresponding cost varied with the
covariance and shift direction in the simulations.

When a single common spike is scientifically plausible, the screened
test in \eqref{eq:spike-screen47} uses the leading-eigenvalue
calibration if exactly one sample eigenvalue exceeds the prescribed
fraction of the trace. Otherwise it uses the single-order weighted
test. When exchangeable null replicates are available, ranks give a
finite-sample calibration. On one CPU thread the median times for an
original and a weighted fit, respectively, were 0.27 and 1.43 ms at
$(n,p)=(80,500)$ and 3.93 and 5.37 ms at $(86,15{,}149)$
(Section~\ref{sec:s-constraints}).

All fitted tests gave evidence of a difference between the mean
whole-blood profiles. The data provide little information about the
accuracy of their extreme fitted tails. The multiple-spike result in
Appendix~\ref{app:fixed-spikes} permits non-Gaussian fluctuations in the
spike subspace and assumes an independent Gaussian bulk and $p=o(n^2)$.
A theory allowing dependent non-Gaussian bulk coordinates when $p$ is
of order $n^2$ would address a regime closer to this study. For
$k$ groups or a general linear hypothesis, the numerator involves
several dependent mean contrasts. An extension would require their
joint covariance and estimators of its trace powers.

\paragraph{Data and code availability.}
The ancillary file \texttt{reproduction.zip} contains the GSE152641
expression matrix distributed with \texttt{HDNRA} \citep{Wang2026HDNRA},
the test implementations and the simulation records.
The archived decisions reproduce the rejection counts in all 162 settings
of Simulations~1 and~2. For the independent calibration samples, the
archive retains complete historical fits in 60 settings and fitted
tail probabilities in the remaining 102.
\FloatBarrier
\appendix
\numberwithin{equation}{section}
\section{Technical proofs and auxiliary results}\label{app:technical}
\subsection{Estimation of the trace parameters}\label{app:estimators}
\subsubsection{Covariance dispersion}
The estimates of $\tr(\Omega^2)$ and $(\tr\Omega)^2$ in
Section~\ref{sec:setting} are
\begin{align*}
 \hat\vartheta_i&=
 \frac{r_{iT}\{r_{iT}\tr(W_{iT}^2)-(\tr W_{iT})^2\}}{(r_{iT}-1)(r_{iT}+2)},\\
 \widehat Q_T&=\sum_i a_i^2\hat\vartheta_i+2a_1a_2\tr(W_{1T}W_{2T}),
 &\widehat T_{2,T}&=(\tr M)^2-2\sum_i a_i^2\hat\vartheta_i/r_{iT} .
\end{align*}
For $L=[\sqrt{a_1/r_{1T}}\,U_1^\top,\sqrt{a_2/r_{2T}}\,U_2^\top]$,
$M=LL^\top$ and
\[
 A_W=I_p-\eta^2L(\lambda I+L^\top L)^{-1}L^\top .
\]
All required products with $A_W$ thus use a linear solve of order $r_{1T}+r_{2T}$.

\subsubsection{Trace estimates for the reference law}
Let $G_{ij}=V_iAV_j^\top$ and $G_i=G_{ii}$. For $i\ne j$, define
\begin{gather*}
 s_i=\frac{\tr G_i}{r_i},\quad v_i=\frac{\|G_i\|_F^2}{r_i^2},\quad
 w_i=\frac{\tr(G_i^3)}{r_i^3},\quad
 v_{ij}=\frac{\|G_{ij}\|_F^2}{r_i r_j},\quad
 w_{iij}=\frac{\tr(G_iG_{ij}G_{ij}^\top)}{r_i^2r_j}.
\end{gather*}
Let $P_i=H_{iD}H_{iD}^\top$, $K_i=P_i\circ P_i$ (entrywise square)
and $D_i(G)$ be the vector of diagonal entries of $H_{iD}GH_{iD}^\top$.
On the space of symmetric $r_i\times r_i$ matrices, the orthogonal
projection onto $\{G:D_i(G)=0\}$ and its rank are
\[
 \Pi_i(G)=G-H_{iD}^\top\diag\{K_i^{-1}D_i(G)\}H_{iD},\qquad
 d_i=r_i(r_i+1)/2-n_i .
\]
We estimate $\theta_i=\tr(C_i^2)$ and $\psi_i=(\tr C_i)^2$ by
\[
 \hat\theta_i=\frac{\|\Pi_i(G_i)\|_F^2}{2d_i},\qquad
 \hat\psi_i=\hat\theta_i+\frac{r_i}{r_i-1}(s_i^2-v_i).
\]
The resulting estimates of the common first trace and the two second traces are
\begin{align*}
 \hat\kappa_1&=\Big(\sum_i a_i^2\hat\psi_i+2a_1a_2s_1s_2\Big)^{1/2},\\
 \hat\kappa_2&=\sum_i a_i^2\hat\theta_i+2a_1a_2v_{12},&
 \hat\tau_2&=\sum_i a_i^2\hat\theta_i/r_i .
\end{align*}
For $D(r)=(r-1)(r-2)(r+2)(r+4)$, put
\[
 \hat\gamma_i=\frac{r_i^4}{D(r_i)}
 \left(w_i-\frac{3s_iv_i}{r_i}+\frac{2s_i^3}{r_i^2}\right),\qquad
 \hat\gamma_{iij}=\frac{r_i(r_iw_{iij}-s_iv_{ij})}{(r_i-1)(r_i+2)} .
\]
Under Gaussian sampling the conditional expectations satisfy
\[
 E\!\left[(\hat\theta_i,\hat\gamma_i,\hat\gamma_{iij})\mid U_1,U_2\right]
 =\bigl(\tr(C_i^2),\tr(C_i^3),\tr(C_i^2C_j)\bigr).
\]
The third-order estimates are
\[
 \hat\kappa_3=\sum_i a_i^3\hat\gamma_i+
   3\sum_{i\ne j}a_i^2a_j\hat\gamma_{iij},\qquad
 \hat\tau_3=\sum_i a_i^3\hat\gamma_i/r_i^2 .
\]

\subsubsection{Bounds for the third traces}
For $\kappa_1>0$ and $r_*=\min_i r_i$, the population traces satisfy
\begin{equation}\label{eq:cap-pop}
 \frac{\kappa_2^2}{\kappa_1}\le\kappa_3\le\kappa_2^{3/2},\qquad
 \frac{\tau_2^2}{\kappa_1}\le\tau_3\le\frac{\tau_2^{3/2}}{\sqrt{r_*}} .
\end{equation}
For nonnegative weights $b_j$, Cauchy--Schwarz and monotonicity of
$\ell^s$ norms give
\[
 \left(\sum_j b_j^2\right)^2\le\left(\sum_j b_j\right)\left(\sum_j b_j^3\right),
 \qquad \sum_j b_j^3\le\left(\sum_j b_j^2\right)^{3/2}.
\]
Use $b_j=\omega_j$ for the numerator. For the denominator, the first
inequality counts each $a_i\omega_{ij}/r_i$ with multiplicity $r_i$.
Setting $x_{ij}=a_i\omega_{ij}/\sqrt{r_i}$ in the second gives
\[
 \tau_3=\sum_{i,j}x_{ij}^3/\sqrt{r_i}
 \le r_*^{-1/2}\Big(\sum_{i,j}x_{ij}^2\Big)^{3/2}
 =\tau_2^{3/2}/\sqrt{r_*}.
\]
Writing $[x]_l^u=\min\{u,\max(l,x)\}$, truncate the raw estimates as
\begin{equation}\label{eq:two-caps}
 \widetilde\kappa_3=[\hat\kappa_3]_{\hat\kappa_2^2/\hat\kappa_1}^{\hat\kappa_2^{3/2}},
 \qquad
 \widetilde\tau_3=[\hat\tau_3]_{\hat\tau_2^2/\hat\kappa_1}^{\hat\tau_2^{3/2}/\sqrt{r_*}} .
\end{equation}
For positive fitted moments, $s_i^2\ge v_i$ and $s_1s_2\ge v_{12}$
follow from positive semidefiniteness. Thus
\[
 r_*\hat\tau_2\le\sum_i a_i^2\hat\theta_i\le\hat\kappa_2
 \le\hat\kappa_1^2 ,
\]
so both truncation intervals are nonempty. Numerical integration of
\eqref{eq:pval} permits a common rescaling by $\hat\kappa_1$.
For $u_i=s_i^2-v_i$ and $e_i=64\epsilon_{\rm mach}\max(s_i^2,v_i)$,
the implementation uses $\max(u_i,0)$ when $u_i\ge-e_i$. It sets
$p_W=1$ for a nonfinite input, a failed or nonfinite fit, or either of
\[
 \min_i(u_i+e_i)<0,\qquad
 \min\{\lambda,\widehat T_{2,T},S(A_W),\hat\kappa_1^2,
                 \hat\kappa_2,\hat\tau_2\}\le0 .
\]

\subsection{Trace estimates and critical values under Gaussian sampling}\label{app:third-traces}
Write $m=\hat\kappa_1$, $Q=\hat\kappa_2$, $B=\hat\tau_2$. Condition on the
training contrasts. For Gaussian observations, the weighted reserved rows
$z_{il}$ are independent $N_p(0,C_i)$ vectors. The moment identities
below also apply when $C_i$ is singular.

\emph{Second traces.}
Put $\theta_i=\tr(C_i^2)$ and omit the group index on $r_i$ below.
For symmetric, traceless $D$, the Gaussian fourth-moment identity gives
\[
 E\langle D,G_i\rangle=0,\qquad
 E\langle D,G_i\rangle^2=2\theta_i\|D\|_F^2.
\]
The range of $\Pi_i$ is traceless because
$\tr(H_{iD}DH_{iD}^\top)=\tr D$. Its defining constraints have Gram
matrix $K_i=P_i\circ P_i$. Since $P_i^2=P_i$ and $(P_i)_{jj}=r/n_i>1/2$,
\[
 (K_i)_{jj}=(r/n_i)^2>
 r/n_i-(r/n_i)^2=\sum_{l\ne j}(K_i)_{jl}.
\]
Thus $\operatorname{rank}(K_i)=n_i$. Summing over an orthonormal basis
of the range of $\Pi_i$ gives $E\|\Pi_iG_i\|_F^2=2d_i\theta_i$.
The off-diagonal projection $P_{\rm off}$ and $\Pi_i$ omit $r-1$ and
$n_i-1$ dimensions, respectively, of the traceless symmetric space. Hence
\begin{align*}
 E\big|\|\Pi_i G_i\|_F^2-\|P_{\rm off}G_i\|_F^2\big|
   &\le 2\theta_i(n_i+r-2),\\
 U_i^{(2)}=\frac{\|P_{\rm off}G_i\|_F^2}{r(r-1)}
   &=\frac{\sum_{k\ne l}(z_{ik}^\top z_{il})^2}{r(r-1)},&
 E U_i^{(2)}&=\theta_i,\qquad
 \operatorname{Var}(U_i^{(2)})\le C\theta_i^2/r .
\end{align*}
For the variance bound, disjoint row pairs are independent and
$E(x^\top y)^4\le9\{\tr(D_xD_y)\}^2$ for independent centered
Gaussian vectors with covariances $D_x,D_y$. Since $2d_i/r^2\to1$,
$\hat\theta_i/\theta_i\to_P1$ for positive targets. The same pair count
gives $\operatorname{Var}(v_{12})\le C\{\tr(C_1C_2)\}^2/r_*$ and
$E v_{12}=\tr(C_1C_2)$, including a zero target.

\emph{Third traces.}
For distinct independent rows $x,y,z$ let
$H=(x^\top y)(y^\top z)(z^\top x)$. Then
$E H=\tr(D_xD_yD_z)$. The estimators in Appendix~\ref{app:estimators}
are obtained by conditioning the distinct-row averages on the group
sample covariances. To see this for a single group put $G=ZZ^\top$,
$g_j=\tr(G^j)$,
$A_G=\sum_kG_{kk}(G^2)_{kk}$ and $B_G=\sum_kG_{kk}^3$. The sum over
ordered distinct triples is $g_3-3A_G+2B_G$. Averaging over row
rotations given $Z^\top Z$ gives
\[
 E(A_G\mid Z^\top Z)=\frac{g_1g_2+2g_3}{r+2},\qquad
 E(B_G\mid Z^\top Z)=\frac{g_1^3+6g_1g_2+8g_3}{(r+2)(r+4)}.
\]
Hence the conditional average is $\hat\gamma_i$. For the mixed
triple put $S_j=\sum_l z_{jl}z_{jl}^\top/r_j$ and
$K=\sum_k\|z_{ik}\|^2 z_{ik}^\top S_j z_{ik}$. The corresponding
rotation average $E_{\rm rot}$ gives
\[
 E_{\rm rot} K=\frac{r^2(s_i v_{ij}+2w_{iij})}{r+2},\qquad
 \frac{r^2 w_{iij}-E_{\rm rot}K}{r(r-1)}=\hat\gamma_{iij}.
\]
For independent Gaussian $x,y$, conditioning on $x$ yields
$E(x^\top y)^6=15E(x^\top D_yx)^3\le225\{\tr(D_xD_y)\}^3$. By
H\"older's inequality,
\[
 EH^2\le225\tr(D_xD_y)\tr(D_yD_z)\tr(D_zD_x).
\]
For $D_i=a_iC_i$ each trace is at most $q$. For any fixed ordered triple, at most a fraction $9/r_*$ of the
ordered triples in the same estimator share a row with it.
Triples with disjoint rows are independent, and conditioning on the
sample covariances cannot increase variance. With $b_i=a_i^2\theta_i/r_i$,
the triangle inequality therefore gives
\[
 \|\hat\kappa_3-\kappa_3\|_2\le Cq^{3/2}/\sqrt{r_*},\qquad
 \|\hat\tau_3-\tau_3\|_2\le C\sum_i b_i^{3/2}/r_i
                         \le C\tau_2^{3/2}/r_* ,
\]
where $\|\cdot\|_2$ denotes the conditional $L^2$ norm.

\emph{Fitted critical value.}
Suppose $m/t,Q/q\to_P1$ and $B/Q,\widetilde\kappa_3/Q^{3/2}\to_P0$.
Under the fitted law, conditionally on its parameters,
\[
 \hat d_T=Q^3/\widetilde\kappa_3^2\to_P\infty,\qquad
 \frac{R_T-m}{\sqrt{2Q}}\overset d=
 \frac{\chi^2_{\hat d_T}-\hat d_T}{\sqrt{2\hat d_T}},\qquad
 E_{\rm fit}\frac{(R_S-m)^2}{2Q}=B/Q.
\]
Thus the first standardized component has a standard normal limit and
the second tends to zero. Since $Q\le m^2$, $R_S/m\to1$ under the
fitted law in probability. The identity
\[
 \frac{t}{\sqrt{2q}}\left(\frac{R_T}{R_S}-1\right)
 =\frac{t}{m}\frac{m}{R_S}\sqrt{\frac Qq}
   \left(\frac{R_T-m}{\sqrt{2Q}}-\frac{R_S-m}{\sqrt{2Q}}\right)
\]
gives uniform convergence in probability of the fitted cdf to $\Phi$
on this scale. Hence $t(\widehat c_\alpha-1)/\sqrt{2q}\to_P z_{1-\alpha}$.
Both truncations preserve the first two fitted moments.

\subsection{Proofs of Theorems~\ref{thm:bounded} and~\ref{thm:spike}}\label{app:derand}
\subsubsection{A Gaussian comparison for both spectral regimes}
Let $x_{ij}=x_{ij,G}+x_{ij,E}$, with $x_{ij,E}=e_{ij}$ under
Condition~\ref{cond:gausspert} and $x_{ij,E}=P_E x_{ij}$ under
Condition~\ref{cond:spikebulk}. Let $\mathcal C$ be the $\sigma$-field generated by all $x_{ij,E}$ and the
training contrasts of $x_{ij,G}$. The weight $A$ is $\mathcal C$-measurable. Write
$A^{1/2}g=g_G+g_E$ for the weighted centered mean and
$Z_{iG}+Z_{iE}=\sqrt{a_i}V_i A^{1/2}$ for the reserved contrasts.
Given $\mathcal C$, $g_G$ and the rows of $Z_{1G}$ and $Z_{2G}$ are
independent, with covariance matrices $C_G=D_1+D_2$ and
$D_i=a_iA^{1/2}\operatorname{Cov}(x_{ij,G})A^{1/2}$ for the mean and
group-$i$ rows, respectively.
Put $t_G=\tr C_G$, $q_G=\tr(C_G^2)$. The two regimes below satisfy
\begin{align*}
 q_G&\asymp_P\nu_n^2,& \nu_n/t_G&\to_P0,& \|C_G\|_{\rm op}&\le D=o(\nu_n),\\
 t-t_G&=o_P(\nu_n),& q/q_G&\to_P1,&
 \|g_E\|^2+\sum_i\|Z_{iE}\|_F^2/r_i&=O_P(v),\quad v=o(\nu_n).
\end{align*}
The conditional variances of $g_G^\top g_E$ and
$\langle Z_{iG},Z_{iE}\rangle/r_i$ are at most
$D\|g_E\|^2$ and $D\|Z_{iE}\|_F^2/r_i^2$, respectively.
For $S_G=\sum_i\|Z_{iG}\|_F^2/r_i$ this gives
\begin{align*}
 g^\top Ag&=\|g_G\|^2+o_P(\nu_n),&
 S(A)&=S_G+o_P(\nu_n),\\
 E(S_G\mid\mathcal C)&=t_G,&
 \operatorname{Var}(S_G\mid\mathcal C)&=2\sum_i\tr(D_i^2)/r_i
                                            \le 2q_G/r_* .
\end{align*}
The Gaussian numerator satisfies the Lyapunov condition since
$\tr(C_G^3)/q_G^{3/2}\le D/\sqrt{q_G}\to_P0$.
It follows that $(g^\top Ag-S)/\sqrt{2q}\Rightarrow N(0,1)$ and
$(S-t)/\sqrt q\to_P0$. For $s^\top As=O_P(\nu_n)$, the Gaussian and
exceptional parts of $s^\top Ag$ are respectively
$O_P(\sqrt{D\nu_n})$ and $O_P(\sqrt{v\nu_n})$, by conditional variance
and Cauchy--Schwarz. Therefore
\begin{equation*}
 \frac{t(F_W-1)}{\sqrt{2q}}
 =\frac{t}{S}\frac{g^\top Ag-S}{\sqrt{2q}}
  +\frac{s^\top As}{\sqrt{2q}}+o_P(1).
\end{equation*}

For the fitted moments put
$H_{ij}=\sqrt{a_ia_j}G_{ij}/\sqrt{r_ir_j}$ and
$J_i=H_{ii}-\tr(H_{ii})I/r_i$. A superscript $G$ denotes use of the
Gaussian rows at the same $A$. The exceptional product has norm
$\|Z_{iE}Z_{jE}^\top\|_F/\sqrt{r_ir_j}=O_P(v)$.
For the mixed products,
\[
 E\!\left[\frac{\|Z_{iG} Z_{jE}^\top\|_F^2}{r_ir_j}\,\middle|\,
 \mathcal C\right]\le D\frac{\|Z_{jE}\|_F^2}{r_j},\qquad
 \max_{i,j}\|H_{ij}-H_{ij}^G\|_F=O_P(v+\sqrt{Dv})=o_P(\nu_n).
\]
Also $E(\|H_{12}^G\|_F^2\mid\mathcal C)=\tr(D_1D_2)$ and
$E(\|J_i^G\|_F^2\mid\mathcal C)\le(1+1/r_i)\tr(D_i^2)$.
Since $\Pi_i(I)=0$, the second traces can be written
\[
 a_i^2\hat\theta_i=\frac{r_i^2}{2d_i}\|\Pi_i(J_i)\|_F^2,\qquad
 a_1a_2 v_{12}=\|H_{12}\|_F^2 .
\]
Replacing their blocks by Gaussian blocks changes each by $o_P(\nu_n^2)$.
By the Gaussian estimates above and $\sum_i\tr(D_i^2)\ge q_G/2$,
$Q/q\to_P1$ and $0<B\le Q/r_*$ with probability tending to one.
Furthermore
\[
 m^2-S^2=\sum_i\left(a_i^2\hat\theta_i-
              \frac{r_i}{r_i-1}\|J_i\|_F^2\right)=O_P(\nu_n^2),
 \qquad m/t\to_P1 .
\]
The two weighted cubic estimates have the exact representations
\[
 a_i^3\hat\gamma_i=\frac{r_i^4}{D(r_i)}\tr(J_i^3),\qquad
 a_i^2a_j\hat\gamma_{iij}
 =\frac{r_i^2}{(r_i-1)(r_i+2)}\tr(J_iH_{ij}H_{ij}^\top).
\]
By $|\tr(XYZ)|\le\|X\|_F\|Y\|_F\|Z\|_F$, replacing one block at a
time costs $o_P(\nu_n^3)$. Appendix~\ref{app:third-traces} gives
\[
 \hat\kappa_3=\tr(C_G^3)+O_P(\nu_n^3/\sqrt{r_*})+o_P(\nu_n^3),\quad
 \tr(C_G^3)\le Dq_G,\quad
 0\le\frac{\widetilde\kappa_3}{Q^{3/2}}\le
 \max\!\left\{\frac{\hat\kappa_3}{Q^{3/2}},\frac{\sqrt Q}{m}\right\}\to_P0 .
\]
This verifies the four limits used in the fitted critical value calculation.

\subsubsection{Diffuse spectra}
\noindent\textbf{Proofs of Theorem~\ref{thm:bounded}(i) and Theorem~\ref{thm:spike}(i).}
Take $\nu_n=N_\Omega$, $D=D_\Omega$, $v=\max_i a_i E\|e_{ij}\|^2$.
The exceptional covariance has trace at most $2v=o(\nu_n)$. Hence some
Gaussian training contrast has positive variance, and $\tr M>0$
almost surely for large $p$. From $\hat\vartheta_i\le(\tr W_{iT})^2$,
\[
 \widehat T_{2,T}\ge(1-2/\min_i r_{iT})(\tr M)^2>0,\qquad 0\prec A\preceq I.
\]
Fix $L>4/c$ and let $P$ be the spectral projection of $M$ on
$(L\lambda,\infty)$. Using $\tr M=p\lambda$ and Condition~\ref{cond:diffuse},
\[
 \operatorname{rank}P\le p/L,\quad A\succeq(I-P)/(1+L),\quad
 \tr(P\Omega)\le \sqrt{p/L}\,\nu_n\le\tfrac12\tr\Omega .
\]
Consequently $\tr\Omega/[2(1+L)]\le t\le\tr\Omega$ and
$t^2/p\le q\le\nu_n^2$, so $q\asymp\nu_n^2$ and $\nu_n/t\to0$.
Writing $C=A^{1/2}\Omega A^{1/2}$ and $C_E=C-C_G\succeq0$, contraction gives
\[
 \|C_G\|_{\rm op}\le D,\quad t-t_G=\tr C_E\le2v,\quad
 0\le q-q_G=\tr\{C_E(C+C_G)\}\le4Dv .
\]
The expected unweighted exceptional energies, with group factors
$a_i$ included, are $O(v)$ for the mean and averaged residuals;
$A\preceq I$ gives the same stochastic bound after weighting. The
Gaussian comparison proves Theorem~\ref{thm:bounded}(i). For the two
statistics separately it gives
\begin{align*}
 s^\top As/\sqrt{2q}\to_P\kappa
 &\ \Longrightarrow\ t(F_W-1)/\sqrt{2q}\Rightarrow N(\kappa,1),\\
 \|s\|^2/(\sqrt{2}\,N_\Omega)\to\kappa_I
 &\ \Longrightarrow\ (\tr\Omega)(F_{n,p}-1)/(\sqrt{2}\,N_\Omega)
                       \Rightarrow N(\kappa_I,1).
\end{align*}
The second implication follows by taking $A=I_p$ and using all $n_i-1$
residual contrasts. Evaluating the two limits at their respective null
quantiles proves Theorem~\ref{thm:spike}(i).\hfill$\square$

\subsubsection{A common spike}
\noindent\textbf{Proofs of Theorem~\ref{thm:bounded}(ii) and Theorem~\ref{thm:spike}(ii)--(iii).}
Use $LL^\top=M$ as in Appendix~\ref{app:estimators}, and put
$\ell^\top=u^\top L$. For group $i$, let $h_j$ be its standardized spike
scores and $P_T=H_{iT}H_{iT}^\top$. Its diagonal is $r_{iT}/n_i$, so
\[
 \frac{h^\top P_T h}{r_{iT}}
 =\frac{1}{n_i}\sum_j h_j^2+
   \frac{1}{r_{iT}}\sum_{j\ne l}(P_T)_{jl} h_jh_l\ \to_P\ 1.
\]
Uniform integrability gives the weak law for the first term. The
second has mean zero and variance at most $2\tr(P_T^2)/r_{iT}^2=2/r_{iT}$.
It follows that $\|\ell\|^2/p\to_P\gamma$. With $r_{\min,T}=\min_i r_{iT}$,
the training formulas give
\begin{align*}
 \tr M&=O_P(p),& \tr(M^2)&\ge\|\ell\|^4,&
 \widehat Q_T-\tr(M^2)&=O_P(p^2/r_{\min,T}),\\
 \widehat T_{2,T}&\le (\tr M)^2,&
 \lambda&=O_P(1),&
 1-\eta^2&=O_P(p^{-1}) .
\end{align*}
Indeed $\widehat T_{2,T}\ge(1-2/r_{\min,T})(\tr M)^2$ and
$1+\hat\xi=p\widehat Q_T/\widehat T_{2,T}$ is bounded below by a
positive constant times $p$ with arbitrarily high probability.

Set $L_0=P_{u^\perp}L$, $L_B=P_{E^\perp}L$ and $D_n=p/n+k$.
In bulk coordinates the $p-1-k$ rows of $L_B$ are Gaussian with
independent entries of column variances comparable to $1/n$.
Gaussian singular-value bounds \citep{DavidsonSzarek2001} give
\[
 c p/n\le\lambda_{\min}(L_B^\top L_B)\le
 \lambda_{\max}(L_B^\top L_B)\le C p/n
\]
with probability tending to one. Since
$\|L_0-L_B\|_F^2=O_P(k)$, $\|L_0^\top L_0\|_{\rm op}=O_P(D_n)$ and
$D_n=o(\sqrt p)$. The inverse formula for the spike row gives
\[
 u^\top A_Ru=\{1+\ell^\top(L_0^\top L_0+\lambda I)^{-1}\ell\}^{-1}
 \le\frac{\|L_0^\top L_0+\lambda I\|_{\rm op}}{\|\ell\|^2}
 =O_P(D_n/p),\qquad u^\top Au=O_P(D_n/p).
\]
For deterministic $x\perp u$,
$E\|L^\top x\|^2=\beta\|x\|^2$ and
$x^\top(I-A)x\le \|L^\top x\|^2/\lambda_{\min}(L_B^\top L_B)
=O_P(n/p)\|x\|^2$.
Decomposing $s$ along and perpendicular to $u$, the cross term is
bounded by $2|u^\top s|\sqrt{(u^\top Au)\|P_{u^\perp}s\|^2}$.
Thus $s^\top As/\|s\|^2\to_P\varpi$ on the local scale.

For $D_i=a_i\beta_i A^{1/2}P_{E^\perp}A^{1/2}$,
$0\preceq C_G/\beta\preceq I$ and
\[
 \operatorname{rank}(I-C_G/\beta)\le r_{1T}+r_{2T}+1+k=o(p),\qquad
 \frac{t_G}{\beta p},\ \frac{q_G}{\beta^2p}\ \to_P\ 1.
\]
In the exceptional subspace, the unweighted squared energies in the
spike and its $k$ orthogonal coordinates have orders $O_P(p)$ and
$O_P(k)$, for the mean and each group's averaged residual energy. By
the squared triangle inequality their weighted sum is
$O_P(p\,u^\top Au+k)=O_P(D_n)$. Also
\[
 \tr C_E=O_P(D_n),\qquad
 0\le q-q_G=2\tr(C_G C_E)+\tr(C_E^2)=O_P(D_n+D_n^2)=o_P(p).
\]
The Gaussian comparison now applies with
$(\nu_n,D,v)=(\sqrt p,\max_i\beta_i,D_n)$, proving
Theorem~\ref{thm:bounded}(ii). In Theorem~\ref{thm:spike}(ii)
the standardized drift tends to $\kappa\varpi$. In part (iii),
$s^\top As=\|s\|^2 u^\top Au=O_P(D_n)=o_P(\sqrt q)$.

For the original statistic the full residual projector also has
constant diagonal. The preceding score decomposition with $r_{iT}=n_i-1$,
and the Gaussian bulk trace bound, give
$\tr(\widehat\Omega)/p=\beta+\sum_i a_i\gamma_i+o_P(1)$.
The scalar Lindeberg condition follows from uniform integrability of
the squared spike scores. Hence, writing $\beta_\infty=\lim_n\beta$,
\[
 F_{n,p}\Rightarrow\frac{\beta_\infty+\gamma X}{\beta_\infty+\gamma},
 \qquad
 X\sim
 \begin{cases}
 \chi^2_1,&H_0\text{ or the local shifts in (ii)},\\
 \chi^2_1(h_{\parallel}/\gamma),&\text{the parallel shifts in (iii)} .
 \end{cases}
\]
Indeed the perpendicular numerator energy divided by $p$ tends to
$\beta_\infty$ in both cases. The upper tails at the null quantile give
the stated powers.\hfill$\square$

\subsubsection{A fixed number of subject orderings}\label{app:repeated-orders}
In the diffuse regime let $\Omega_G=\sum_i a_i\operatorname{cov}(x_{ij,G})$
and let $g_0$ be the unweighted centered Gaussian mean contrast. Suppose
$(r_{1T}+r_{2T})\|\Omega_G\|_{\rm op}^2=o\{\tr(\Omega_G^2)\}$. This holds
for $n/p\to0$, bounded spectra and $\tr(\Omega_G^2)\asymp p$.
For order $o$, let $\mathcal C_o$ denote the $\sigma$-field generated by
the exceptional observations and the Gaussian training contrasts for this
order. Then $D_o=I-A_o$ is $\mathcal C_o$-measurable,
$0\preceq D_o\preceq I$ and $\operatorname{rank}(D_o)\le r_{1T}+r_{2T}$. Thus
\begin{align*}
 \operatorname{Var}(g_0^\top D_o g_0\mid\mathcal C_o)
 &=2\tr\{(D_o\Omega_G)^2\}\le 2(r_{1T}+r_{2T})\|\Omega_G\|_{\rm op}^2,\\
 0\le \tr(\Omega_G^2)-\tr\{(A_o\Omega_G)^2\}
 &\le 2(r_{1T}+r_{2T})\|\Omega_G\|_{\rm op}^2 .
\end{align*}
Thus for each fixed order, the leading standardized centered statistic
equals the following order-independent variable up to $o_P(1)$,
\[
 \begin{cases}
 (\|g_0\|^2-\tr\Omega_G)/\sqrt{2\tr(\Omega_G^2)},
     &\text{under the diffuse condition above},\\[2pt]
 (\|P_{E^\perp}g\|^2-\beta(p-k-1))/(\beta\sqrt{2p}),
     &\text{under the common-spike conditions}.
 \end{cases}
\]
For the second expression, the same rank bound applies on the Gaussian
bulk subspace. The matrix $A_o$ has the same marginal law for each
prespecified order, so convergence of the drift to a deterministic limit
in one order gives the same limit in every order. For fixed $K$, a finite union bound gives
these convergences simultaneously. Uniform fitted-cdf convergence,
$\min_{o\le K}p_o\le(\prod_{o=1}^K p_o)^{1/K}\le\max_{o\le K}p_o$,
and continuity at the threshold give the asserted rejection probability.

\subsection{Ratio-tail approximation and estimation of the critical value}\label{app:ratio-proof}
\noindent\textbf{Proof of Theorem~\ref{thm:ratio-tail}.}
Throughout the proof we condition on the training contrasts and the subject order, denoted by $\mathcal U$. For one component
$Y=\sum_j w_j Z_j^2$, suppress the subscript $k$ in
\eqref{eq:fourth-cumulant-gap}. Its population fit has scale
$\theta$, degrees of freedom $d=v/\theta^2\ge1$
and shift $b_1-b_2^2/b_3\ge0$. In particular $S,R_S>0$ almost surely.
With $\Pr(J=j)=w_j^2/v$ and $W=w_J$,
\[
 EW=\theta,\qquad v E(W-\theta)^2=\Delta .
\]
Let $L,L_0$ denote the continuous log characteristic functions of
$Y-EY,R_k-EY$ that vanish at zero. Differentiating and expanding the
resolvent about $EW$ gives
\begin{align*}
 L'(t)-L_0'(t)
 &=-2tv\{E(1-2itW)^{-1}-(1-2it\theta)^{-1}\}\\
 &=-2tv(2it)^2 E\!\left[
   \frac{(W-\theta)^2}{(1-2itW)(1-2it\theta)^2}\right],
 & |L(t)-L_0(t)|&\le\int_0^{|t|}8\Delta s^3\,ds=2\Delta t^4 .
\end{align*}

Write $\varphi_x,\psi_x$ for the characteristic functions of
$T-xS,R_T-xR_S$ and $M_x(t)=\max(|\varphi_x(t)|,|\psi_x(t)|)$.
Independence within each pair and equality of the centering terms give
\[
 |\log\varphi_x(t)-\log\psi_x(t)|\le 2D_xt^4,\qquad
 |\varphi_x(t)-\psi_x(t)|\le 2M_x(t)\min(1,D_xt^4),
 \qquad D_x=\Delta_T+x^4\Delta_S .
\]
The latter bound uses $|e^u-e^v|\le\max(|e^u|,|e^v|)\min(2,|u-v|)$.
Each modulus is $\prod_j(1+4a_j^2t^2)^{-h_j/4}$ with
$h_j\ge1$, $0\le a_j\le\ell_x$ and $\sum_j h_j a_j^2=V_x$. Hence
\[
 \prod_j(1+4a_j^2t^2)^{h_j}
 \ge\max\{1+4V_xt^2,\ (1+4\ell_x^2t^2)^{\nu_x}\},
\]
by Bernoulli's inequality and concavity of $z\mapsto\log(1+4t^2 z)$.
Since $\{F_W>x\}=\{T-xS>0\}$ and both signed differences have continuous
laws, inversion at zero \citep{GilPelaez1951} yields
\begin{equation}\label{eq:ratio-inversion}
 \begin{aligned}
 \varepsilon(x)&:=|\Pr_{\mathcal U}(F_W>x)-\Pr_{\mathcal U}(R>x)|\\
 &=\frac1\pi\left|\int_0^\infty
       \operatorname{Im}\{\varphi_x(t)-\psi_x(t)\}\,\frac{dt}{t}\right|
 \le\frac2\pi\int_0^\infty M_x(t)\min(1,D_xt^4)\,\frac{dt}{t}.
 \end{aligned}
\end{equation}
If $D_x=0$, then $\varepsilon(x)=0$. Otherwise $u=t\sqrt{V_x}$ and
$(1+4u^2)^{-1/4}\le(2u)^{-1/2}$ give
\begin{align*}
 \varepsilon(x)&\le\frac{\sqrt2}{\pi}
  \left(\int_0^{e_x^{-1/4}}e_x u^{5/2}\,du
       +\int_{e_x^{-1/4}}^\infty u^{-3/2}\,du\right)
  =\frac{32}{7\pi\sqrt2}e_x^{1/8},\\
 \varepsilon(x)&\le\frac{2D_x}{\pi}\int_0^\infty
     t^3(1+4\ell_x^2t^2)^{-\nu_x/4}\,dt
  =\frac{e_x\nu_x^2}{\pi(\nu_x-4)(\nu_x-8)}
    \qquad(\nu_x>8).
\end{align*}
Together with $\varepsilon(x)\le1$, these inequalities give \eqref{eq:ratio-tail-bound}.\hfill$\square$

For the rank-40 example, $R_T=40/9+(9/5)\chi^2_{2500/81}$ and
$R_S=40/9+(9/80)\chi^2_{40000/81}$. Interval quadrature of the signed
inversion formula, bounding its omitted tail, gives
\[
 1.4393460<c_{.05}<1.4393463,\qquad
 0.04992051<\Pr_{\mathcal U}(F_W>c_{.05})<0.04992064 .
\]

\emph{Estimated critical value.}
For valid training, let $H_T$ be the conditional cdf of $T$ and
$G$ the event of a valid fit. Since $T$ is independent of the reserved
contrasts $V$ given $\mathcal U$, while $S,\widehat c_\alpha$ are
functions of $(\mathcal U,V)$ on $G$, for $0<\alpha<1$,
\[
 \Pr_{\mathcal U}(p_W\le\alpha)
   =E_{\mathcal U}[1-H_T(S\widehat c_\alpha)\,;G],\qquad
 \Pr_{\mathcal U}(F_W>c_\alpha)=E_{\mathcal U}[1-H_T(Sc_\alpha)] .
\]
Write $Q_T(h)=\sup_z\{H_T(z+h)-H_T(z)\}$ for $h\ge0$.
Convolution with any independent summand cannot increase this supremum.
For the largest positive numerator weight $w_1$ and, when present,
the second largest $w_2$,
\begin{align*}
 Q_T(h)&\le2\Phi(\sqrt{h/w_1})-1\le\sqrt{2h/(\pi w_1)},\\
 Q_T(h)&\le h\|f_{w_1 Z_1^2+w_2 Z_2^2}\|_\infty
       \le\frac{h}{2\pi\sqrt{w_1w_2}}
           \int_0^1\frac{du}{\sqrt{u(1-u)}}
       =\frac{h}{2\sqrt{w_1w_2}} .
\end{align*}
Let $M(h)$ be the minimum of one and the applicable upper bounds.
Using $\Pr_{\mathcal U}(R>c_\alpha)=\alpha$ and $p_W=1$ on $G^c$ gives
\begin{equation}\label{eq:feasible-ratio-error}
 |\Pr_{\mathcal U}(p_W\le\alpha)-\alpha|
 \le B(c_\alpha)+\Pr_{\mathcal U}(G^c)
        +E_{\mathcal U}[M(S|\widehat c_\alpha-c_\alpha|)\,;G] .
\end{equation}
Let $K$ be the event of valid training, and let $B_{\rm fit}(\mathcal U)$
denote the right-hand side of \eqref{eq:feasible-ratio-error} on $K$.
Since the test sets $p_W=1$ on $K^c$, averaging over $\mathcal U$ gives
\[
 \big|\Pr_0(p_W\le\alpha)-\alpha\big|
 \le E\big[B_{\rm fit}(\mathcal U)\mathbf 1_K\big]+\alpha\Pr(K^c).
\]

Alternatively, let $m=(\kappa_1^2,\kappa_2,\tau_2,\kappa_3,\tau_3)$
and let $\hat m$ contain their five raw estimates. For $a_j>0$ with
$a_j<m_j$ for $j\le3$, define
\[
 \mathcal D_a=\{y: |y_j-m_j|\le a_j,\ 1\le j\le5,\quad
                  r_*y_3\le y_2\le y_1\},\qquad E_a=\{\hat m\in\mathcal D_a\}.
\]
Let $c(y)$ be the $(1-\alpha)$ fitted ratio quantile after
\eqref{eq:two-caps} with mean $\sqrt{y_1}$.
It is continuous on the compact set $\mathcal D_a\ni m$. Put
$c_-=\min_{\mathcal D_a}c(y)$ and $c_+=\max_{\mathcal D_a}c(y)$.
The moment constraints used in \eqref{eq:two-caps} hold in exact arithmetic,
so
\begin{align*}
 \{F_W>c_+\}\cap E_a
 &\subseteq\{p_W\le\alpha\}\cap E_a
  \subseteq\{F_W\ge c_-\}\cap E_a,\\
 \Pr_{\mathcal U}(E_a^c)
 &\le\sum_{j=1}^5\Pr_{\mathcal U}(|\hat m_j-m_j|>a_j)
  \le\sum_{j=1}^5 E_{\mathcal U}[(\hat m_j-m_j)^2]/a_j^2 .
\end{align*}
Applying Theorem~\ref{thm:ratio-tail} at both endpoints, with
$\bar H_R(x)=\Pr_{\mathcal U}(R>x)$, gives
\begin{equation}\label{eq:ratio-moment-box}
 |\Pr_{\mathcal U}(p_W\le\alpha)-\alpha|
 \le \sum_{j=1}^5\frac{E_{\mathcal U}[(\hat m_j-m_j)^2]}{a_j^2}
    +\max_{x\in\{c_-,c_+\}}\{B(x)+|\bar H_R(x)-\alpha|\}.
\end{equation}
Each raw estimate has degree at most six in the weighted reserved rows.
Gaussian moment factorization therefore expresses its mean squared error
in terms of $C_1,C_2$, using moments of order at most twelve.

\subsection{Calibration of the combined tests}\label{app:combined46}
For the single-order calibration comparisons of Section~\ref{sec:s-direction}, set
$m=\min(p_W,p_F)$. The nominal single-order Bonferroni score and the
Monte Carlo rank based on $B$ paired null scores $m_b$ are
\begin{align}
 p_B&=\min(1,2m),&
 \Pr_\delta(p_B\le\alpha)&\ge
 \max_{j\in\{W,F\}}\Pr_\delta(p_j\le\alpha/2),\label{eq:bonf46}\\
 p_J&=(1+\textstyle\sum_{b=1}^{B}\mathbf 1\{m_b\le m\})/(B+1).
 \label{eq:adaptive-rank}
\end{align}
For marginal excess $\epsilon_j(t)=[\Pr_0(p_j\le t)-t]_+$, the size of
$p_B$ is bounded by $\alpha+\epsilon_W(\alpha/2)+\epsilon_F(\alpha/2)$.
For $p_J$, the null score pairs must be exchangeable with the observed
pair \citep{Hope1968}. This condition holds under the specified simulation
laws. With heteroscedastic patient and control groups it needs separate
justification. An alternative Cauchy combination uses tail approximations
under the conditions of \citet{LiuXie2020}.

For $0<t<1$, the event $p_B\le t$ is the union of the two component
rejections at $t/2$. Its probability lies between their maximum and
their sum, proving \eqref{eq:bonf46} and the size bound. If both null
marginals are continuous uniform, $t\le\Pr_0(m\le t)\le 2t$.
The population level-$\alpha$ cutoff for $m$ therefore lies in
$[\alpha/2,\alpha]$. For \eqref{eq:adaptive-rank}, exchangeability
makes the rank uniform on $\{1,\ldots,B+1\}$ after random tie-breaking.
The weak inequality in \eqref{eq:adaptive-rank} selects the largest
rank in each tie, giving size at most $\lfloor(B+1)\alpha\rfloor/(B+1)$.
This assertion averages over the null reference draws.

For Gaussian samples one may alternatively condition on all centered
within-group residuals. Both denominator values, $A_W$ and the fitted
reference parameters are then fixed. Under $H_0$ the shared mean
contrast $g\sim N(0,\Omega)$ is independent of these residuals. Thus
the conditional joint characteristic function of the two numerators is
\[
 E_0\!\left[\exp\{i(s g^\top A_Wg+t g^\top g)\}\mid\text{residuals}\right]
 =\det\{I_p-2i\Omega^{1/2}(sA_W+tI_p)\Omega^{1/2}\}^{-1/2},
\]
with the square root continued from the origin. An exact conditional
simulation uses a common draw from the true $N(0,\Omega)$ in both
numerators. Replacing $\Omega$ by an estimate does not establish the
exchangeability required in \eqref{eq:adaptive-rank}.

We next prove \eqref{eq:spike-powers46}. Write $P_u=uu^\top$,
$P_0=P_E-P_u$, $P_b=I_p-P_E$, and $\gamma_n=\sum_i a_i\gamma_i$.
The scalar residual weak law in Appendix~\ref{app:derand} and the
Gaussian sample covariance second moment give
\[
 p^{-1}u^\top\widehat\Omega u\to_P\gamma,\qquad
 \tr(P_0\widehat\Omega)=O_P(k),\qquad
 \|P_b\widehat\Omega P_b\|_{\rm F}
       =O_P\bigl((p+p^2/N)^{1/2}\bigr).
\]
The second bound follows by taking expectations. For any positive
semidefinite block matrix, the squared operator norm of an off-diagonal block
is bounded by the product of the operator norms of the diagonal blocks. Applying
this inequality first on $u^\perp$ and then between $u$ and $u^\perp$
gives $\|\widehat\Omega-(u^\top\widehat\Omega u)P_u\|_{\rm op}=o_P(p)$.
In particular, $\widehat\ell/p\to_P\gamma$. The perpendicular energy
and full residual trace limits in Appendix~\ref{app:derand} now imply
\[
 1+\frac{T_{n,p}-\tr(\widehat\Omega)}{\widehat\ell}
 =\frac{\{u^\top(g+s)\}^2}{p\gamma}+o_P(1).
\]
Set $Z_u=u^\top g/(\beta+p\gamma_n)^{1/2}$ and
$Z_b=(\|P_b g\|^2-\beta(p-k-1))/(\beta\sqrt{2p})$.
The Lindeberg limit for $Z_u$ follows from uniform integrability in
Condition~\ref{cond:spikebulk}. The two variables are independent for
each $n$, and each converges to $N(0,1)$. Appendix~\ref{app:repeated-orders}
and convergence of the fitted cdf give
$p_W=1-\Phi(Z_b+d)+o_P(1)$, with $d=\kappa\varpi$ in part (ii) and
$d=0$ in part (iii). Thus $p_S$ converges to $\bar G_1(X)$ independently
of the limiting $p_W$, where $X\sim\chi^2_1$ in (ii) and
$X\sim\chi^2_1(h_{\parallel}/\gamma)$ in (iii). Since
$\{p_A>\alpha\}=\{p_W>v,\ p_S>v\}$ when $\widehat\ell>0$,
multiplication of the limiting acceptance probabilities proves
\eqref{eq:spike-powers46}. The same calculation with $s=0$ gives
$(1-v)^2=1-\alpha$ under the null.

For $J$ prespecified orders and an integer $1\le k\le J$, write
$p_{\rm ord}=\min\{1,(J/k)p_{W,(k)}\}$ and
$N_x=\sum_{j=1}^J\mathbf1\{p_W^{(j)}\le x\}$. With
$\epsilon_j(x)=[\Pr_0(p_W^{(j)}\le x)-x]_+$, Markov's inequality gives,
for $0<t<1$,
\[
 \Pr_0(p_{\rm ord}\le t)=\Pr_0(N_{kt/J}\ge k)
 \le \frac1k\sum_{j=1}^J\Pr_0(p_W^{(j)}\le kt/J)
 \le t+\frac1k\sum_{j=1}^J\epsilon_j(kt/J).
\]
For $p_{\rm both}$, apply the same bound at $t/2$ and add
$\Pr_0(p_F\le t/2)$. The proof requires marginal bounds for the
prespecified orders and places no restriction on their dependence.
\hfill$\square$

\paragraph{Nominal size of the recommended combination.}
Take Gaussian groups of equal size $m+1$ with the same covariance
$\Sigma=\beta I_p+\gamma p uu^\top$, $\beta,\gamma>0$, and
$n\ll p\ll n^2$. Put $r=\gamma/(\beta+\gamma)$ and $d=r^{-2}$.
For $S_i=\widehat\Sigma_i$ write $A_i=\tr S_i$, $B_i=\tr(S_i^2)$.
The Gaussian identities
\[
 E\|S_i-\Sigma\|_F^2=\{\tr(\Sigma^2)+(\tr\Sigma)^2\}/m,
 \qquad \operatorname{Var}(A_i)=2\tr(\Sigma^2)/m
\]
give $A_i/p\to_P\beta+\gamma$ and
$B_i/p^2,\tr(S_1S_2)/p^2\to_P\gamma^2$.
In the ordinary F fit, the unbiased within-group estimators of
$(\tr\Sigma)^2$ and $\tr(\Sigma^2)$ are respectively
\[
 L_i=\frac{m(m+1)}{(m+2)(m-1)}
      \left(A_i^2-\frac{2B_i}{m+1}\right),\qquad
 Q_i=\frac{m^2}{(m+2)(m-1)}
      \left(B_i-\frac{A_i^2}{m}\right).
\]
Thus for $L=(L_1+L_2+2A_1A_2)/4$,
$Q=(Q_1+Q_2+2\tr(S_1S_2))/4$ and $B=(Q_1+Q_2)/(4m)$,
the fitted degrees of freedom satisfy $L/Q\to_P d$ and
$L/(2mB)\to_P d$. The fitted F reference therefore converges to
$\chi^2_d/d$, while $F_{n,p}\Rightarrow1+r(\chi^2_1-1)$.
By Appendix~\ref{app:repeated-orders}, all ten weighted tails have
the same uniform limit from the Gaussian bulk, independent of the
spike driving the unweighted statistic. Hence at fixed level $\alpha$,
\[
 \Pr_0(p_{\rm both}\le\alpha)\ \longrightarrow\
 1-(1-\alpha/4)(1-q),\qquad
 q=\bar G_1\!\left(1+\frac{\chi^2_{d,1-\alpha/2}/d-1}{r}\right).
\]
For $r=0.1$ and $\alpha=0.05$, $q=0.04670$ and the limiting size is
$0.05862$. The excess arises from the fitted unweighted tail.

\subsubsection{Spectrum screen and the isotropic counterexample}\label{app:screen47}
Put $t_0=\tr\Omega$, $\hat t_0=\tr\widehat\Omega$. Under
Conditions~\ref{cond:diffuse} and~\ref{cond:gausspert}, let $G_i$ be the
Gaussian component covariance and $G=\sum_i a_i G_i$. Denote the pooled
sample covariances of the Gaussian and exceptional components by
$\widehat G$ and $\widehat E$. Since $N_\Omega/t_0=O(p^{-1/2})$,
\[
 \begin{aligned}
 E\|\widehat G-G\|_{\rm F}^2
  &=\sum_i\frac{a_i^2}{n_i-1}
     \{(\tr G_i)^2+\tr(G_i^2)\}\le\frac{2t_0^2}{N-1},\\
 E\tr(\widehat E)&=t_0-\tr G=o(N_\Omega),\qquad
 \|G\|_{\rm op}\le N_\Omega .
 \end{aligned}
\]
The Gaussian trace variance is
$2\sum_i a_i^2\tr(G_i^2)/(n_i-1)$. Markov's inequality and
$|\hat t_0-\tr\widehat G-\tr\widehat E|
\le2\sqrt{\tr\widehat G\tr\widehat E}$ give $\hat t_0/t_0\to_P1$.
Also $\widehat\Omega\preceq2(\widehat G+\widehat E)$. Hence
\[
  \hat\ell_1/\hat t_0=O_P(p^{-1/2}+N^{-1/2})=O_P(R^{-1/2}),
  \qquad \Pr(H)\longrightarrow0 .
\]

Under Conditions~\ref{cond:spike} and~\ref{cond:spikebulk}, the full
residual estimates above give
$\hat\ell_1/p\to_P\gamma$ and
$\hat t_0/p\to_P\beta_\infty+\gamma$, where
$\beta_\infty=\lim_n\sum_i a_i\beta_i>0$.
Let $P_0=P_E-uu^\top$ and $P_b=I_p-P_E$. Interlacing and positivity
give
\[
 \hat\ell_2\le\|(I_p-uu^\top)\widehat\Omega(I_p-uu^\top)\|_{\rm op}
 \le2\{\tr(P_0\widehat\Omega)+\|P_b\widehat\Omega P_b\|_{\rm F}\}
 =O_P\!\left(k+\sqrt{p+p^2/N}\right).
\]
Thus $\hat\ell_2/\hat t_0=O_P(R^{-1/2})$ and $\Pr(H)\to1$.
For the fixed $m\ge2$ spikes in Appendix~\ref{app:fixed-spikes}, the
full residual projection there gives
$U^\top\widehat\Omega U/p\to_P\Gamma\succ0$ and
$\hat t_0/p\to_P\beta_\infty+\tr\Gamma$. Since
$\hat\ell_2\ge\lambda_2(U^\top\widehat\Omega U)$, $\Pr(H)\to0$.
Translations of either sample preserve all these estimates. The
probability of a different decision from the selected limiting branch
is bounded by the probability of selecting the other branch, under
both the null and the alternatives in the respective power results.
Any fixed exponent between zero and one half in place of $1/3$ gives
the same limits.

For contrast, under the Gaussian D0 null put $\Sigma_i=\beta_i I_p$,
$\beta=\sum_i a_i\beta_i$, $n_i\asymp n$ and $n\ll p\ll n^2$.
The numerator $T_{n,p}/\beta\sim\chi_p^2$ is independent of
$\hat t_0$, with
\[
 E\hat t_0=\beta p,\qquad
 \operatorname{Var}(\hat t_0)=2p\sum_i (a_i\beta_i)^2/(n_i-1),
 \qquad
 \frac{T_{n,p}-\hat t_0}{\beta\sqrt{2p}}\Rightarrow N(0,1).
\]
The Gaussian singular-value bound \citep{DavidsonSzarek2001} for each
group gives $\hat\ell_1=O_P(1+p/n)=o_P(\sqrt p)$.
For any fixed $v\in(0,1)$,
\[
 \Pr_0(p_S\le v)
 =\Pr_0\{T_{n,p}-\hat t_0\ge(\chi^2_{1,1-v}-1)\hat\ell_1\}
 \longrightarrow\tfrac12 .
\]
In particular $\liminf\Pr_0(p_A\le\alpha)\ge1/2$ by taking
$v=1-\sqrt{1-\alpha}$. Equation~\eqref{eq:spike-screen47} selects
$p_W$ with probability tending to one along this sequence.
\hfill$\square$

\subsection{Extensions and their proofs}\label{app:extensions}
\subsubsection{Several spikes with non-Gaussian scores}\label{app:fixed-spikes}
Let $U^\top U=I_m$, with $U$ deterministic and $m$ fixed, and set
\[
 \Sigma_i=\beta_i I_p+pU\Gamma_i U^\top,\qquad
 \Gamma_n=\sum_i a_i\Gamma_i\longrightarrow\Gamma\succ0 ,
\]
where $\beta_i>0$ and $\Gamma_i\succeq0$ are fixed. The groups may
have different spike directions. Assume the sample proportions and
growth rates in Condition~\ref{cond:spike}. Let $E$ be a deterministic
subspace containing $\operatorname{col}(U)$, with $\dim E=m+k$ and
$k=o(\sqrt p)$. For each group assume $P_{E^\perp}x_{ij}$ is Gaussian
and independent of $P_E x_{ij}$, and $p^{-1}\|U^\top x_{ij}\|^2$ is
uniformly integrable. For example, the standardized spike scores may
have a multivariate Student $t_3$ distribution.

Write $P_U=UU^\top$, $s_\perp=(I-P_U)s$ and $\beta=\sum_i a_i\beta_i$.
If $U^\top s/\sqrt p\to b$ and
$\|s_\perp\|^2/(\beta\sqrt{2p})\to\kappa_\perp<\infty$, then at
matched asymptotic level $\alpha$,
\begin{equation}\label{eq:multi-mixed-power}
 (\mathcal P_W,\mathcal P_F)\longrightarrow
 \left(\Phi(\kappa_\perp-z_{1-\alpha}),\,
   \Pr\{\|\Gamma^{1/2}Z+b\|^2>c_\alpha\}\right),
 \qquad Z\sim N_m(0,I_m),
\end{equation}
where $c_\alpha$ is the $(1-\alpha)$ quantile of
$\|\Gamma^{1/2}Z\|^2$. Both limits exceed $\alpha$ if
$\kappa_\perp>0$ and $b\ne0$. Write $w(a)$ and $f(a)$ for
the two entries on the right at level $a$. The rule that rejects
when either branch exceeds its own critical value at
$a=1-\sqrt{1-\alpha}$ has limiting power
\[
 1-\{1-w(a)\}\{1-f(a)\}.
\]
This comparison uses the population null quantile for $F_{n,p}$.

\noindent\textbf{Proof.}
Write $A=A_W$, $V=U^\top L$, $L_0=(I-P_U)L$ and $L_B=P_{E^\perp}L$.
For any fixed $e\in\mathbb R^m$, let $z_{ij}=p^{-1/2}e^\top U^\top x_{ij}$
and $P_i=H_{iT}H_{iT}^\top$. Each $P_i$ has constant diagonal $r_{iT}/n_i$.
With $z_i=(z_{i1},\dots,z_{in_i})^\top$,
\[
 \frac{z_i^\top P_i z_i}{r_{iT}}
 =\frac1{n_i}\sum_j z_{ij}^2
   +\frac1{r_{iT}}\sum_{j\ne l}(P_i)_{jl}z_{ij}z_{il}
 = E z_{i1}^2+o_P(1).
\]
The first sum obeys the weak law by uniform integrability. The second
has mean zero and variance at most $2(Ez_{i1}^2)^2/r_{iT}$. Polarization
in fixed dimension gives $VV^\top/p\to_P\Gamma$. The same argument
holds for the full residual projection $I-\mathbf1\mathbf1^\top/n_i$.

Put $D_n=p/n+k=o(\sqrt p)$. The $p-m-k$ Gaussian bulk coordinates
give $c(p/n)I\preceq L_B^\top L_B\preceq C(p/n)I$ with probability
tending to one \citep{DavidsonSzarek2001}.
Also $E\|L_0-L_B\|_F^2=\beta k$.
The training trace bounds in the common-spike proof, together with
$\tr(M^2)\ge\tr\{(VV^\top)^2\}$, yield $\lambda=O_P(1)$ and
$1-\eta^2=O_P(p^{-1})$. Hence
\[
 \begin{aligned}
 U^\top A_R U
  &=\{I_m+V(L_0^\top L_0+\lambda I)^{-1}V^\top\}^{-1},
 &\|U^\top A U\|_{\rm op}&=O_P(D_n/p),\\
 x^\top(I-A)x
 &\le \|L^\top x\|^2/\lambda_{\min}(L_B^\top L_B),
 &E\|L^\top x\|^2&=\beta\|x\|^2
 \end{aligned}
\]
for deterministic $x\perp\operatorname{col}(U)$. Write $s_U=P_U s$.
Then $s_U^\top A s_U=O_P(D_n)$,
$s_\perp^\top A s_\perp=\|s_\perp\|^2\{1+O_P(n/p)\}$ and
$|s_U^\top A s_\perp|=O_P(\sqrt{D_n}\,p^{1/4})=o_P(\sqrt p)$.
Thus $s^\top A s/(\beta\sqrt{2p})\to_P\kappa_\perp$.

For the Gaussian bulk let $C_G=\beta A^{1/2}P_{E^\perp}A^{1/2}$.
Since $0\preceq C_G/\beta\preceq I$ and
$\operatorname{rank}(I-C_G/\beta)\le r_{1T}+r_{2T}+m+k=o(p)$, its first
two traces are asymptotic to $\beta p$ and $\beta^2 p$.
The remaining covariance $C_E=C-C_G$ has trace
$O_P(p\|U^\top A U\|_{\rm op}+m+k)=O_P(D_n)$.
Both the squared mean perturbation and the averaged residual energy
from $P_E x_{ij}$ after weighting are also $O_P(D_n)$. Indeed the
unweighted blocks $P_U$ and $P_E-P_U$ have respective energies
$O_P(p)$ and $O_P(k)$ by their second moments. Consequently,
with $t=\tr C$ and $q=\tr(C^2)$,
\[
 0\le q-\tr(C_G^2)\le 2\beta\tr C_E+(\tr C_E)^2=o_P(p),\qquad
 \frac{t}{\beta p},\ \frac{q}{\beta^2 p}\ \to_P1.
\]
The Gaussian comparison in Appendix~\ref{app:derand} now applies
with fluctuation scale $\sqrt p$ and exceptional energy $D_n$, giving
\[
 \frac{S(A)-t}{\sqrt q}\to_P0,\qquad
 \frac{t(\widehat c_\alpha-1)}{\sqrt{2q}}\to_P z_{1-\alpha}.
\]
Let $g_B=P_{E^\perp}g$. Given the exceptional data and Gaussian training
contrasts, $g_B$ is centered Gaussian with covariance $\beta P_{E^\perp}$.
The conditional variance of $g_B^\top(I-A)g_B$ is at most
$2\beta^2(r_{1T}+r_{2T})=o(p)$, since $I-A$ is a contraction of rank at
most $r_{1T}+r_{2T}$. Subtracting its conditional mean yields
\[
 \frac{t(F_W-1)-s^\top A s}{\sqrt{2q}}=
 \frac{\|g_B\|^2-\beta(p-m-k)}{\beta\sqrt{2p}}+o_P(1)
 \ \Rightarrow\ N(0,1).
\]

For the unweighted ratio, uniform integrability of the squared spike
scores gives the multivariate Lindeberg limit
$U^\top g/\sqrt p\Rightarrow\Gamma^{1/2}Z$. The Gaussian bulk energy
divided by $p$ concentrates at $\beta$, and the remaining $k$ bulk
coordinates contribute $O_P(k/p)$. The same bounds for the full
residuals, and the full-projection weak law above, give
\[
 \frac{T_{n,p}}{p}\Rightarrow\beta_\infty+\|\Gamma^{1/2}Z+b\|^2,
 \qquad
 \frac{\tr\widehat\Omega}{p}\to_P\beta_\infty+\tr\Gamma,
 \qquad \beta_\infty=\lim_n\beta .
\]
The limit under the null has a continuous, strictly increasing cdf on
its support. Hence $c_{F,\alpha}\to
(\beta_\infty+c_\alpha)/(\beta_\infty+\tr\Gamma)$.
The leading term for $F_W$ depends only on the Gaussian bulk and is
independent of $U^\top g$ at each $n$. Joint convergence therefore
gives \eqref{eq:multi-mixed-power} and the stated union probability.
Diagonalizing $\Gamma$, any $b\ne0$ gives a positive noncentrality in
at least one independent, positively weighted $\chi^2_1$ term, which
strictly increases the upper-tail probability at $c_\alpha>0$.
\hfill$\square$

\subsubsection{A common spike under non-Gaussian sampling}\label{app:non-gaussian-spike}\label{app:cartesian}
\begin{corollary}[A spike in arbitrary coordinates]\label{thm:spike-mom}
Assume Condition~\ref{cond:spike} and $n^{3/2}/p\to0$. Let
$x_{ij}=\Sigma_i^{1/2}z_{ij}$, using the symmetric square root, with
$E z_{ij}=0$, $\operatorname{Cov}(z_{ij})=I_p$, and uniformly bounded
coordinate fourth moments.
For distinct coordinates and positive integers $b_l\le4$ with
$\sum_l b_l\le8$, assume
\[
 E\prod_l z_{ij,k_l}^{b_l}=\prod_l E z_{ij,k_l}^{b_l}.
\]
Then $F_W$ has asymptotic size $\alpha$. Its power and that of
$F_{n,p}$ at matched size have the limits in
Theorem~\ref{thm:spike}(ii)--(iii). The geometric mean of the fitted $p$-values over a
fixed number of orderings, used in Section~\ref{sec:s-patient}, has the
same limiting rejection probability.
\end{corollary}
Independent standardized coordinates with uniformly bounded fourth moments
satisfy this factorization
for every choice of the spike direction $u$.

\noindent\textbf{Proof of Corollary~\ref{thm:spike-mom}.}
\emph{Training contrasts in the spike and bulk directions.}
Stack the innovation rows into $Z$ and put $x=Zu$, $E=ZZ^\top-pI$,
$D_u=I-uu^\top$. Let $H$ be the block-diagonal training contrast matrix,
$P=HH^\top$, and $J_i$ the denominator columns of group $i$ padded
with zero rows. In subject space put
$D=\diag\{(1+\gamma_i p/\beta_i)^{1/2}\}$, with each entry repeated
for the subjects in group $i$. The normalized
training scores along and perpendicular to $u$ are $h=H^\top Dx$
and $B=H^\top ZD_u$. The corresponding perpendicular mean is
$g=D_uZ^\top w$, where $w$ equals $\sqrt{a_1\beta_1/n_1}$ or
$-\sqrt{a_2\beta_2/n_2}$ by group. Put $L=n^{3/4}\sqrt p$,
$\epsilon=L/p=o(1)$. By pairwise uncorrelatedness of the distinct upper-triangular
entries of the centered Gram matrix (including its diagonal),
the fourth-trace bound in Appendix~\ref{app:weak}, and $n^{3/2}=o(p)$,
\[
 \begin{aligned}
 \|\diag E\|_F &=O_P(\sqrt{np}),&
 E\tr\{(E-\diag E)^4\}&=O(n^3p^2+n^4p),\\
 \|E\|_{\rm op}&=O_P(L),&
 E\|H^\top ET\|_F^2&=O(np)\quad (T\text{ deterministic},\ \|T\|_F=O(1)).
 \end{aligned}
\]
Here $\diag E$ denotes its diagonal matrix. For the spike scores in
group $i$, $E(x_i^\top P_i x_i)=r_{iT}$ and
$\operatorname{Var}(x_i^\top P_i x_i)=O(r_{iT})$, where
$P_i=H_{iT}H_{iT}^\top$. Thus $\|h\|^2\asymp_P np$ and
$\lambda-\beta-\sum_i a_i\gamma_i\to_P0$. For $\gamma_i>0$, the traceless
training Gram has a spike of order $np$ and centered bulk of norm
$O_P(L+n)=o_P(np)$. In the training estimators this yields
\[
 \hat\vartheta_i\asymp_P p^2\quad(\gamma_i>0),\qquad
 \widehat Q_T\asymp_P p^2,\qquad
 \widehat T_{2,T}/(\tr M)^2\to_P1,\qquad 1-\eta^2=O_P(p^{-1}).
\]

In spike and bulk coordinates the weight is
$I-\eta^2[h,B]^\top K[h,B]$, where
\[\begin{aligned}
 K&=(BB^\top+hh^\top+\Lambda)^{-1},&
 \Lambda&=\diag\{\lambda r_{iT}/(a_i\beta_i)\},\\
 K_0&=(pI+hh^\top)^{-1}=p^{-1}(I-vv^\top),&
 v&=h/\sqrt{p+\|h\|^2}.
\end{aligned}\]
With $D_0=BB^\top-pI+\Lambda$ we have $\|D_0\|_{\rm op}=O_P(L)$ and
$\|K\|_{\rm op}=O_P(p^{-1})$. Sherman--Morrison applied to
$(BB^\top+\Lambda)^{-1}=p^{-1}(I+O_P(\epsilon))$ gives
\[
 u^\top A_Wu=O_P(1/n),\qquad
 Kh=h/(p+\|h\|^2)+O_P\{\epsilon/\sqrt{np}\}.
\]

\emph{Effect of estimating the weight on the bulk.}
Take $T=w$ or $J_i/\sqrt{r_i}$ and put $\zeta=H^\top(E-xx^\top)T$.
Then $PT=0$, $\|T\|_F=O(1)$, $\|\zeta\|_F=O_P(\sqrt{np})$. We need
\begin{equation}
 \|v^\top\zeta\|_F=O_P(\sqrt p),\qquad
 \|EPET\|_F=O_P(np). \label{eq:cart-gram}
\end{equation}
First assume independent feature columns $z_k$ of $Z$. Write
$X_k=z_kz_k^\top-I$ and $R=DP/\sqrt p$. Then $RT=0$,
$\|R\|_{\rm op}=O(1)$, $\|R\|_F=O(\sqrt n)$. Expand
$x^\top RET=\sum_{k,l}u_k z_k^\top R X_l T$. For $k\ne l$ each
unweighted summand has mean zero conditional on either column and its
expected squared norm is at most $E(\|R z_l\|^2\|z_l^\top T\|^2)=O(n)$.
Only equal or reversed index pairs have nonzero covariance. As
$\sum u_k^2=1$ and $(\sum|u_k|)^2\le p$, their sum is $O_P(\sqrt{np})$.
In the diagonal terms replace $z_k^\top R z_k$ by $\tr R$. This leaves
$(\tr R)x^\top T=O_P(n)$ and an error bounded in mean norm by
$C\sqrt n\sum|u_k|=O(\sqrt{np})$ by Cauchy--Schwarz.
Subtracting $xx^\top$ from $E$ costs $O_P(n)$ since $\|x^\top T\|_F=O_P(1)$.
As $h^\top\zeta=\sqrt p\,x^\top R(E-xx^\top)T$, this proves the
first bound. For $T=w$ one has $Bg=\zeta$, and hence
\[
 |h^\top KBg|
 \le\frac{|v^\top\zeta|}{\sqrt{p+\|h\|^2}}+
 O_P\!\left(\frac{\epsilon\|\zeta\|}{\sqrt{np}}\right)
 =O_P(n^{-1/2}+\epsilon)=o_P(1).
\]

For the second bound, the $k\ne l$ terms of $\sum_{k,l}X_k P X_l T$
also have mean zero conditional on either column. Each has expected squared norm $O(n^2)$ since
$EX_k^2\preceq CnI$. The off-diagonal sum is $O_P(np)$.
The diagonal terms equal
$z_k(z_k^\top Pz_k)z_k^\top T-Pz_kz_k^\top T$.
Replacing the middle quadratic form by $\tr P$ costs $O(n)$ per
summand in mean norm by Cauchy--Schwarz, since
$\operatorname{Var}(z_k^\top Pz_k)=O(n)$ and
$E(\|z_k\|^2\|z_k^\top T\|^2)=O(n)$. The resulting sum is $O_P(np)$
because $\sum_k z_kz_k^\top T=pT+ET$ and $E\|ET\|_F^2=O(np)$.

Compressing $(E-xx^\top)P(E-xx^\top)T$ and adding $\Lambda\zeta$ costs
$O_P(np)$ by \eqref{eq:cart-gram}, since the terms containing $x$ have norm
$O_P(L\sqrt n+n\sqrt{np}+n^{3/2})=O_P(np)$. It follows that
\[
 \begin{aligned}
 \|D_0 K_0\zeta\|_F
 &\le p^{-1}\{\|D_0\zeta\|_F+\|D_0\|_{\rm op}\|v^\top\zeta\|_F\}
   =O_P(n),\\
 \big|\tr\{\zeta^\top(K-I/p)\zeta\}\big|
 &\le\|\zeta\|_F\|K\|_{\rm op}\|D_0K_0\zeta\|_F
       +p^{-1}\|v^\top\zeta\|_F^2
   =O_P(n^{3/2}/\sqrt p+1)=o_P(\sqrt p),
 \end{aligned}
\]
using $K-K_0=-K D_0 K_0$.

To compare the numerator and denominator losses, put $W=ww^\top-\sum_i(a_i\beta_i/r_i)J_iJ_i^\top$. The flat
Fourier leverages give $\diag W=0$, and $PW=WP=0$, $\|W\|_F=O(1)$.
With the full ambient $Z$ the difference of the bulk losses, apart
from $\eta^2$, is $p^{-1}\tr(PEWE)$. Its same-column terms are
$(z_k^\top Pz_k)(z_k^\top Wz_k)/p$. Replacing the first factor by
$\tr P$ gives a sum $O_P(n/\sqrt p)$ since $\tr W=0$ and
$\operatorname{Var}(z_k^\top Wz_k)=O(1)$; the averaged residual has
mean absolute value $O(\sqrt n)$ by Cauchy--Schwarz.
For $k\ne l$ the terms $p^{-1}(z_k^\top Wz_l)(z_l^\top Pz_k)$ are
doubly centered and have second moment $O(n/p^2)$ using
$E|z_k^\top A z_l|^4\le C\|A\|_F^4$ (condition on one column).
Their sum is $O_P(\sqrt n)$. Returning to $D_u$ changes $H^\top ET$
by $O_P(\sqrt n)$ in Frobenius norm, at cost
$O_P(n/\sqrt p+n/p)$ in each normalized squared loss. Consequently
the difference of the two losses is $o_P(\sqrt p)$.

Under the mixed-moment condition of Corollary~\ref{thm:spike-mom}, compare
the innovations with independent coordinates having the same marginals. The squared off-diagonal feature sums have total degree at most eight,
with each subject-coordinate of degree at most four. Their expectations
therefore agree in the two arrays, as do the second moments of the
linearized sums. For same-feature remainders Cauchy--Schwarz uses only
quadratic-form variances and fourth moments of linear forms.

\Needspace{3\baselineskip}
\emph{Observed ratio and fit.}
Write $t_u$ for the noise mean score along $u$, $v_{iu}$ for the
reserved spike column in group $i$, and $V_i^b=\sqrt{\beta_i}J_i^\top ZD_u$.
Since $t_u=O_P(\sqrt p)$, $\|v_{iu}\|=O_P(\sqrt{np})$,
$u^\top A_Wu=O_P(1/n)$ and $\|V_i^bB^\top Kh\|=O_P(n^{1/4})$,
the spike contributions obey
\[
 \begin{aligned}
 t_u^2 u^\top A_Wu&=O_P(p/n),&
 |t_u h^\top KBg|&=o_P(\sqrt p),\\
 r_i^{-1}\|v_{iu}\|^2 u^\top A_Wu&=O_P(p/n),&
 r_i^{-1}|v_{iu}^\top V_i^b B^\top Kh|&=O_P(\sqrt p/n^{1/4}).
 \end{aligned}
\]
Each bulk training loss is $O_P(n)=o_P(p)$ and their difference is
$o_P(\sqrt p)$. The identity-weight denominator of the ambient rows
$\sqrt{\beta_i}z_{ij}$ has variance $O(p/n)$. Omitting $u$ costs $O_P(1)$.
By their mixed fourth moments these rows satisfy
both moment conditions \eqref{cond:proj-mom} and \eqref{cond:rad-mom}.
The martingale argument for \eqref{eq:weak-base} with $A=I_p$ therefore gives
\[
 \frac{S(A_W)}{\beta p}\to_P1,\qquad
 \frac{T(A_W)-S(A_W)}{\beta\sqrt{2p}}
 =\frac{\|Z^\top w\|^2-\beta p}{\beta\sqrt{2p}}+o_P(1)
 \quad\text{under }H_0 .
\]
For the fitted moments, compare each observed Gram block with its
identity-weight ambient block. In Frobenius norm, dropping $u$ costs
$O_P(n)$, and the bulk correction satisfies
\[
 \|V_i^b B^\top\|_{\rm op}\|K\|_{\rm op}\|B(V_j^b)^\top\|_F
       =O_P(Lp^{-1}n\sqrt p)=O_P(n^{7/4}).
\]
The one-spike and two-spike terms cost $O_P(n^{3/4}\sqrt p)$ and $O_P(p)$,
respectively, by the preceding score bounds. Thus all changes are
$o_P(n\sqrt p)$. In the ambient Gram blocks the centered operator norm is
$O_P(L)=o_P(n\sqrt p)$ and the centered or rectangular Frobenius norm
is $O_P(n\sqrt p)$. The projected square and centered cubic bounds of
Appendix~\ref{app:weak} now give
\[
 \hat\kappa_2=\beta^2p+o_P(p),\quad
 \hat\kappa_3=o_P(p^{3/2}),\quad
 s_i/p\to_P\beta_i,\quad v_i=O_P(p^2/n+p).
\]
For $s_i$ the bulk loss is $O_P(n)$ and the spike terms are $o_P(p)$.
These estimates give \eqref{eq:weak-fit} with $t=\beta p$ and
$q=\beta^2 p$, and hence the fitted standard normal critical-value limit.

\emph{Mean shifts.}
Write $s=tu+b$, $b\perp u$. On the local scale
$t^2+\|b\|^2=O(\sqrt p)$, $E\|Bb\|^2=O(n\|b\|^2)$ yields
\[
 \begin{aligned}
 b^\top(I-A_W)b&=O_P(n\|b\|^2/p),&
 |h^\top KBb|&=O_P(\|b\|/\sqrt p),\\
 |g^\top(I-A_W)b|&=O_P(np^{-1/4})=o_P(\sqrt p),&
 \operatorname{Var}(g^\top b)&=O(\|b\|^2).
 \end{aligned}
\]
Together with the spike bounds, these leave the standardized
displacement $\|b\|^2/(\beta\sqrt{2p})\to\kappa\varpi$.
On the aligned scale $b=0$, $t^2/p\to h_{\parallel}>0$, the added square and
spike--spike cross term are $O_P(p/n)=o_P(\sqrt p)$ and the remaining
cross term is $t\,o_P(1)=o_P(\sqrt p)$.
The term $\|Z^\top w\|^2$ is common to all row orderings, so the
normal-tail approximation holds jointly for fixed $J$ by a union bound.
For the original F test, the scalar spike mean divided by $\sqrt p$
converges by Lyapunov's theorem to $N(0,\gamma)$ and the full-sample
denominator divided by $p$ tends to $\lim_n\beta+\gamma$ by the
score variance law and ambient bulk trace consistency. At its matched-size
cutoff the original test therefore has the local and aligned power limits
in Theorem~\ref{thm:spike}(ii) and (iii), respectively.\hfill$\square$

\subsubsection{Bounded spectra and projection moments}\label{app:proj-moment-results}\label{app:weak}
For $x_{ij}=y_{ij}-\mu_i$ and a constant $K$ independent of $p$, consider
\begin{align*}
 \sup_{i,\|v\|=1} E|v^\top x_{ij}|^4 &\le K,
     \tag{M1}\label{cond:proj-mom}\\
 \max_i \operatorname{Var}(\|x_{ij}\|^2)&\le Kp.
     \tag{M2}\label{cond:rad-mom}
\end{align*}
Write $N=\min_i n_i$ and $q_A=\tr\{(A\Omega)^2\}$. The population
weight $A_0$ is obtained from \eqref{eq:AW} by replacing
$M,\lambda,\hat\xi$ with $\Omega,\tr(\Omega)/p,\xi$, respectively.

\begin{theorem}[Projected fourth moments]\label{thm:weak-mom}
Let $p,N\to\infty$, $\max_i\|\Sigma_i\|_{\rm op}\le K$ and
$\tr(\Omega^2)\ge cp$ for constants $c,K>0$. Assume \eqref{cond:proj-mom} and one of the
following conditions.
\begin{enumerate}[label=(\roman*),leftmargin=2.15em]
\item $p^3/N\to0$. Set $A=A_0$.
\item $n^2/p\to0$, $\min_i\tr(\Sigma_i)\ge c_0p$ for $c_0>0$, and \eqref{cond:rad-mom}
holds. Set $A=I_p$.
\item $p^{1/4}\xi\to0$ and \eqref{cond:rad-mom} holds. Assume either $p/N^2\to0$, or
$n=O(N)$ and $\min_i\tr(\Sigma_i)\ge c_0p$ for $c_0>0$. Set $A=I_p$.
\end{enumerate}
If $s^\top As/\sqrt{2q_A}\to\kappa<\infty$, the rejection probability
of $F_W$ converges to $\Phi(\kappa-z_{1-\alpha})$ for every fixed
$0<\alpha<1$. The same limit holds for the test based on the geometric
mean over a fixed number of data-independent orderings
(Section~\ref{sec:s-patient}).
\end{theorem}
In all three cases the statistic uses the sample weight $A_W$. In (i)
the population weight $A_0$ determines its limiting power. In (ii) and
(iii) the power agrees with that for the identity weight. In (ii) the
training contrasts span too few directions to alter the leading
fluctuation. In (iii) the small dispersion of the eigenvalues of
$\Omega$ makes the coefficient of $A_R$ tend to zero.

Conditions~\eqref{cond:proj-mom} and~\eqref{cond:rad-mom} allow dependence excluded by a variance bound
on every quadratic form. For example, let $p=2d$ and
$x=\sqrt{2}(Bz_1^\top,(1-B)z_2^\top)^\top$, where $B$ is
Bernoulli$(1/2)$ and $z_1,z_2$ are independent standard Gaussian
$d$-vectors, independent of $B$. Then $\Sigma=I_p$, \eqref{cond:proj-mom} holds with
$K=6$ and $\operatorname{Var}(\|x\|^2)=4p$. The squared length in the
first $d$ coordinates nevertheless has variance $d^2+4d$.

\noindent\textbf{Proof of Theorem~\ref{thm:weak-mom}.}
Index the centered observations from both groups by $l$. Then
$g=\sqrt{c_n}(\bar d-\delta)=\sum_l b_lx_l$, with
$\sum_l b_l^2=1$ and $\max_l b_l^2\le1/N$. For the deterministic
weight $A$ in the theorem, set $t=\tr(A\Omega)$ and $q=q_A$. The spectral bounds imply $\tr(\Omega)/p\ge c'>0$.
Consequently $c''I\preceq A_0\preceq I$ and $t,q\asymp p$.
We first show that
\begin{equation}
 Z_A=\{g^\top Ag-t\}/\sqrt{2q}\ \Rightarrow\ N(0,1). \label{eq:weak-base}
\end{equation}
For $z_l=A^{1/2}x_l$ let $C_l=\operatorname{Cov}(z_l)$,
$M_l=2b_l z_l^\top\sum_{j<l}b_jz_j$ and $R_j=\sum_{l>j}b_l^2 C_l$.
Then, with $D_A=\sum_l b_l^2(\|z_l\|^2-\tr C_l)$,
\[
 g^\top Ag-t=D_A+\sum_l M_l,\qquad
 \operatorname{Var}(D_A)=
 \begin{cases} O(p^2/N),&\mathrm{(i)},\\ O(p/N),&\mathrm{(ii),(iii)}.\end{cases}
\]
The two bounds follow from \eqref{cond:proj-mom} and from \eqref{cond:rad-mom} with $A=I_p$, respectively.
With $\mathcal F_l=\sigma(z_1,\ldots,z_l)$, $E(M_l\mid\mathcal F_{l-1})=0$. By \eqref{cond:proj-mom}, conditioning
on $\sum_{j<l}b_jz_j$ and using independence to bound its fourth norm
moment by $Cp^2$ gives $\sum_l EM_l^4=O(p^2/N)$. For
$V=\sum_l E(M_l^2\mid\mathcal F_{l-1})$,
\[
 \begin{aligned}
 V/4 &=\sum_j b_j^2 z_j^\top R_jz_j+
           2\sum_{i<j}b_ib_jz_i^\top R_j z_j,\\
 EV &=2q-2\sum_l b_l^4\tr(C_l^2)=2q+O(p/N),\\
 \operatorname{Var}(V)&=O(p^2/N+p)=o(q^2).
 \end{aligned}
\]
Indeed $\|R_j\|_{\rm op}=O(1)$ bounds the diagonal variance by
$O(p^2/N)$, and distinct off-diagonal pairs are uncorrelated.
Since $q\asymp p$, the martingale central limit theorem gives
\eqref{eq:weak-base}. Moreover
$E(s^\top Ag)^2\le C\|s\|^2=O(\sqrt p)$.

\emph{Case (i). Approximation by the population weight.} For either subject projection $P$ of rank $r\asymp n_i$,
each entry of $X_i^\top PX_i/r$, with centered rows of $X_i$, has
expectation $(\Sigma_i)_{jk}$ and variance $O(1/r)$ by independence
across subjects and $\sum_{j,k}P_{jk}^2=r$. Writing $\hat\Sigma_{i,P}=X_i^\top PX_i/r$ and
$\lambda_0=\tr(\Omega)/p$, we obtain
\[
 \begin{aligned}
 E\|\hat\Sigma_{i,P}-\Sigma_i\|_F^2&=O(p^2/N),&
 \|M-\Omega\|_{\rm op}&=O_P(p/\sqrt N),\\
 |\eta-\eta_0|+|\lambda-\lambda_0|&=O_P(\sqrt{p/N}+p/N),&
 \|A_W-A_0\|_{\rm op}&=O_P(p/\sqrt N).
 \end{aligned}
\]
The second line follows by taking trace inner products with $I$ and
$M+\Omega$, allowing $O_P(p^2/N)$ for the training trace corrections,
and applying the resolvent identity. Thus the weight perturbation in
either component is $O_P(p^2/\sqrt N)=o_P(\sqrt p)$, and
$S(A_0)-t=O_P(p^{3/2}/\sqrt N)=o_P(\sqrt p)$.

For $H=H_{iD}$, $P=HH^\top$, the projection $\Pi_i$ removes squared
norm $D_i(G_i)^\top(P\circ P)^{-1}D_i(G_i)$. The identity
$P_{jj}=r/n_i$ and Gershgorin's bound give
$\lambda_{\min}(P\circ P)\ge(r/n_i)(2r/n_i-1)\ge c>0$ for large $n_i$.
Each row of $PX_i$ has bounded fourth moments in any unit direction, since
the row of $P$ has squared norm at most one. Thus the total loss is
$O_P(n_i p^2)$ before division by $2d_i\sim r_i^2$.
Operator-norm consistency of the weighted denominator covariances consequently
gives $\hat\theta_i=\tr\{(A_0\Sigma_i)^2\}+o_P(p)$, with the corresponding
mixed trace estimate also accurate to $o_P(p)$. The raw cubic products are
$O_P(p)$ by bounded operator norms; products of traces in the finite-rank
corrections are $O_P(p^2/N+p^3/N^2)$. Substitution in the fit yields
\begin{equation}
 \hat\kappa_1/t\to_P1,\quad \hat\kappa_2/q\to_P1,\quad
 \hat\tau_2/q=O_P(1/N),\quad \widetilde\kappa_3/q^{3/2}\to_P0. \label{eq:weak-fit}
\end{equation}
For positivity use $q\le2\sum_i a_i^2\tr\{(A_0\Sigma_i)^2\}$ and
$\hat\theta_i\ge0$.

\emph{Cases (ii) and (iii). Approximation by the identity weight.} Let $X$ have the centered observations as its rows
and set $E=XX^\top-\diag(\tr\Sigma_{(l)})$, where $\Sigma_{(l)}$ is the
covariance of row $l$. Write $E_{ii}$ for the block corresponding to group $i$. Centered entries on and above
the diagonal are pairwise uncorrelated, each with variance $O(p)$ by~\eqref{cond:rad-mom}
and bounded spectra. Thus for orthonormal-column matrices $H,J$ of widths
$k,l$, $E\|H^\top E J\|_F^2=O(klp)$. Also $\|E_{ii}\|_{\rm op}=o_P(n_i\sqrt p)$,
and $\|E\|_{\rm op}=o_P(n\sqrt p)$. Indeed, for $m$ subjects the largest diagonal
entry is $o_P(m\sqrt p)$ by the union bound. The fourth trace moment of the hollow
part is $O(m^3p^2+m^4p)$. By \eqref{cond:proj-mom}, each walk on at most three vertices
contributes $O(p^2)$. A four-cycle on distinct subjects contributes the trace of
the product of their four covariance matrices, which is $O(p)$.

For identity weight the denominator has variance $O(p/N)$. In a group's
off-diagonal subject coordinates $w_{jk}=\sqrt2 x_j^\top x_k$, the
projected second trace is $w^\top P_0w/(2d_i)$, where $P_0$ is a rank-$d_i$
orthogonal projector. It is unbiased for $\theta_i=\tr(\Sigma_i^2)$.
Its variance is $O(p^2/n_i+p)$: in the four-edge expansion a degree-one
vertex contributes zero. Graphs with at most three vertices contribute
$O(n_i^3p^2)$ before normalization; four-cycles contribute $O(n_i^4p)$.
Two disjoint repeated edges give zero covariance when paired by edge, and
in the two crossed pairings contribute $O(p^2\sum_{ef}(P_0)_{ef}^2)=O(p^2d_i)$.
For the mixed trace, condition on one group and let
$S_{iD}=V_i^\top V_i/r_i$. The same pairwise orthogonality and \eqref{cond:proj-mom} give
$\operatorname{Var}\{\tr(S_{iD}D)\}\le C(\tr D)^2/r_i$ for deterministic
$D\succeq0$. The resulting error is $O_P(p/\sqrt N)$.

We also need the training dispersion. The training correction
$\hat\vartheta_i$ is the squared traceless projection of
$U_iU_i^\top$ divided by $(r_{iT}-1)(r_{iT}+2)$. Removing the diagonal noise in
the original subject Gram matrix changes this by $O_P(p/\sqrt{n_i})$ by
the Frobenius bounds $O_P(\sqrt{n_i p})$ and $O_P(n_i\sqrt p)$ for
the diagonal and off-diagonal parts of the centered Gram matrix, respectively. Compressing the traceless projector to hollow
coordinates removes at most $n_i$ from its trace of $(r_{iT}-1)(r_{iT}+2)/2$.
It remains a positive contraction, so the same four-edge bound applies.
Thus $\hat\vartheta_i-\theta_i=O_P(p/\sqrt{n_i}+\sqrt p)$. Together with the
mixed trace bound and $\tr M-\tr\Omega=O_P(\sqrt{p/N})$, this proves
$\hat\xi-\xi=O_P(N^{-1/2}+p^{-1/2})$ and positivity of the training fit.

The identity-weight estimates will also apply to the fitted weight if the change
in the observed components and in their Gram matrices is small. Put $D=I-A_W$. In (ii), or in (iii) along a subsequence
with $n=O(\sqrt p)$ and both group traces bounded below by $c_0p$, let $U$
stack the unscaled training rows. The Gram operator estimate and
$\|E\|_{\rm op}=o_P(p)$ give $\lambda_{\min}(UU^\top)\ge c_0p/2$
with probability tending to one. The Woodbury identity then gives
$0\preceq D\preceq O_P(\eta^2/p)U^\top U$. Orthogonality of the contrast
columns to the mean and denominator columns and the Gram variance bound
give $E\|Ug\|^2=O(np)$ and $E\|V_iU^\top\|_F^2=O(r_i n p)$.
Also $E\|Us\|^2=O(n\|s\|^2)$. Hence $g^\top Dg$ and $\tr(DS_{iD})$
are both $O_P(\eta^2 n)$, $s^\top Ds=O_P(n\|s\|^2/p)$, and
$\|V_iDV_j^\top\|_F=O_P(\eta^2n\sqrt{r_i r_j})$.
Here $\eta^2n=o_P(\sqrt p)$ since either $n=o(\sqrt p)$ or $\eta^2=o_P(1)$.
In the remaining subcase of (iii), $p/N^2\to0$ gives
$\|D\|_{\rm op}\le\eta^2=o_P(p^{-1/2})$. Then the two components, each
$O_P(p)$ before perturbation, change by $o_P(\sqrt p)$.
The normalized Gram perturbation is again $o_P(1)$, since
\[
 \frac{\|V_iDV_j^\top\|_F}{\sqrt{r_i r_jp}}
 \le \frac{\|D\|_{\rm op}
 (\|V_iV_i^\top\|_F\|V_jV_j^\top\|_F)^{1/2}}{\sqrt{r_i r_jp}}
 =O_P\!\left(\|D\|_{\rm op}(1+\sqrt{p/N})\right).
\]
If $n=O(N)$ and both traces are at least $c_0p$, every subsequence
admits a further subsequence on which either $n/\sqrt p$ is bounded
or $n/\sqrt p\to\infty$. The latter implies $p/N^2\to0$.

In (ii) and (iii), $S(A_W)-t=o_P(\sqrt p)$ and
$T(A_W)-T(I_p)=o_P(\sqrt p)$, including the translated mean by
Cauchy--Schwarz for $D$. The perturbed within-group Gram blocks, after
subtracting $s_iI$, have Frobenius norm $O_P(r_i\sqrt p)$ and operator norm
$o_P(r_i\sqrt p)$ by the Gram bounds above. The mixed block has Frobenius
norm $O_P(\sqrt{r_i r_jp})$. Since $\Pi_i(I)=0$, the normalized Gram
perturbation changes each projected or mixed second trace by $o_P(p)$.
Set $G_i^c=G_i-s_i I$. The two cubic estimates have bounded
coefficients tending to one times the following normalized traces.
\[
 \begin{aligned}
 \frac{|\tr\{(G_i^c)^3\}|}{r_i^3}
 &\le \frac{\|G_i^c\|_{\rm op}\|G_i^c\|_F^2}{r_i^3}
    =o_P(p^{3/2}),\\
 \frac{|\tr(G_i^cG_{ij}G_{ji})|}{r_i^2r_j}
 &\le \frac{\|G_i^c\|_{\rm op}\|G_{ij}\|_F^2}{r_i^2r_j}
    =o_P(p^{3/2}).
 \end{aligned}
\]
Now $v_i=O_P(p^2/r_i+p)$ and $s_i-\tr\Sigma_i=o_P(\sqrt p)$ imply
$\hat\kappa_1/t\to_P1$. The other bounds in \eqref{eq:weak-fit} and
positivity follow as in (i).

\emph{Rejection probability.}
The component bounds, $2s^\top Ag=o_P(\sqrt q)$ and
\eqref{eq:weak-fit} yield
\[
 \frac{t(F_W-1)}{\sqrt{2q}}=Z_A+\kappa+o_P(1),\qquad
 \frac{t(\widehat c_\alpha-1)}{\sqrt{2q}}=z_{1-\alpha}+o_P(1).
\]
For the second relation, the fitted numerator is asymptotically normal
after centering and division by $\sqrt{2q}$, and the centered fitted
denominator is $o_P(\sqrt q)$ by Chebyshev's inequality.
The same $Z_A$ occurs at all $J$ fixed orderings, so uniform convergence
of the fitted cdfs and a finite union bound give
\[
 \max_{j\le J}|p_j-\{1-\Phi(Z_A+\kappa)\}|=o_P(1),\qquad
 \Pr\!\left(\Big\{\prod_{j=1}^J p_j\Big\}^{1/J}\le\alpha\right)
 \longrightarrow\Phi(\kappa-z_{1-\alpha}).
\]
The last step follows from \eqref{eq:weak-base} and
$\min_{j\le J}p_j\le(\prod_{j=1}^{J}p_j)^{1/J}\le\max_{j\le J}p_j$.\hfill$\square$

\subsubsection{Bounded covariance rank}\label{app:moments-rank}\label{app:rank}
\begin{theorem}[Bounded covariance rank]\label{thm:finite-rank}
Suppose $1\le\operatorname{rank}(\Sigma_1+\Sigma_2)\le d_*$ for fixed
$d_*$, and $p,N\to\infty$ at arbitrary relative rates. Write $Z_i$ for a
centered observation whitened on the range of $\Sigma_i$ (zero if
$\Sigma_i=0$). For each group and all $\epsilon>0$, suppose
$E[\|Z_i\|^2\mathbf1\{\|Z_i\|>\epsilon\sqrt{n_i}\}]\to0$.
Put $C_0=A_0^{1/2}\Omega A_0^{1/2}$, $t_0=\tr C_0$ and
\[
 u=\tr(C_0^2)/t_0^2,\qquad v=\tr(C_0^3)/t_0^3,\qquad
 b=A_0^{1/2}s/\sqrt{t_0}.
\]
For fixed $0<\alpha<1$, let $k_\alpha$ be the $(1-\alpha)$ quantile of
$1-u^2/v+(v/u)\chi^2_{u^3/v^2}$. If $\|b\|=O(1)$, the rejection
probabilities of $F_W$ and of the test based on the geometric mean over
a fixed number of data-independent orderings both equal
\[
 \Pr\{\|b+(C_0/t_0)^{1/2}Z\|^2>k_\alpha\}+o(1),\qquad Z\sim N_p(0,I_p).
\]
\end{theorem}
The Gaussian probability may vary with $p$ through $b$, $C_0/t_0$ and
$k_\alpha$. The tail condition includes fixed standardized laws with finite
variance, such as a standardized Student $t_3$. Under $H_0$, the limiting
size is $\alpha$ when the nonvanishing eigenvalues of $C_0/t_0$ converge
to equal weights. To see what can happen with unequal weights, take
equal sample sizes and
$\Sigma_1=\Sigma_2=\diag(2,1,0,\ldots,0)$. The nonzero eigenvalues of $C_0/t_0$ tend to
$17/28$ and $11/28$. The corresponding eigenvalues of $A_0$
have limiting ratio $17/22$. At level $5\%$, $k_{.05}\to3.04805825$.
Averaging $\exp\{-14k_{.05}/(11+6\cos^2\theta)\}$ over $\theta$ uniform
on $(0,\pi/2)$ gives a limiting rejection rate of $4.9202\%$, including
for Gaussian observations.

\noindent\textbf{Proof of Theorem~\ref{thm:finite-rank}.}
For a group of size $m$, truncate its whitened rows at norm $\sqrt m$.
If $Z$ denotes one row, then, for $0<\epsilon<1$,
\[
 \begin{aligned}
 m\Pr(\|Z\|>\sqrt m)
 &\le E[\|Z\|^2\mathbf1_{\{\|Z\|>\sqrt m\}}]=o(1),\\
 m^{-1}E[\|Z\|^4\mathbf1_{\{\|Z\|\le\sqrt m\}}]
 &\le \epsilon^2d_*+E[\|Z\|^2\mathbf1_{\{\|Z\|>\epsilon\sqrt m\}}].
 \end{aligned}
\]
Thus the centered truncated row has covariance $I+o(1)$ on the
group support and fourth norm moment $K_m=o(m)$.
Centering leaves every residual contrast unchanged. For any unit
direction let $z$ collect the centered truncated scores, of variance
$\sigma^2$. For a residual projector $P$ of rank $r\asymp m$,
\[
 \begin{aligned}
 E(z^\top Pz)&=r\sigma^2,\\
 \operatorname{Var}(z^\top Pz)
 &=2\sigma^4r+(Ez_1^4-3\sigma^4)\sum_jP_{jj}^2
   \le C(1+K_m)r=o(r^2).
 \end{aligned}
\]
Polarization in at most $d_*$ dimensions yields
$(1-o_P(1))\Sigma_i\preceq X_i^\top PX_i/r\preceq(1+o_P(1))\Sigma_i$
for both residual projectors, including singular $\Sigma_i$.

In particular $M$ obeys the same relative bounds about $\Omega$.
Since $(\tr W_{iT})^2\le d_*\tr(W_{iT}^2)$ and all second-order
cross traces are nonnegative,
\[
 \frac{\widehat Q_T}{\tr(\Omega^2)}\to_P1,\qquad
 \frac{\widehat T_{2,T}}{(\tr\Omega)^2}\to_P1,\qquad
 \frac{1+\hat\xi}{1+\xi}\to_P1.
\]
Here $D_0=1+\xi\ge p/d_*$ and $1-\eta_0^2=2/D_0-1/D_0^2$.
Consequently both ridge coefficients are ratio-consistent. Applying the
order-reversing inverse to $M+\lambda I$ gives
$\|A_0^{-1/2}A_WA_0^{-1/2}-I\|_{\rm op}=o_P(1)$.

For $G^0=V_iA_0V_i^\top$, $C_i^0=A_0^{1/2}\Sigma_iA_0^{1/2}$
and $d=\tr C_i^0>0$, relative covariance consistency gives
\[
 \frac{\tr G^0}{r_id}\to_P1,\qquad
 \frac{\|G^0\|_F^2}{r_i^2\tr\{(C_i^0)^2\}}\to_P1 .
\]
In the projection formula of Appendix~\ref{app:weak}, the fourth norm
moment of each combination of truncated rows is at most
$C(1+K_{n_i})d^2$ by independence and squared coefficients summing to
at most one. Since $d^2\le d_*\tr\{(C_i^0)^2\}$,
\[
 \frac{\|G^0\|_F^2-\|\Pi_i(G^0)\|_F^2}{r_i^2\tr\{(C_i^0)^2\}}
 =O_P\!\left(\frac{1+K_{n_i}}{n_i}\right)=o_P(1),\qquad
 \|G_i-G^0\|_F=o_P(\tr G^0).
\]
Projection is contractive, so $\hat\theta_i$ and $\hat\psi_i$ are
ratio-consistent for $\tr\{(C_i^0)^2\}$ and $d^2$, respectively. A
zero-covariance group contributes zero. For mixed and cubic terms use
$\|a_i A_0^{1/2}(S_{iD}-\Sigma_i)A_0^{1/2}/t_0\|_1=o_P(1)$,
where $\|\cdot\|_1$ denotes the trace norm. In their cyclic products
the normalized factors have bounded trace norm, replacing $A_W$ by
$A_0$ costs $o_P(1)$, and the terms with a factor $1/r_i$ vanish.
Thus
\[
 \frac{S(A_W)}{t_0},\ \frac{\hat\kappa_1}{t_0}\to_P1,\qquad
 \frac{\hat\tau_2}{t_0^2}=O_P(r_*^{-1}),\qquad
 \frac{\hat\kappa_2}{t_0^2}=u+o_P(1),\quad
 \frac{\hat\kappa_3}{t_0^3}=v+o_P(1).
\]
Some $a_i\tr C_i^0\ge t_0/2$, so the fit is valid with probability
tending to one. The inequalities $d_*^{-1}\le u\le1$ and
$u^2\le v\le u^{3/2}$ ensure continuity of clipping, including at the
endpoints. The fitted denominator divided by $t_0$ tends to one.
Along every convergent subsequence of $(u,v)$ the fitted numerator law
has a continuous limit strictly increasing at its interior quantiles.
Hence $\widehat c_\alpha-k_\alpha=o_P(1)$.

For the original mean contrast, whiten $g$ on the support of $\Omega$.
Since $a_i\Sigma_i\preceq\Omega$, a subject's standardized contribution
in any unit direction has absolute value at most $\|Z_i\|/\sqrt{n_i}$.
The bounded-dimensional Lindeberg theorem and $\|b\|=O(1)$ give
\[
 F_W=\frac{(g+s)^\top A_0(g+s)}{t_0}+o_P(1),\qquad
 \Pr(F_W>\widehat c_\alpha)
 =\Pr\!\left(\left\|b+(C_0/t_0)^{1/2}Z\right\|^2>k_\alpha\right)+o(1).
\]
For the probability comparison, take a subsequence on which the
eigenvalues, the corresponding signal coordinates, and the remaining
squared signal length converge. The Gaussian quadratic form then has a
continuous limit since $\lambda_{\max}(C_0/t_0)\ge1/d_*$. For fixed
$J$ orderings the leading quadratic form and fitted limit are common.
A finite union bound and continuity yield $\max_{j\le J}|p_j-p_1|=o_P(1)$.
The geometric mean lies between the extreme $p$-values, giving the same
limit at every $0<\alpha<1$.\hfill$\square$

\FloatBarrier
\Needspace{8\baselineskip}
\section{Additional numerical results}\label{app:numerical}
This appendix gives calibration checks for the original two-sample designs,
comparisons across signal directions, and sensitivity analyses for the
patient expression data and the choice of weight. The numerical records
and scripts cited below are in the accompanying reproducibility archive.
\setcounter{table}{0}
\setcounter{figure}{0}
\renewcommand{\thetable}{\thesection.\arabic{table}}
\renewcommand{\thefigure}{\thesection.\arabic{figure}}
\renewcommand{\theHtable}{supp.\arabic{table}}
\renewcommand{\theHfigure}{supp.\arabic{figure}}
\setlength{\tabcolsep}{4pt}

\subsection{Simulations 1 and 2. The original two-sample designs}\label{sec:s-grid}
For group $i$, generate $y_{ij}=\mu_i+\Sigma_i^{1/2}z_{ij}$ with independent,
standardized innovation coordinates. Models~1--3 use $N(0,1)$, $t_4/\sqrt2$
and $(\chi_1^2-1)/\sqrt2$, respectively. The non-Gaussian models use the
symmetric square root of $\Sigma_i$. In each of the two designs
(Sections~\ref{sec:sim-d1} and~\ref{sec:sim-d2}) the 81 settings cross the three
innovation laws with
\[
\begin{gathered}
 p\in\{50,500,1000\},\qquad \rho_1=0.1,\qquad
 \rho_2\in\{0.1,0.5,0.9\},\\
 (n_1,n_2)\in\{\boldsymbol n_1,\boldsymbol n_2,\boldsymbol n_3\},
 \qquad (\boldsymbol n_1,\boldsymbol n_2,\boldsymbol n_3)
 =\big((30,50),(120,200),(240,400)\big).
\end{gathered}
\]
Set $\mu_2-\mu_1=\delta_* u/\|u\|$ with $u=(1,\ldots,p)^\top$.
Sections~\ref{sec:sim-d1} and~\ref{sec:sim-d2} give the empirical size, nominal
power and adjusted power in all 162 settings. Sections~\ref{sec:s-d1}
and~\ref{sec:s-d2} describe the fitted reference distributions.

Each setting uses 10,000 replications at level $\alpha=0.05$.
The four tests are the two-cumulant $L^2$ test $T_{n,p}$ of \citet{Zhang2021BF}, the original $F_{n,p}$ of \citet{Zhu2024F}, the
centered three-cumulant test NR--3c of \citet{ZhangZhu2022CQ}, and $F_W$. For empirical sizes
$\widehat\alpha_j$ in $J$ settings we report
\[
 \mathrm{ARE}=\frac{100}{J}\sum_{j=1}^J
        \frac{|\widehat\alpha_j-\alpha|}{\alpha}.
\]
Section~\ref{sec:s-baseline-comparison} compares published
benchmarks and includes the normal test $T_{\rm CQ}$ of \citet{ChenQin2010}.

\paragraph{Sensitivity to the choice of cutoff.}
For the two-fold results in Section~\ref{sec:sim}, the empirical cutoff from the
null samples in each half of the 10,000 draws was applied to the shifted
samples in the other half. We compared these results with two alternative
cutoff estimates. In 60 settings with 10,000 additional independent
null draws, mean power for $F_W$ was 77.04\% with the independent cutoff and
77.03\% with two folds. The largest absolute difference within a
setting was 2.48 percentage points.

Across all 162 settings we also used three disjoint batches of 5,000,
2,500 and 2,500 draws for calibration, null evaluation and shifted
evaluation, respectively. For $T_{n,p}$, $F_{n,p}$, NR--3c and $F_W$
in that order, mean adjusted sizes were 4.99\%, 4.99\%, 5.00\% and
5.03\%. Mean adjusted powers were 63.25\%, 63.24\%, 63.27\% and
80.32\%, compared with 63.22\%, 63.22\%, 63.24\% and 80.30\%
using two folds. For $F_W$ the largest absolute within-setting power
difference was 2.81 points. At the nominal cutoff the four overall
AREs were 12.98\%, 10.95\%, 4.96\% and 5.00\%, respectively.

The weighted reference enforces $\widehat d_T\ge1$ and
$\widehat d_S\ge\min(r_1,r_2)$. Among 1,620,000 evaluation samples,
the upper bounds on the third traces were active in 837 numerator fits
and 1,577 denominator fits, with at least one bound active in 1,631
samples. Compared with the fit that imposed only the lower trace
bounds, this changed 15 nominal decisions under the null and 32 under
the alternative.

\subsubsection{Simulation 1. A common covariance spike}\label{sec:s-d1}
Here $\Sigma_i=\sigma_i^2\{(1-\rho_i)I_p+\rho_i\mathbf 1_p\mathbf 1_p^\top\}$,
with $\sigma_1^2=1$ and $\sigma_2^2=2$. Section~\ref{sec:sim-d1} gives empirical size, nominal power and
size-adjusted power for each of the 81 settings.
At $p=500$ in Model~1 with $\boldsymbol n_1$, raising $\rho_2$
from 0.1 to 0.9 reduced the mean fitted numerator degrees of freedom
of $F_{n,p}$ from 90 to 4 and increased those of $F_W$ from 6 to 49.
The per-setting fits for D1 and D2 are in
\nolinkurl{numtabs/grid_d1_paired_df.csv} and
\nolinkurl{numtabs/grid_d2_paired_df.csv}. The numerical sources are
\nolinkurl{numtabs/baseline_counts.csv} and
\nolinkurl{reproduction/grid24/results.csv}.

\paragraph{Reference approximation at weak common correlation.}
At $\rho_1=\rho_2=0.1$ and $(n_1,n_2)=(240,400)$, the nine $F_W$
sizes in Section~\ref{sec:sim-d1} range from 4.09\% to 4.69\%
and average 4.37\% (Monte Carlo standard error of the average,
0.07 percentage points). Mean fitted numerator degrees
of freedom range from 7.60 to 15.18. The upper bounds on the third
traces change no nominal null decisions in these nine settings.
For Gaussian groups and fixed $p$, let the group sizes increase at
a fixed ratio. The weight converges to its population value and the
denominator concentrates. The null numerator has the form
$L\chi^2_1+B\chi^2_{p-1}$ with independent terms, where $L$ and $B$
are the population spike and bulk eigenvalues of the weighted covariance.
Evaluating its exact tail at the population three-cumulant critical value
gives 4.48\%, 4.33\% and 4.30\% at $p=50,500,1000$. The finite-sample
sizes also reflect weight and moment estimation.

\FloatBarrier

\subsubsection{Simulation 2. Unequal marginal variances}\label{sec:s-d2}
Here $\Sigma_i=DR_iD$, where $D_{jj}=(p-j+1)/p$ and
$(R_i)_{jk}=(-1)^{j+k}\rho_i^{|j-k|/10}$.
Section~\ref{sec:sim-d2} gives the corresponding results for all 81 settings
and examines smaller shifts.
For $F_W$, the mean fitted denominator degrees of freedom exceeded
those of the numerator in all 81 settings.

\FloatBarrier

\subsubsection{Comparison with the original two-sample study}
\label{sec:s-baseline-comparison}
Table~\ref{tab:published-comparison} compares the results of
\citet{Zhu2024F} with those obtained here. Each study used
10,000 replications per setting, generated independently across studies.
The published study reported power only for Simulation~1.

\begin{table}[!htbp]\centering\small
\captionsetup{width=.94\linewidth}\caption{Mean empirical size, average relative error (ARE) and nominal power (\%) over the 81 settings of each original design.}\label{tab:published-comparison}
\begin{tabular*}{.94\linewidth}{@{\extracolsep{\fill}}llrrrrrr@{}}\toprule
 & & \multicolumn{3}{c}{Simulation 1} & \multicolumn{3}{c}{Simulation 2} \\
\cmidrule(lr){3-5}\cmidrule(l){6-8}
Source & Test & Size & ARE & Power & Size & ARE & Power \\\midrule
Published & $T_{\rm CQ}$ & 6.86 & 37.27 & 32.46 & 6.63 & 32.56 & --- \\
 & $T_{n,p}$ (NR--2c) & 5.76 & 15.37 & 30.01 & 5.52 & 10.48 & --- \\
 & $F_{n,p}$ & 5.65 & 13.34 & 29.75 & 5.41 & 8.48 & --- \\
\midrule
This study & $T_{n,p}$ (NR--2c) & 5.80 & 16.15 & 30.00 & 5.49 & 9.82 & 99.10 \\
 & $F_{n,p}$ & 5.69 & 14.24 & 29.73 & 5.37 & 7.65 & 98.98 \\
 & NR--3c & 5.04 & 6.04 & 27.76 & 4.89 & 3.89 & 98.75 \\
 & $F_W$ & 4.74 & 6.28 & 59.69 & 4.94 & 3.73 & 100.00 \\
\bottomrule\end{tabular*}
\par\smallskip\begin{minipage}{.94\linewidth}\footnotesize
Published means use the cell entries of Tables 1, 3 and 4 of \citet{Zhu2024F}, who omitted the Simulation~2 powers.
The two sources use separate Monte Carlo samples. In Table~4 of that article the 27 sizes of $T_{\rm CQ}$ at $\rho_2=0.1$ give an ARE of 29.89\%. The printed footer gives 20.89\%. All AREs here use the cell entries.
\end{minipage}\end{table}

For direct comparison with the Chen--Qin normal test $T_{\rm CQ}$,
all five methods were applied to the first 1,000 draws in every setting.
Section~\ref{sec:sim} gives the five-method design averages and
the individual Chen--Qin rates from \nolinkurl{reproduction/cqgrid27/results.csv}.
At a rejection
probability of 5\% (50\%), the Monte Carlo standard error for a single
setting is 0.69 (1.58) percentage points with 1,000 draws and
0.22 (0.50) with 10,000 draws.

For the 54 settings with $\boldsymbol n_1=(30,50)$, the five-method
comparison in Section~\ref{sec:sim-d2} extends those first 1,000
draws to the full 10,000. The standard error in the Chen--Qin
statistic was re-estimated for each null sample and its shifted version.
Under Simulation~1 the mean size-adjusted power was 58.43\% for $F_W$
and 29.09--29.15\% for the other four tests. In Simulation~2 all five
means exceeded 98\%.
\FloatBarrier

\Needspace{8\baselineskip}
\subsection{Simulations 3 and 4. Direction of the mean difference and local power}\label{sec:s-direction}
The fixed-length experiment (Section~\ref{sec:sim-direction}) uses six Gaussian
configurations with $p=500$ and $(n_1,n_2)=(30,50)$. D0 has
$(\Sigma_1,\Sigma_2)=(I_p,2I_p)$. D1 uses the common-spike covariance
of Section~\ref{sec:s-d1} with $(\rho_1,\rho_2)=(0.1,0.9)$. The two D2 configurations
use the unequal marginal variances of Section~\ref{sec:s-d2} with
$(\rho_1,\rho_2)=(0.1,0.1)$ and $(0.1,0.9)$. To specify D3 and D4, put
\[
 v_{1j}=p^{-1/2},\quad v_{2j}=\sqrt{2/p}\cos(2\pi j/p),\quad
 v_{3j}=\sqrt{2/p}\sin(2\pi j/p),\quad w_j=(-1)^j/\sqrt p.
\]
D3 has three shared spikes and D4 has two perpendicular, group-specific spikes:
\begin{align*}
 \text{D3}\quad &\Sigma_i=\sigma_i^2
 \left(I_p+p\sum_{l=1}^3 c_{il}v_lv_l^\top\right),\quad
 c_1=(.4,.2,.1),\quad c_2=(.8,.4,.2),\quad(\sigma_1^2,\sigma_2^2)=(1,2),\\
 \text{D4}\quad &\Sigma_1=I_p+.5p\,v_1v_1^\top,\qquad
 \Sigma_2=2(I_p+.5p\,ww^\top).
\end{align*}
All shift directions have unit length. The linear direction is proportional
to $(1,\ldots,p)^\top$. In D2, the SD-scaled direction is proportional to
$(\varepsilon_j\sqrt{(\Sigma_1)_{jj}})_{j=1}^p$, with the same independent
random signs in both configurations (NumPy seed 10617). D1 uses $v_1$ and
$w$ for parallel and perpendicular shifts. D3 uses $v_1$ and the second
cosine harmonic, orthogonal to its three spikes. D4 uses $v_1,w$ along its
two spikes and $v_2$ perpendicular to both. With $n=n_1+n_2$, set
\[
 c_n=\frac{n_1 n_2}{n},\qquad
 \Omega=\frac{n_2\Sigma_1+n_1\Sigma_2}{n},\qquad
 c_n\delta_*^2=\sqrt{2\tr(\Omega^2)} .
\]
Within a configuration, every direction adds one Gaussian null standard
deviation to the mean of the unweighted quadratic numerator.
Section~\ref{sec:s-local33} gives the local signal sequence used in
Section~\ref{sec:local33}.

All tests use the same samples and shifts within a design. SKK is the coordinatewise
standardized test of \citet{SrivastavaKatayamaKano2013}. AY is the
spike-adjusted test of \citet{AoshimaYata2018}, applied after subtracting
$(\bar y_1+\bar y_2)/2$ from both samples. ARHT is the adaptive regularized
Hotelling test of \citet{Li2020RHT}. Its Gaussian bootstrap assumes equal
covariances, as in D2 at $\rho_2=0.1$. WX is the approximate
randomization test of \citet{WangXu2022}, using random sign changes of
within-group paired differences. Chen WB is the weighted bootstrap of
\citet{ChenShiYanZhang2026}.

Section~\ref{sec:sim-direction} gives the null rejection rates and powers
of the eight tests at nominal and empirical cutoffs.
Within each configuration all methods share the 2,000 evaluation samples.
A separate, common batch of 2,000 null samples determines the cutoff
for each method.
Conditional on the cutoff, the Monte Carlo standard error at 50\%
power is 1.12 percentage points.

WX uses 999 random sign vectors per fit and ARHT uses 2,000 Gaussian
bootstrap draws. At this resolution all 2,000 ARHT calibration
$p$-values were zero in D1 and D2 at $\rho_2=0.9$. A cutoff on these bootstrap $p$-values leaves all calibration samples
tied at zero. Section~\ref{sec:s-arht-score} instead calibrates the
continuous ARHT statistic in these two configurations.

\FloatBarrier

\paragraph{Covariance weighting.}
Table~\ref{tab:s-identity} compares $F(I_p)$ and $F_W$ using identical
residual contrasts and three-cumulant fits apart from the choice of
weight. Each test has its own cutoff, estimated from the 2,000 null
calibration samples. In D0 their adjusted powers
differed by 0.15 percentage points. In D1, weighting increased adjusted
power for a linear or perpendicular shift and reduced it along the shared
spike. The same reversal occurred in D3.
\begin{table}[!htbp]\centering
\captionsetup{width=.94\linewidth}\caption{Rejection rates (\%) for the identity and estimated covariance weights under a common residual split and three-cumulant fit.}\label{tab:s-identity}
\small\setlength{\tabcolsep}{4.8pt}\renewcommand{\arraystretch}{1.06}\begin{tabular*}{.94\linewidth}{@{\extracolsep{\fill}}lrlrrrrrr@{}}\toprule
& & & \multicolumn{2}{c}{Nominal} & \multicolumn{2}{c}{Size-adjusted} & \multicolumn{2}{c}{Difference (pp)} \\
\cmidrule(lr){4-5}\cmidrule(lr){6-7}\cmidrule(l){8-9}
Design & $\rho_2$ & Direction & $F(I_p)$ & $F_W$ & $F(I_p)$ & $F_W$ & $\Delta$ & SE \\
\midrule
D0 &  & Null & 4.85 & 4.85 & 4.75 & 4.80 & 0.05 & 0.05 \\
 &  & Linear & 26.75 & 26.75 & 26.60 & 26.75 & 0.15 & 0.09 \\
\addlinespace[3pt]
D1 & 0.9 & Null & 6.30 & 4.50 & 5.45 & 4.15 & -1.30 & 0.47 \\
 &  & Linear & 22.40 & 99.55 & 20.95 & 99.50 & 78.55 & 0.92 \\
 &  & Shared spike & 24.25 & 17.00 & 22.45 & 16.40 & -6.05 & 0.74 \\
 &  & Perpendicular & 14.70 & 100.00 & 12.95 & 100.00 & 87.05 & 0.75 \\
\addlinespace[3pt]
D2 & 0.1 & Null & 4.60 & 5.05 & 4.50 & 4.15 & -0.35 & 0.42 \\
 &  & Linear & 18.70 & 29.45 & 18.60 & 26.35 & 7.75 & 0.72 \\
 &  & SD-scaled & 19.40 & 28.25 & 19.05 & 25.55 & 6.50 & 0.71 \\
\addlinespace[3pt]
 & 0.9 & Null & 5.00 & 5.30 & 5.30 & 6.15 & 0.85 & 0.61 \\
 &  & Linear & 15.55 & 97.85 & 16.65 & 98.60 & 81.95 & 0.86 \\
 &  & SD-scaled & 16.00 & 93.75 & 16.75 & 95.30 & 78.55 & 0.92 \\
\addlinespace[3pt]
D3 &  & Null & 4.80 & 5.10 & 4.60 & 4.80 & 0.20 & 0.45 \\
 &  & Shared spike & 24.15 & 18.75 & 23.65 & 17.90 & -5.75 & 0.68 \\
 &  & Perpendicular & 13.85 & 100.00 & 12.90 & 100.00 & 87.10 & 0.75 \\
\addlinespace[3pt]
D4 &  & Null & 5.60 & 5.90 & 4.10 & 4.80 & 0.70 & 0.35 \\
 &  & Group 1 spike & 23.10 & 26.00 & 18.70 & 23.85 & 5.15 & 0.60 \\
 &  & Group 2 spike & 24.85 & 20.05 & 19.95 & 17.90 & -2.05 & 0.60 \\
 &  & Perpendicular & 16.35 & 88.85 & 10.75 & 84.95 & 74.20 & 0.98 \\
\bottomrule\end{tabular*}
\par\smallskip\begin{minipage}{.94\linewidth}\footnotesize Each design uses 2,000 common evaluation draws. Method-specific cutoffs for the size-adjusted columns use a separate 2,000 null draws. $\Delta$ is $F_W$ minus $F(I_p)$ in percentage points. Its paired Monte Carlo standard error (SE) conditions on the fitted cutoffs.\end{minipage}
\end{table}

In D4, the 2,000-sample paired AY comparison in Section~\ref{sec:sim-direction} gave 691 rejections after empirical centering and 54 at the
true null mean. The separate 1,000-sample check of centering and spike
count is documented in \nolinkurl{reproduction/external24/README.md}.

\paragraph{Effect of estimating the common center with known projectors.}
For the D4 Gaussian design let
$\Pi_i=I_p-P_i$ project off the population spike of group $i$,
$H=(\Pi_1+\Pi_2)/2$, $a_i=c_n/n_i$, and
$\beta=a_1\beta_1+a_2\beta_2$, where
$\Sigma_i=\beta_iI_p+p\gamma_iP_i$. Denote the unbiased sample
covariances by $\widehat\Sigma_i$. With both projectors known, the
projected statistic at an origin $o$ is
\[
 G(o)=c_n\|\Pi_1(\bar y_1-o)-\Pi_2(\bar y_2-o)\|^2
       -\sum_i a_i\tr(\Pi_i\widehat\Sigma_i).
\]
For the true null mean $\mu$, $E_0G(\mu)=0$. At the empirical origin
$c=(\bar y_1+\bar y_2)/2$, the first term is
$c_n\|H(\bar y_1-\bar y_2)\|^2$. Since $P_1P_2=0$,
\[
 E_0G(c)=\tr(H^2\Omega)-\sum_i a_i\tr(\Pi_i\Sigma_i)
         =\tfrac14 p(a_1\gamma_1+a_2\gamma_2)-\tfrac12\beta
         =85.25 .
\]
In fact $G(o)\overset{d}{=}\sum_{j=1}^5 b_j(o)X_j$ with independent
$X_j\sim\chi^2_{d_j}$ and
\[
\begin{aligned}
 (d_j)_{j=1}^5
     &=(1,1,p-2,(p-1)(n_1-1),(p-1)(n_2-1)),\\
 (b_1(\mu),b_2(\mu))&=(a_2\beta_2,a_1\beta_1),\\
 (b_1(c),b_2(c))&=\tfrac14(\beta+p a_1\gamma_1,\,
                              \beta+p a_2\gamma_2),\\
 (b_3,b_4,b_5)&=(\beta,-a_1\beta_1/(n_1-1),-a_2\beta_2/(n_2-1)).
\end{aligned}
\]
The first three terms come from the two spike directions and their
orthogonal complement, and the remaining terms from the independent
sample covariances. At the same fixed-origin normal critical value,
$z_{.95}\{2\sum_jd_j b_j(\mu)^2\}^{1/2}=71.88$, inversion of the
characteristic function gives null rejection probabilities 0.05342 at
$\mu$ and 0.47373 at $c$. These values isolate the centering effect
with population projectors and variance. The fitted AY comparison in Section~\ref{sec:sim-direction} estimates both quantities.

\subsubsection{Calibrating the continuous ARHT statistic}
\label{sec:s-arht-score}
In D1 and D2 at $\rho_2=0.9$, the Gaussian bootstrap returned zero
exceedances for every null calibration sample. For sample $b$, let
$M_b=\max_{1\le j\le3} Z_{bj}$, where $Z_{bj}$ is the standardized
ARHT statistic at the $j$th candidate ridge parameter. In each design we reject for
$M_b\ge c$, where $c$ is the 100th largest $M_b$ among the 2,000
calibration samples. Both cutoffs were unique. Section~\ref{sec:sim-direction} reports the null
and shifted rejection rates on the same independent samples as the other tests.

The continuous score retains the ordering lost in the finite-bootstrap
$p$-values. Its empirical critical value uses the simulated null
covariance setting. The theoretical ARHT calibration assumes equal
covariances.
\FloatBarrier

\subsubsection{Weighted bootstrap for the Chen--Qin statistic}
\label{sec:s-chen34}
For the six Gaussian configurations, we applied the weighted bootstrap
of \citet[Section~3]{ChenShiYanZhang2026} to the original samples.
For each sample let $U$ be the unscaled Chen--Qin statistic and
$U_b^*$ its bootstrap replicates. With $B=1{,}000$ independent vectors
of standard normal subject multipliers, use
\[
 p_{\rm WB}=\frac{1+\sum_{b=1}^B\mathbf1\{U_b^*\ge U\}}{B+1}.
\]
The bootstrap uses within-group differences between distinct observations,
so the same $U_b^*$ apply to every mean shift of a given sample.

Table~\ref{tab:s-chen34} reports nominal and size-adjusted rejection
rates at level 5\%. For each method the adjusted cutoff is the 100th
smallest $p$-value among 2,000 null calibration samples. Randomization
at ties includes 100 calibration values in expectation. All methods
share the independent evaluation samples. In D1, adjusted powers for
Chen WB and $F_W$ were 22.85\% and 16.40\% along the spike, and 12.50\%
and 100\% perpendicular to it.

As an implementation check we used the equal-correlation Gaussian
design of \citet[Example~1]{ChenShiYanZhang2026}, with $p=400$,
$(n_1,n_2)=(20,30)$, equal signal coordinates and signal-to-noise
ratio 0.1. In 10,000 replications the (size, power) percentages were
$(5.74,20.51)$ with Gaussian multipliers and $(5.37,19.64)$ with
independent random signs on the same samples. The published pair is
$(5.34,25.9)$, leaving a discrepancy in power for both multiplier laws.
Chen et al.\ specify the first two moments of the multipliers and leave
their distribution open. The archive gives the settings, seed and a
direct check of the bootstrap formula by summing over ordered quadruples.

\begin{table}[!htbp]\centering
\captionsetup{width=.94\linewidth}\caption{Simulation 3. Paired rejection rates (\%) for the Chen--Shi--Yan--Zhang weighted bootstrap (WB) and $F_W$.}
\label{tab:s-chen34}
\small\setlength{\tabcolsep}{4pt}\begin{tabular*}{.94\linewidth}{@{\extracolsep{\fill}}llrrrrrr@{}}\toprule
& & \multicolumn{2}{c}{Nominal} & \multicolumn{2}{c}{Size-adjusted} & \multicolumn{2}{c}{Difference (pp)} \\
\cmidrule(lr){3-4}\cmidrule(lr){5-6}\cmidrule(l){7-8}
Design & Direction & WB & $F_W$ & WB & $F_W$ & $\Delta$ & SE \\
\midrule
D0 & Null & 4.65 & 4.85 & 5.00 & 4.80 & -0.20 & 0.24 \\
 & Linear & 25.40 & 26.75 & 26.35 & 26.75 & 0.40 & 0.37 \\
\addlinespace[2pt]
D1 & Null & 5.80 & 4.50 & 5.25 & 4.15 & -1.10 & 0.47 \\
 & Linear & 22.75 & 99.55 & 20.95 & 99.50 & 78.55 & 0.92 \\
 & Shared spike & 24.30 & 17.00 & 22.85 & 16.40 & -6.45 & 0.75 \\
 & Perpendicular & 13.85 & 100.00 & 12.50 & 100.00 & 87.50 & 0.74 \\
\addlinespace[2pt]
D2 ($\rho_2=0.1$) & Null & 4.40 & 5.05 & 4.35 & 4.15 & -0.20 & 0.42 \\
 & Linear & 17.90 & 29.45 & 17.45 & 26.35 & 8.90 & 0.73 \\
 & SD-scaled & 18.60 & 28.25 & 18.25 & 25.55 & 7.30 & 0.73 \\
\addlinespace[2pt]
D2 ($\rho_2=0.9$) & Null & 5.40 & 5.30 & 5.70 & 6.15 & 0.45 & 0.61 \\
 & Linear & 16.25 & 97.85 & 17.80 & 98.60 & 80.80 & 0.88 \\
 & SD-scaled & 16.65 & 93.75 & 18.70 & 95.30 & 76.60 & 0.95 \\
\addlinespace[2pt]
D3 & Null & 4.55 & 5.10 & 4.55 & 4.80 & 0.25 & 0.44 \\
 & Shared spike & 24.00 & 18.75 & 23.75 & 17.90 & -5.85 & 0.68 \\
 & Perpendicular & 14.35 & 100.00 & 13.95 & 100.00 & 86.05 & 0.78 \\
\addlinespace[2pt]
D4 & Null & 5.75 & 5.90 & 4.10 & 4.80 & 0.70 & 0.36 \\
 & Group 1 spike & 22.40 & 26.00 & 18.95 & 23.85 & 4.90 & 0.60 \\
 & Group 2 spike & 24.65 & 20.05 & 20.50 & 17.90 & -2.60 & 0.63 \\
 & Perpendicular & 15.15 & 88.85 & 10.35 & 84.95 & 74.60 & 0.98 \\
\bottomrule\end{tabular*}\par\smallskip
\begin{minipage}{.94\linewidth}\footnotesize Each rate uses 2,000 evaluation samples. $\Delta$ is adjusted $F_W$ minus adjusted WB, in percentage points. Its paired Monte Carlo standard error conditions on the 2,000 calibration samples.\end{minipage}
\end{table}

\subsubsection{Empirical calibration of the Chen--Qin statistic}
\label{sec:s-raw-cq}
For D3 and D4, write the unscaled Chen--Qin statistic as
\[
 U_{\rm CQ}=\|\bar y_1-\bar y_2\|^2
     -\frac{\tr(\widehat\Sigma_1)}{n_1}
     -\frac{\tr(\widehat\Sigma_2)}{n_2},
\]
where $\widehat\Sigma_i$ is the unbiased sample covariance. In each
design the same 2,000 independent null samples supply the 100th largest
$U_{\rm CQ}$ and the 100th smallest fitted $p_W$. We apply these
cutoffs to both null and shifted evaluation samples. The bootstrap in
Section~\ref{sec:s-chen34} instead estimates the reference distribution
for each observed sample.

In D3 the size-adjusted powers of $U_{\rm CQ}$ and $F_W$ were 23.65\%
and 17.90\% along the leading spike and 12.20\% and 100\% for a shift of
equal length perpendicular to all three spikes (Table~\ref{tab:s-raw-cq}).
Table~\ref{tab:s-identity} isolates weighting by holding the residual
split and reference calibration scheme fixed.

\begin{table}[!htbp]\centering
\captionsetup{width=.86\linewidth}\caption{Empirical size and power (\%) of the unstandardized Chen--Qin statistic and $F_W$ at independently estimated cutoffs in Simulation~3.}
\label{tab:s-raw-cq}
\small\begin{tabular*}{.86\linewidth}{@{\extracolsep{\fill}}llrrrr@{}}\toprule
 & & \multicolumn{2}{c}{Rejection rate (\%)} & \multicolumn{2}{c}{Difference (pp)} \\
\cmidrule(lr){3-4}\cmidrule(l){5-6}
Design & Direction & $U_{\rm CQ}$ & $F_W$ & Estimate & Paired SE \\
\midrule
D3 & Null & 3.95 & 4.80 & 0.85 & 0.44 \\
 & Shared spike & 23.65 & 17.90 & -5.75 & 0.68 \\
 & Perpendicular & 12.20 & 100.00 & 87.80 & 0.73 \\
\addlinespace
D4 & Null & 4.30 & 4.80 & 0.50 & 0.36 \\
 & Group 1 spike & 20.45 & 23.85 & 3.40 & 0.61 \\
 & Group 2 spike & 22.15 & 17.90 & -4.25 & 0.68 \\
 & Perpendicular & 11.80 & 84.95 & 73.15 & 1.00 \\
\bottomrule\end{tabular*}
\par\smallskip
\begin{minipage}{.86\linewidth}\footnotesize Each row uses the same 2,000 evaluation samples for both methods. The difference is the rejection rate of $F_W$ minus that of $U_{\rm CQ}$, in percentage points. The paired Monte Carlo standard error conditions on the estimated cutoffs.\end{minipage}
\end{table}

\subsubsection{Separating the numerator and denominator calibrations}
\label{sec:s-calibration-ablation}
For the Gaussian direction experiment, fix the training weight, residual
contrasts, observed $F_W$ and fitted mean $m$ and variance $2v$ of
each component. The two-cumulant fit is $(v/m)\chi^2_{m^2/v}$. The
three-cumulant fit also matches the constrained third trace.
The four numerator/denominator choices are 2c/2c, 2c/3c, 3c/2c and
3c/3c. Each uses a cutoff estimated from 2,000 independent null samples
per configuration. Tables~\ref{tab:calibration-size}
and~\ref{tab:s-calibration-ablation} give the nominal sizes and
size-adjusted powers, respectively.

\begin{table}[!htbp]\centering\small
\captionsetup{width=.82\linewidth}\caption{Simulation 3. Empirical size (\%) of four calibrations of the weighted F ratio.}
\label{tab:calibration-size}
\begin{tabular*}{.82\linewidth}{@{\extracolsep{\fill}}lrrrr@{}}\toprule
& \multicolumn{2}{c}{Numerator 2c} & \multicolumn{2}{c}{Numerator 3c} \\
\cmidrule(lr){2-3}\cmidrule(l){4-5}
Design & Denom. 2c & Denom. 3c & Denom. 2c & Denom. 3c \\
\midrule
D0 & 4.85 & 4.85 & 4.85 & 4.85 \\
D1, $\rho_2=0.9$ & 5.25 & 5.25 & 4.50 & 4.50 \\
D2, $\rho_2=0.1$ & 5.30 & 5.30 & 5.05 & 5.05 \\
D2, $\rho_2=0.9$ & 5.70 & 5.70 & 5.30 & 5.30 \\
D3 & 6.65 & 6.65 & 5.10 & 5.10 \\
D4 & 7.30 & 7.30 & 5.90 & 5.90 \\
\bottomrule\end{tabular*}
\par\smallskip\begin{minipage}{.82\linewidth}\footnotesize
2c and 3c match two and three cumulants, respectively. All four fits use the
same weighted statistic on 2,000 null samples per configuration at nominal level 5\%.
\end{minipage}\end{table}

\begin{table}[!htbp]\centering\small
\captionsetup{width=.92\linewidth}\caption{Simulation 3. Size-adjusted power (\%) of four calibrations of the weighted F ratio.}
\label{tab:s-calibration-ablation}
\begin{tabular*}{.92\linewidth}{@{\extracolsep{\fill}}llrrrr@{}}\toprule
& & \multicolumn{2}{c}{Numerator 2c} & \multicolumn{2}{c}{Numerator 3c} \\
\cmidrule(lr){3-4}\cmidrule(l){5-6}
Design & Direction & Denom. 2c & Denom. 3c & Denom. 2c & Denom. 3c \\
\midrule
D0 & Linear & 26.65 & 26.65 & 26.75 & 26.75 \\
\addlinespace[2pt]
D1, $\rho_2=0.9$ & Linear & 99.60 & 99.60 & 99.50 & 99.50 \\
 & Shared spike & 16.50 & 16.50 & 16.40 & 16.40 \\
 & Perpendicular & 100.00 & 100.00 & 100.00 & 100.00 \\
\addlinespace[2pt]
D2, $\rho_2=0.1$ & Linear & 26.30 & 26.30 & 26.35 & 26.35 \\
 & SD-scaled & 25.60 & 25.60 & 25.55 & 25.55 \\
\addlinespace[2pt]
D2, $\rho_2=0.9$ & Linear & 98.60 & 98.60 & 98.60 & 98.60 \\
 & SD-scaled & 95.50 & 95.50 & 95.30 & 95.30 \\
\addlinespace[2pt]
D3 & Shared spike & 17.75 & 17.75 & 17.90 & 17.90 \\
 & Perpendicular & 100.00 & 100.00 & 100.00 & 100.00 \\
\addlinespace[2pt]
D4 & Group 1 spike & 23.80 & 23.80 & 23.90 & 23.85 \\
 & Group 2 spike & 17.30 & 17.30 & 17.90 & 17.90 \\
 & Perpendicular & 84.95 & 84.95 & 85.00 & 84.95 \\
\bottomrule\end{tabular*}
\par\smallskip\begin{minipage}{.92\linewidth}\footnotesize
Each fit uses its own cutoff estimated from the same 2,000 independent null samples.
Each rate uses the same 2,000 evaluation samples within a configuration.
\end{minipage}\end{table}

At a fixed numerator fit, the two denominator fits agreed on every
null decision at 5\% across all six configurations, although fitted
tail probabilities can differ. At either denominator fit, matching
numerator skewness reduced nominal rejections by 31 in D3 and 28
in D4, with no reversals in the opposite direction (paired Monte Carlo
standard errors 0.28 and 0.26 percentage points). In D1, the same
change reduced nominal size from 5.25\% to 4.50\%.

\subsubsection{Simulation 4. Local power under a common covariance spike}\label{sec:s-local33}
In Gaussian D1, $(\rho_1,\rho_2)=(0.1,0.9)$, $n_1/n=3/8$, and
$\Omega=\beta I_p+\gamma p uu^\top$ with $(\beta,\gamma)=(0.6375,0.7375)$.
Put $u=p^{-1/2}\mathbf1_p$, $v_j=(-1)^j/\sqrt p$, and take
\[
 p=2\operatorname{round}\{250(n/80)^{3/2}\},\qquad
 -s=\sqrt{c_n}(\mu_2-\mu_1)
 =\sqrt{2\beta\sqrt{2p}}\big(\sqrt{1-\varpi}\,u+\sqrt\varpi\,v\big).
\]
The displacement is added to group~2. All three dimensions are even, so
$u^\top v=0$. Both Gaussian power curves are invariant to the sign of $s$. The sequence has $n/p\to0$ and
$p/n^2\to0$.

Each setting uses 2,000 null calibration samples and 2,000 independent
evaluation samples. Rotating $s$ preserves the residual fit on each
evaluation sample. For the nominal and adjusted powers in Section~\ref{sec:local33}, the cutoffs are 0.05 and the 100th smallest fitted null
$p$-value for each test, respectively. The limiting comparison for the original F test uses matched
size. Conditional on the cutoffs, the Monte Carlo standard error is at
most 1.12 percentage points.

At $(n_1,n_2,p)=(30,50,500)$ we use the original D1 draws. For the two
larger settings, simulate the Gaussian coordinates along $u$ and $v$
directly. The remaining subject Gram matrix has distribution
$D W D$, where $W\sim W_n(I_n,p-2)$ is independent of those coordinates
and $D$ is diagonal with the group bulk standard deviations. This gives
the same joint Gaussian sample Gram law as direct simulation.

\subsubsection{The ten-order combined test}
The comparison in Section~\ref{sec:sim-direction} uses the same nine within-group permutations
after the initial order for every sample of a given size. Each null and
shifted sample supplies the original $F$ statistic and all ten weighted
fits. To check comparisons at exactly 5\% empirical size, we also ranked
each shifted score among the unshifted scores of the other 1,999 evaluation
draws. Each method then rejected exactly 100 of the 2,000 null draws.
For the original, weighted and combined tests respectively, D1 aligned
powers were 22.75\%, 17.80\% and 21.25\% at $(30,50)$, and 21.75\%,
16.05\% and 20.60\% at $(60,100)$. D4 perpendicular powers were
12.50\%, 86.05\% and 75.30\%. These leave-one-out decisions share
their reference samples.

\subsubsection{Single-order reference comparisons}\label{sec:s-adaptive46}
Let $p_F$ and $p_W$ be the fitted upper-tail probabilities for
$F_{n,p}$ and $F_W$ in the prespecified subject order. For
$M=\min(p_F,p_W)$ we compared the Bonferroni score $p_B=\min(1,2M)$
and the lower-tail rank
\[
 p_J=\frac{1+\sum_{b=1}^B\mathbf{1}\{M_b\le M\}}{B+1}.
\]
Each $M_b$ uses both statistics from the same calibration draw. Under
exchangeability of the $B+1$ score pairs, the rank of $M$ is uniform
in the absence of ties. Counting all ties in the numerator is conservative.
This calibration is available in Simulation~3 because the null sampling
law is specified separately for each covariance design. The nominal
Bonferroni score needs no reference bank. Its level bound requires
valid marginal tail probabilities. The fitted marginal tails can have
finite-sample error.

\begin{table}[!htbp]\centering\small
\caption{Null rejection and directional power (\%) of the two F tests and their minimum-$p$ combinations in Simulation~3.}\label{tab:adaptive46}
\setlength{\tabcolsep}{3pt}\begin{tabular*}{\linewidth}{@{\extracolsep{\fill}}llrrrrrrr@{}}\toprule
 & & \multicolumn{3}{c}{Nominal cutoff} & \multicolumn{3}{c}{Null-bank rank} & Paired SE (pp)\\
\cmidrule(lr){3-5}\cmidrule(lr){6-8}\cmidrule(l){9-9}
Design & Shift & $F_{n,p}$ & $F_W$ & Bonf. & $F_{n,p}$ & $F_W$ & Joint & Joint vs.\ $F_W$\\\midrule
D0 & Null & 4.90 & 4.85 & 3.00 & 4.80 & 4.80 & 4.95 & 0.17 \\
 & Linear & 26.80 & 26.75 & 17.95 & 26.70 & 26.75 & 27.20 & 0.27 \\
\addlinespace[3pt]
D1 & Null & 6.25 & 4.50 & 4.90 & 5.65 & 4.15 & 5.20 & 0.33 \\
 & Linear & 23.10 & 99.55 & 98.70 & 21.80 & 99.50 & 98.95 & 0.17 \\
 & Shared spike & 24.75 & 17.00 & 20.40 & 24.00 & 16.40 & 20.90 & 0.62 \\
 & Perpendicular & 14.00 & 100.00 & 100.00 & 13.05 & 100.00 & 100.00 & 0.00 \\
\addlinespace[3pt]
D2 ($\rho_2=.1$) & Null & 4.85 & 5.05 & 3.25 & 4.45 & 4.15 & 3.95 & 0.30 \\
 & Linear & 19.70 & 29.45 & 19.45 & 18.55 & 26.35 & 22.75 & 0.49 \\
 & SD-scaled & 20.30 & 28.25 & 20.00 & 19.50 & 25.55 & 22.90 & 0.50 \\
\addlinespace[3pt]
D2 ($\rho_2=.9$) & Null & 5.90 & 5.30 & 5.15 & 5.90 & 6.15 & 6.05 & 0.46 \\
 & Linear & 17.70 & 97.85 & 92.80 & 18.00 & 98.60 & 94.35 & 0.45 \\
 & SD-scaled & 18.35 & 93.75 & 85.40 & 18.60 & 95.30 & 87.50 & 0.60 \\
\addlinespace[3pt]
D3 & Null & 5.10 & 5.10 & 4.25 & 4.30 & 4.80 & 4.15 & 0.37 \\
 & Shared spike & 24.95 & 18.75 & 21.45 & 22.75 & 17.90 & 21.20 & 0.57 \\
 & Perpendicular & 15.65 & 100.00 & 99.85 & 12.60 & 100.00 & 99.85 & 0.09 \\
\addlinespace[3pt]
D4 & Null & 6.50 & 5.90 & 5.00 & 4.05 & 4.80 & 4.45 & 0.32 \\
 & First spike & 24.90 & 26.00 & 22.90 & 19.35 & 23.85 & 20.85 & 0.50 \\
 & Second spike & 26.95 & 20.05 & 22.70 & 20.80 & 17.90 & 20.55 & 0.59 \\
 & Perpendicular & 18.25 & 88.85 & 76.60 & 11.15 & 84.95 & 71.80 & 0.76 \\
\bottomrule\end{tabular*}
\par\smallskip\begin{minipage}{\linewidth}\footnotesize The nominal level is 5\%. Each null or shifted row uses 2,000 evaluation samples. The rank cutoffs use 2,000 separate null samples per design. The paired Monte Carlo standard error of the difference conditions on these cutoffs.\end{minipage}
\end{table}

Within each design, we used the original 2,000 null calibration draws
and 2,000 independent evaluation draws. At 5\% the joint rank rule
rejects when $M$ is strictly below the 100th smallest calibration
minimum. This cutoff was 0.04723 in D0, 0.02739 in D1 and 0.01969 in
D4. The two individual null-bank rank rules reproduced the original
size-adjusted rejection counts in every cell.

Along the shared spike in D1, joint calibration raised power from
16.40\% for $F_W$ to 20.90\%. The original F test attained 24.00\%.
Perpendicular to the spike, both the joint test and $F_W$ rejected in
all 2,000 evaluations. The largest power loss of the joint test relative
to $F_W$ was 13.15 percentage points for the perpendicular direction
in D4. The paired Monte Carlo standard errors of these D1 aligned and
D4 perpendicular differences were 0.62 and 0.76 points conditional on
the cutoffs (Table~\ref{tab:adaptive46}). Resampling the calibration and
evaluation banks independently 2,000 times, with all methods and shifts
kept paired within each bank, gave standard errors of 1.10 and
2.29 points, respectively.

\subsubsection{Null calibration across covariance spectra}
Section~\ref{sec:sim-direction} gives the single-spike and screened null
rejection rates by design. For comparison with its independently
generated D0 size experiment, the original Simulation~3 D0 evaluation
sample at $(n_1,n_2,p)=(30,50,500)$ gave 12.85\% for $p_S$, 5.65\% for $p_A$
and 4.85\% for the screened rule. In D0,
$T_{n,p}/\beta\sim\chi_p^2$ independently of the sample covariances,
where $\beta=a_1+2a_2$.
Conditioning on the observed eigenvalue and trace thus gives a second
check on $p_S$. At $p=500$ the resulting mean rejection probabilities
are 12.495\%, 23.535\% and 28.745\% in order of increasing sample size,
and at $p=2000$ the value is 3.829\%.

In D1 at $(n_1,n_2)=(30,50)$, every evaluation sample passed the
screen. The screened test had empirical powers of 98.70\%, 18.70\% and
100\% for the linear, aligned and perpendicular shifts, respectively. The archived D1 scores also
give the original and weighted component rates for each shift.

At $(n_1,n_2,p)=(60,100,500)$ we also varied the strength of a
common spike. With $u$ fixed, take
$\Sigma_i=\beta_i\{I_p+pr(1-r)^{-1}uu^\top\}$, $(\beta_1,\beta_2)=(1,2)$.
For $r=0.10,0.25,0.40$ the population leading eigenvalue shares are
$r+(1-r)/p=0.1018,0.2515,0.4012$. The threshold is $59^{-1/3}=0.2569$.
Across 2,000 independent null samples per setting, the single-spike
branch was selected in 0\%, 47.30\% and 100\%, and the screened null
rejection rates were 3.75\%, 3.95\% and 4.20\%. For the intermediate share, close to the threshold, the screen selected
each component in roughly half the samples.

\Needspace{5\baselineskip}
\subsection{Whole-blood expression in patients with COVID-19 and healthy controls}\label{sec:s-patient}
The GSE152641 data of \citet{Thair2021}, distributed with the R
package \texttt{HDNRA} \citep{Wang2026HDNRA}, comprise 24 controls, 62 patients and 20,460 genes.

\subsubsection{Observed expression profiles and sensitivity to subject ordering}\label{sec:s-observed}
For read count $c_{jg}$ of gene $g$ in subject $j$, the primary
analysis uses
\[
  x_{jg}=\log_2\!\left(1+
     \frac{10^6 c_{jg}}{\sum_{h=1}^{20{,}460}c_{jh}}\right),
  \qquad
  \mathcal G=\big\{g:\sum_j\mathbf1\{c_{jg}\ge10\}\ge24\big\},
  \qquad |\mathcal G|=15{,}149 .
\]
Table~\ref{tab:s-observed} also reports $\log_2(1+c_{jg})$ on
$\mathcal G$, the same transform on the 20,134 genes with any reads,
and raw counts for all 20,460 genes. The single-order $F_W$ uses the
supplied order within each group. WF-GM uses that order and nine
independently drawn uniform within-group reorderings, with
$p_{\rm GM}=\exp\{10^{-1}\sum_{j=1}^{10}\log p_W^{(j)}\}$.

\begin{table}[!htbp]\centering\small
\captionsetup{width=.96\linewidth}\caption{Tests of equal mean expression under four preprocessing choices (24 controls and 62 patients).}\label{tab:s-observed}
\setlength{\tabcolsep}{3pt}\begin{tabular*}{.96\linewidth}{@{\extracolsep{\fill}}lllll@{}}\toprule
 & \multicolumn{2}{c}{Filtered genes} & \multicolumn{1}{c}{Nonzero genes} & \multicolumn{1}{c}{All genes} \\
\cmidrule(lr){2-3}\cmidrule(lr){4-4}\cmidrule(l){5-5}
Method & Log CPM & Log counts & Log counts & Raw counts \\
\midrule
$T_{\rm CQ}$ & $1.39\times10^{-227}$ & $7.00\times10^{-11}$ & $9.59\times10^{-15}$ & $2.04\times10^{-4}$ \\
$T_{n,p}$ & $2.45\times10^{-64}$ & $1.55\times10^{-15}$ & $2.89\times10^{-21}$ & $6.93\times10^{-3}$ \\
$F_{n,p}$ & $2.54\times10^{-56}$ & $9.58\times10^{-14}$ & $3.78\times10^{-19}$ & $8.67\times10^{-3}$ \\
NR--3c & $2.62\times10^{-27}$ & $3.23\times10^{-8}$ & $3.97\times10^{-9}$ & $9.15\times10^{-3}$ \\
$F_W$ & $6.96\times10^{-19}$ & $2.92\times10^{-19}$ & $1.64\times10^{-19}$ & $3.07\times10^{-11}$ \\
WF-GM & $8.36\times10^{-29}$ & $1.44\times10^{-17}$ & $6.75\times10^{-16}$ & $3.20\times10^{-19}$ \\
\addlinespace[3pt]
Subject-split F & $1.64\times10^{-58}$ & $5.26\times10^{-25}$ & $2.80\times10^{-17}$ & $8.52\times10^{-26}$ \\
SKK & $4.62\times10^{-36}$ & $7.16\times10^{-3}$ & $8.72\times10^{-4}$ & $1.89\times10^{-3}$ \\
AY & $<10^{-300}$ & $<10^{-300}$ & $<10^{-300}$ & $<10^{-300}$ \\
ARHT & 0/20,000 & 0/20,000 & 0/20,000 & 0/20,000 \\
WX & $1/10{,}001$ & $1/10{,}001$ & $1/10{,}001$ & $1.30\times10^{-3}$ \\
\midrule
\multicolumn{5}{@{}l}{\itshape Fitted parameters and statistic for $F_W$} \\
Statistic & 6.485 & 5.323 & 4.109 & 8.723 \\
$\widehat d_T$ & 1.00 & 1.00 & 1.00 & 1.39 \\
$\widehat d_S$ & 17.00 & 17.00 & 17.00 & 17.00 \\
\bottomrule\end{tabular*}
\par\smallskip\begin{minipage}{.96\linewidth}\footnotesize The filtered, nonzero and full sets contain 15,149, 20,134 and 20,460 genes. Entries for ARHT give exceedances in 20,000 bootstrap draws. For WF-GM the entries are geometric means of ten fitted tails. The remaining test rows report $p$-values. The single-order $F_W$ fit uses the supplied subject order. The subject-split F test estimates its weight from the first $r_{iT}+1$ subjects in each group. AY uses the equal-weight pooled center. WX uses a plus-one estimate with 10,000 sign draws.\end{minipage}
\end{table}

The unscaled Chen--Qin statistics were 2,435.806 for filtered log CPM and
3,907.193 for filtered log counts. The bootstrap of \citet{ChenShiYanZhang2026} had
zero exceedances in 10,000 Gaussian multiplier draws on each scale.
The one-sided 95\% binomial upper bound on each underlying conditional
tail is $1-0.05^{1/10{,}000}=3.00\times10^{-4}$. On raw counts,
76 draws equaled or exceeded the statistic, giving
$p=77/10{,}001=0.00770$.

On filtered log CPM, hold $F_W=6.485$ and the first two fitted moments
of each component fixed. Let $p_{ab}$ use $a$ numerator cumulants and
$b$ denominator cumulants. The fitted tails are
\[
  p_{22}=3.04\times10^{-144},\qquad
  p_{32}=7.32\times10^{-19},\qquad
  p_{33}=6.96\times10^{-19}.
\]
All three fits reject at 5\%.

\begin{figure}[!htbp]\centering
\begin{tikzpicture}[x=1.82mm,y=9.3mm,font=\small]
\foreach \t in {-60,-50,-40,-30,-20}{
  \draw[black!15,very thin] (\t,-.42) -- (\t,1.40);
  \node[below] at (\t,-.42) {$\t$};}
\draw[black!55,thin] (-65,-.42) -- (-12,-.42);
\node[below] at (-38.5,-.94) {$\log_{10}(p)$};
\node[left] at (-65,1) {Single order};
\fill[refblue!58] (-25.65253390,0.986316) circle[radius=.7pt];
\fill[refblue!58] (-37.39788214,0.975637) circle[radius=.7pt];
\fill[refblue!58] (-24.26615265,0.888241) circle[radius=.7pt];
\fill[refblue!58] (-30.70394129,0.954314) circle[radius=.7pt];
\fill[refblue!58] (-29.29084276,0.953556) circle[radius=.7pt];
\fill[refblue!58] (-33.30384854,0.961313) circle[radius=.7pt];
\fill[refblue!58] (-24.99696195,1.020490) circle[radius=.7pt];
\fill[refblue!58] (-30.96797019,1.123776) circle[radius=.7pt];
\fill[refblue!58] (-34.40922677,0.890608) circle[radius=.7pt];
\fill[refblue!58] (-31.63395531,1.098193) circle[radius=.7pt];
\fill[refblue!58] (-25.23845373,1.033768) circle[radius=.7pt];
\fill[refblue!58] (-30.64104589,1.035866) circle[radius=.7pt];
\fill[refblue!58] (-34.39697209,0.927234) circle[radius=.7pt];
\fill[refblue!58] (-31.29937350,1.055953) circle[radius=.7pt];
\fill[refblue!58] (-39.01175301,1.096625) circle[radius=.7pt];
\fill[refblue!58] (-22.02828826,1.105964) circle[radius=.7pt];
\fill[refblue!58] (-24.26507902,1.119015) circle[radius=.7pt];
\fill[refblue!58] (-26.33294102,0.925339) circle[radius=.7pt];
\fill[refblue!58] (-40.30256755,0.933894) circle[radius=.7pt];
\fill[refblue!58] (-22.98741816,0.959658) circle[radius=.7pt];
\fill[refblue!58] (-23.80409017,1.088588) circle[radius=.7pt];
\fill[refblue!58] (-43.50862260,0.984470) circle[radius=.7pt];
\fill[refblue!58] (-35.96177342,1.018316) circle[radius=.7pt];
\fill[refblue!58] (-23.94408354,1.022480) circle[radius=.7pt];
\fill[refblue!58] (-30.98470937,1.000075) circle[radius=.7pt];
\fill[refblue!58] (-28.13603142,1.085650) circle[radius=.7pt];
\fill[refblue!58] (-25.35719314,1.073049) circle[radius=.7pt];
\fill[refblue!58] (-39.27920298,0.991632) circle[radius=.7pt];
\fill[refblue!58] (-32.52984912,0.918172) circle[radius=.7pt];
\fill[refblue!58] (-42.82027933,1.074612) circle[radius=.7pt];
\fill[refblue!58] (-28.95492679,0.898085) circle[radius=.7pt];
\fill[refblue!58] (-20.90761891,1.059418) circle[radius=.7pt];
\fill[refblue!58] (-25.20680372,1.068855) circle[radius=.7pt];
\fill[refblue!58] (-33.84530866,0.907128) circle[radius=.7pt];
\fill[refblue!58] (-26.68268454,0.916020) circle[radius=.7pt];
\fill[refblue!58] (-26.86893251,0.881127) circle[radius=.7pt];
\fill[refblue!58] (-25.07795353,0.982798) circle[radius=.7pt];
\fill[refblue!58] (-37.61155089,0.984513) circle[radius=.7pt];
\fill[refblue!58] (-61.88470768,1.058148) circle[radius=.7pt];
\fill[refblue!58] (-31.68085550,1.112870) circle[radius=.7pt];
\fill[refblue!58] (-34.99050730,0.941125) circle[radius=.7pt];
\fill[refblue!58] (-27.21065456,1.056884) circle[radius=.7pt];
\fill[refblue!58] (-31.78511507,1.090460) circle[radius=.7pt];
\fill[refblue!58] (-24.22551311,0.979162) circle[radius=.7pt];
\fill[refblue!58] (-36.78091120,0.972406) circle[radius=.7pt];
\fill[refblue!58] (-36.45280938,0.935486) circle[radius=.7pt];
\fill[refblue!58] (-38.14377967,0.884275) circle[radius=.7pt];
\fill[refblue!58] (-25.50997308,1.068358) circle[radius=.7pt];
\fill[refblue!58] (-26.13845015,0.972901) circle[radius=.7pt];
\fill[refblue!58] (-19.30818110,0.965799) circle[radius=.7pt];
\fill[refblue!58] (-17.69119158,0.978575) circle[radius=.7pt];
\fill[refblue!58] (-40.66835882,0.944037) circle[radius=.7pt];
\fill[refblue!58] (-16.90198539,1.000208) circle[radius=.7pt];
\fill[refblue!58] (-27.11269799,1.049442) circle[radius=.7pt];
\fill[refblue!58] (-28.64981018,0.981432) circle[radius=.7pt];
\fill[refblue!58] (-29.75795493,0.907098) circle[radius=.7pt];
\fill[refblue!58] (-24.99306747,0.988860) circle[radius=.7pt];
\fill[refblue!58] (-25.66066630,0.957815) circle[radius=.7pt];
\fill[refblue!58] (-26.20149380,1.068206) circle[radius=.7pt];
\fill[refblue!58] (-35.34991934,0.947199) circle[radius=.7pt];
\fill[refblue!58] (-36.25933679,0.906313) circle[radius=.7pt];
\fill[refblue!58] (-40.04239095,0.949072) circle[radius=.7pt];
\fill[refblue!58] (-25.07970522,0.946668) circle[radius=.7pt];
\fill[refblue!58] (-39.13064410,1.015551) circle[radius=.7pt];
\fill[refblue!58] (-21.63262790,1.003155) circle[radius=.7pt];
\fill[refblue!58] (-20.88149191,0.967887) circle[radius=.7pt];
\fill[refblue!58] (-19.22468384,0.937075) circle[radius=.7pt];
\fill[refblue!58] (-35.19102969,0.993647) circle[radius=.7pt];
\fill[refblue!58] (-50.87912814,1.063417) circle[radius=.7pt];
\fill[refblue!58] (-38.37193621,1.124611) circle[radius=.7pt];
\fill[refblue!58] (-28.46164873,0.987500) circle[radius=.7pt];
\fill[refblue!58] (-25.32420524,1.065072) circle[radius=.7pt];
\fill[refblue!58] (-20.82606151,0.939708) circle[radius=.7pt];
\fill[refblue!58] (-25.05278332,1.101156) circle[radius=.7pt];
\fill[refblue!58] (-36.64365467,1.046927) circle[radius=.7pt];
\fill[refblue!58] (-30.50881585,1.010280) circle[radius=.7pt];
\fill[refblue!58] (-32.27274314,0.996124) circle[radius=.7pt];
\fill[refblue!58] (-19.41980851,1.008832) circle[radius=.7pt];
\fill[refblue!58] (-35.00069426,0.916515) circle[radius=.7pt];
\fill[refblue!58] (-26.55142894,1.094198) circle[radius=.7pt];
\fill[refblue!58] (-19.90567917,1.081388) circle[radius=.7pt];
\fill[refblue!58] (-29.04739049,1.082939) circle[radius=.7pt];
\fill[refblue!58] (-35.48044105,0.900140) circle[radius=.7pt];
\fill[refblue!58] (-30.88085165,0.992410) circle[radius=.7pt];
\fill[refblue!58] (-19.96060512,0.949480) circle[radius=.7pt];
\fill[refblue!58] (-22.32518964,1.002487) circle[radius=.7pt];
\fill[refblue!58] (-27.39670936,1.063138) circle[radius=.7pt];
\fill[refblue!58] (-31.15400529,1.098784) circle[radius=.7pt];
\fill[refblue!58] (-22.33701279,0.919015) circle[radius=.7pt];
\fill[refblue!58] (-27.74960900,1.020734) circle[radius=.7pt];
\fill[refblue!58] (-32.05327054,1.075831) circle[radius=.7pt];
\fill[refblue!58] (-33.54318968,0.962920) circle[radius=.7pt];
\fill[refblue!58] (-19.06884476,0.983530) circle[radius=.7pt];
\fill[refblue!58] (-49.87860607,0.915432) circle[radius=.7pt];
\fill[refblue!58] (-18.58048255,1.060775) circle[radius=.7pt];
\fill[refblue!58] (-18.83379351,1.042272) circle[radius=.7pt];
\fill[refblue!58] (-31.76918019,1.108718) circle[radius=.7pt];
\fill[refblue!58] (-27.99585649,1.082296) circle[radius=.7pt];
\fill[refblue!58] (-30.05440117,0.972813) circle[radius=.7pt];
\fill[refblue!58] (-21.10750508,1.035433) circle[radius=.7pt];
\draw[black,line width=.9pt] (-40.77595484,1) -- (-19.21689188,1);
\draw[black,line width=1pt] (-28.80236848,0.830) -- (-28.80236848,1.170);
\node[left] at (-65,0) {WF-GM};
\fill[refblue!58] (-28.18638981,-0.013713) circle[radius=.7pt];
\fill[refblue!58] (-29.64728312,-0.019823) circle[radius=.7pt];
\fill[refblue!58] (-26.16819210,-0.002889) circle[radius=.7pt];
\fill[refblue!58] (-29.30716227,0.123959) circle[radius=.7pt];
\fill[refblue!58] (-31.18506860,0.105491) circle[radius=.7pt];
\fill[refblue!58] (-29.15112858,0.048977) circle[radius=.7pt];
\fill[refblue!58] (-27.30195230,0.058241) circle[radius=.7pt];
\fill[refblue!58] (-29.50231466,0.074252) circle[radius=.7pt];
\fill[refblue!58] (-29.42505879,0.112201) circle[radius=.7pt];
\fill[refblue!58] (-27.02554175,-0.056010) circle[radius=.7pt];
\fill[refblue!58] (-26.35522025,-0.016250) circle[radius=.7pt];
\fill[refblue!58] (-28.95593443,-0.006170) circle[radius=.7pt];
\fill[refblue!58] (-25.87350704,-0.106622) circle[radius=.7pt];
\fill[refblue!58] (-27.12593491,0.092335) circle[radius=.7pt];
\fill[refblue!58] (-30.21048491,-0.112901) circle[radius=.7pt];
\fill[refblue!58] (-29.12011731,-0.092537) circle[radius=.7pt];
\fill[refblue!58] (-25.81869108,0.120503) circle[radius=.7pt];
\fill[refblue!58] (-27.57422046,-0.017369) circle[radius=.7pt];
\fill[refblue!58] (-27.78633977,-0.048367) circle[radius=.7pt];
\fill[refblue!58] (-27.65146836,-0.124714) circle[radius=.7pt];
\fill[refblue!58] (-33.09805867,0.065361) circle[radius=.7pt];
\fill[refblue!58] (-30.04762904,0.025438) circle[radius=.7pt];
\fill[refblue!58] (-31.65959819,0.007803) circle[radius=.7pt];
\fill[refblue!58] (-27.30417447,-0.051802) circle[radius=.7pt];
\fill[refblue!58] (-27.94573849,-0.115696) circle[radius=.7pt];
\fill[refblue!58] (-25.45038486,-0.062649) circle[radius=.7pt];
\fill[refblue!58] (-27.97382143,-0.094894) circle[radius=.7pt];
\fill[refblue!58] (-34.12280222,0.106576) circle[radius=.7pt];
\fill[refblue!58] (-27.91669797,-0.081034) circle[radius=.7pt];
\fill[refblue!58] (-32.51637610,-0.077063) circle[radius=.7pt];
\fill[refblue!58] (-27.82910691,-0.097509) circle[radius=.7pt];
\fill[refblue!58] (-29.03889225,0.080405) circle[radius=.7pt];
\fill[refblue!58] (-26.31365504,-0.003968) circle[radius=.7pt];
\fill[refblue!58] (-27.87094911,0.044733) circle[radius=.7pt];
\fill[refblue!58] (-26.31863173,-0.067794) circle[radius=.7pt];
\fill[refblue!58] (-30.42432997,-0.062731) circle[radius=.7pt];
\fill[refblue!58] (-26.42589406,0.088589) circle[radius=.7pt];
\fill[refblue!58] (-30.20923806,0.010434) circle[radius=.7pt];
\fill[refblue!58] (-31.46224342,0.011845) circle[radius=.7pt];
\fill[refblue!58] (-28.68373435,-0.075198) circle[radius=.7pt];
\fill[refblue!58] (-26.49480354,0.093138) circle[radius=.7pt];
\fill[refblue!58] (-32.30415098,0.025051) circle[radius=.7pt];
\fill[refblue!58] (-29.16657836,0.075158) circle[radius=.7pt];
\fill[refblue!58] (-28.86137005,0.111962) circle[radius=.7pt];
\fill[refblue!58] (-34.27574548,-0.092479) circle[radius=.7pt];
\fill[refblue!58] (-29.82116561,-0.028216) circle[radius=.7pt];
\fill[refblue!58] (-27.96903418,0.124342) circle[radius=.7pt];
\fill[refblue!58] (-27.58827506,-0.084306) circle[radius=.7pt];
\fill[refblue!58] (-28.87358108,0.091775) circle[radius=.7pt];
\fill[refblue!58] (-30.60376691,0.075243) circle[radius=.7pt];
\fill[refblue!58] (-27.35905917,-0.061284) circle[radius=.7pt];
\fill[refblue!58] (-29.76556129,0.006479) circle[radius=.7pt];
\fill[refblue!58] (-25.66837752,-0.040324) circle[radius=.7pt];
\fill[refblue!58] (-27.38410509,0.092932) circle[radius=.7pt];
\fill[refblue!58] (-27.27297834,-0.081567) circle[radius=.7pt];
\fill[refblue!58] (-29.80645140,-0.124880) circle[radius=.7pt];
\fill[refblue!58] (-29.55410569,0.025445) circle[radius=.7pt];
\fill[refblue!58] (-28.68080684,0.008806) circle[radius=.7pt];
\fill[refblue!58] (-30.09119899,-0.057947) circle[radius=.7pt];
\fill[refblue!58] (-28.53532066,0.007710) circle[radius=.7pt];
\fill[refblue!58] (-26.51554369,0.058806) circle[radius=.7pt];
\fill[refblue!58] (-29.44281003,-0.105744) circle[radius=.7pt];
\fill[refblue!58] (-27.66646954,0.062564) circle[radius=.7pt];
\fill[refblue!58] (-31.88884474,-0.078245) circle[radius=.7pt];
\fill[refblue!58] (-27.82719614,-0.026198) circle[radius=.7pt];
\fill[refblue!58] (-27.61237451,-0.033608) circle[radius=.7pt];
\fill[refblue!58] (-29.73558664,-0.098874) circle[radius=.7pt];
\fill[refblue!58] (-28.16160253,-0.013060) circle[radius=.7pt];
\fill[refblue!58] (-33.08239520,-0.090728) circle[radius=.7pt];
\fill[refblue!58] (-30.27896556,-0.061347) circle[radius=.7pt];
\fill[refblue!58] (-28.40832085,-0.078292) circle[radius=.7pt];
\fill[refblue!58] (-26.68760841,0.057422) circle[radius=.7pt];
\fill[refblue!58] (-26.88906218,0.033266) circle[radius=.7pt];
\fill[refblue!58] (-28.42322635,-0.061940) circle[radius=.7pt];
\fill[refblue!58] (-32.36024500,0.024366) circle[radius=.7pt];
\fill[refblue!58] (-27.95997057,-0.075594) circle[radius=.7pt];
\fill[refblue!58] (-27.97626600,-0.066284) circle[radius=.7pt];
\fill[refblue!58] (-28.32956589,0.051224) circle[radius=.7pt];
\fill[refblue!58] (-32.08135560,0.005235) circle[radius=.7pt];
\fill[refblue!58] (-29.67286874,-0.014931) circle[radius=.7pt];
\fill[refblue!58] (-26.39019959,0.090187) circle[radius=.7pt];
\fill[refblue!58] (-29.80496035,0.107729) circle[radius=.7pt];
\fill[refblue!58] (-31.94698890,-0.089590) circle[radius=.7pt];
\fill[refblue!58] (-29.45727154,0.097456) circle[radius=.7pt];
\fill[refblue!58] (-29.84323520,-0.043161) circle[radius=.7pt];
\fill[refblue!58] (-26.51487296,0.049125) circle[radius=.7pt];
\fill[refblue!58] (-27.40356938,0.098243) circle[radius=.7pt];
\fill[refblue!58] (-31.60402945,0.101710) circle[radius=.7pt];
\fill[refblue!58] (-29.00704358,-0.058827) circle[radius=.7pt];
\fill[refblue!58] (-28.06064156,0.033389) circle[radius=.7pt];
\fill[refblue!58] (-27.52395973,0.044532) circle[radius=.7pt];
\fill[refblue!58] (-26.69714598,-0.021492) circle[radius=.7pt];
\fill[refblue!58] (-24.55339418,0.116201) circle[radius=.7pt];
\fill[refblue!58] (-30.07272982,0.051597) circle[radius=.7pt];
\fill[refblue!58] (-25.82556261,-0.124454) circle[radius=.7pt];
\fill[refblue!58] (-28.36079905,0.100617) circle[radius=.7pt];
\fill[refblue!58] (-33.43192187,-0.011001) circle[radius=.7pt];
\fill[refblue!58] (-30.70941601,-0.066253) circle[radius=.7pt];
\fill[refblue!58] (-27.64109629,0.116382) circle[radius=.7pt];
\fill[refblue!58] (-28.99392424,0.056205) circle[radius=.7pt];
\draw[black,line width=.9pt] (-32.54467705,0) -- (-25.87110982,0);
\draw[black,line width=1pt] (-28.47927351,-0.170) -- (-28.47927351,0.170);
\end{tikzpicture}

\caption{Ordering sensitivity on filtered log CPM. Each point corresponds
to one of 100 matched batches. The horizontal bars span the 5th to 95th
percentiles and the vertical marks indicate medians.}
\label{fig:s-ordering}
\end{figure}
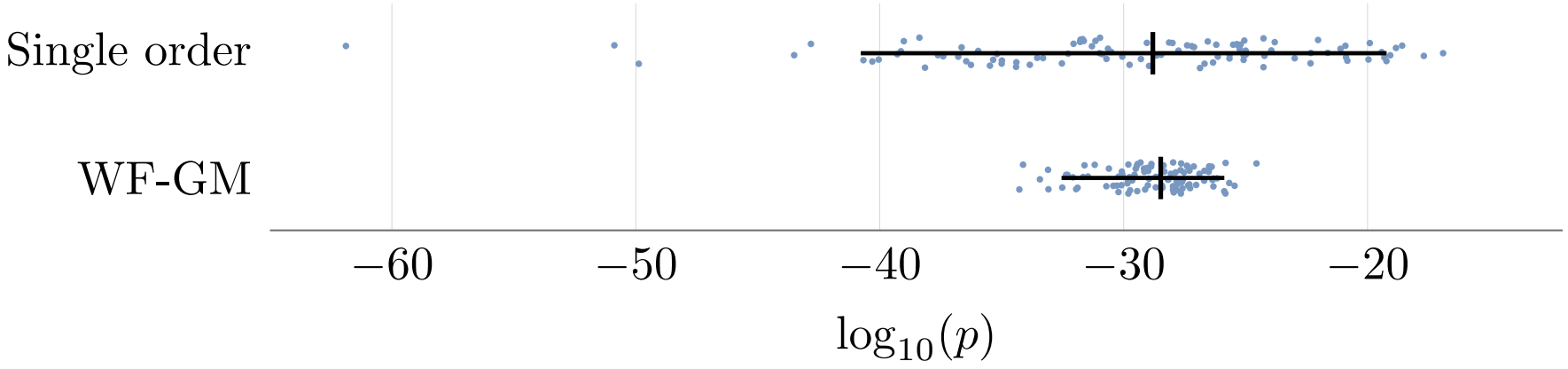

Each of 100 ordering batches on filtered log CPM uses the first of ten
random orders for $F_W$ and all ten for WF-GM
(Figure~\ref{fig:s-ordering}). The empirical 5th and 95th percentiles
of the base-10 log of the reported value were $(-40.8,-19.2)$ for $F_W$ and $(-32.5,-25.9)$
for WF-GM.

\FloatBarrier

\subsubsection{Patient-split experiment}
The eight-method comparison uses random groups of 24 and 38 patients on
filtered log CPM. Of its four fixed unit directions, two come from the
same Gaussian vector, with or without coordinatewise scaling by the
patient standard deviations. Each is projected off the first ten patient
principal components and normalized. The other two follow the observed
patient--control mean difference and patient PC1, with absolute cosine
0.607. For the four-method comparison in Table~\ref{tab:patient-geometry},
the second projected direction instead uses the unscaled Gaussian vector
restricted to PCs 11--61.

For direction $u$, add $\ell\delta_\star u$ to every subject in the second
group, where $c_n\delta_\star^2=\sqrt{2\tr(S_P^2)}$ and $S_P$ is the
patient sample covariance. Table~\ref{tab:s-cpm-nominal} gives nominal
rejection rates. Adjusted cutoffs use 5,000 separate unshifted partitions
of the same cohort. Tables~\ref{tab:s-cpm-adjusted} and~\ref{tab:patient-power}
give powers at these independently estimated cutoffs for $\ell=0.5$
and $1.5$, respectively. The latter
also gives held-out null rejection rates for all eight methods.
Monte Carlo errors condition on the profiles, directions and fitted
cutoffs. The archive gives each cutoff and the standard errors of
paired differences computed from discordant decisions.

\begin{table}[!htbp]\centering\small
\captionsetup{width=.96\linewidth}\caption{Nominal rejection rates (\%) in 1,000 partitions of the 62 patients on log CPM.}\label{tab:s-cpm-nominal}
\setlength{\tabcolsep}{2.5pt}\begin{tabular*}{.96\linewidth}{@{\extracolsep{\fill}}lrrrrrrrrr@{}}\toprule
 &  & \multicolumn{4}{c}{Normal-reference methods} & \multicolumn{4}{c}{Other methods} \\

\cmidrule(lr){3-6}\cmidrule(l){7-10}
Shift direction & $\ell$ & $F_{n,p}$ & NR--3c & $F_W$ & WF-GM & SKK & AY & ARHT & WX \\
\midrule
No shift & 0 & 6.4 & 5.3 & 7.0 & 5.6 & 0.3 & 5.8 & 6.0 & 6.3 \\
\addlinespace[2pt]
Orthogonal & 0.5 & 8.5 & 8.1 & 24.9 & 24.3 & 0.3 & 17.8 & 96.6 & 7.5 \\
 & 1.5 & 67.3 & 61.8 & 100.0 & 100.0 & 7.1 & 100.0 & 100.0 & 65.1 \\
\addlinespace[2pt]
SD-scaled, then projected & 0.5 & 8.5 & 8.0 & 24.9 & 24.4 & 0.3 & 17.5 & 96.2 & 7.5 \\
 & 1.5 & 66.8 & 61.6 & 100.0 & 100.0 & 1.9 & 100.0 & 100.0 & 65.0 \\
\addlinespace[2pt]
Observed mean difference & 0.5 & 9.4 & 8.3 & 12.1 & 11.8 & 0.7 & 11.1 & 13.7 & 8.7 \\
 & 1.5 & 52.8 & 50.3 & 90.0 & 93.3 & 4.9 & 76.9 & 100.0 & 51.7 \\
\addlinespace[2pt]
First patient PC & 0.5 & 10.8 & 10.1 & 7.8 & 7.1 & 1.3 & 5.5 & 9.2 & 10.7 \\
 & 1.5 & 49.3 & 47.7 & 20.4 & 20.4 & 11.4 & 3.9 & 41.4 & 49.1 \\
\bottomrule\end{tabular*}
\par\smallskip\begin{minipage}{.96\linewidth}\footnotesize Groups contain 24 and 38 patients. Each test uses its nominal 5\% cutoff. Both projected shifts are orthogonal to the first ten patient principal components.\end{minipage}
\end{table}

\begin{table}[!htbp]\centering\small
\captionsetup{width=.96\linewidth}\caption{Size-adjusted rejection rates (\%) in 1,000 partitions of the 62 patients on log CPM for shifts of length $0.5\delta_\star$.}\label{tab:s-cpm-adjusted}
\setlength{\tabcolsep}{2.5pt}\begin{tabular*}{.96\linewidth}{@{\extracolsep{\fill}}lrrrrrrrr@{}}\toprule
 & \multicolumn{4}{c}{Normal-reference methods} & \multicolumn{4}{c}{Other methods} \\

\cmidrule(lr){2-5}\cmidrule(l){6-9}
Shift direction & $F_{n,p}$ & NR--3c & $F_W$ & WF-GM & SKK & AY & ARHT & WX \\
\midrule
Orthogonal & 8.1 & 8.1 & 24.7 & 28.8 & 8.9 & 17.4 & 94.0 & 6.8 \\
SD-scaled, then projected & 8.1 & 8.1 & 24.9 & 28.7 & 8.1 & 17.5 & 93.5 & 6.8 \\
Observed mean difference & 8.6 & 8.5 & 12.0 & 14.2 & 8.1 & 11.1 & 12.6 & 7.9 \\
First patient PC & 10.2 & 10.1 & 7.8 & 8.4 & 10.2 & 5.3 & 8.6 & 10.0 \\
\bottomrule\end{tabular*}
\par\smallskip\begin{minipage}{.96\linewidth}\footnotesize Groups contain 24 and 38 patients. Each adjusted cutoff uses 5,000 separate unshifted partitions. Both projected shifts are orthogonal to the first ten patient principal components.\end{minipage}
\end{table}

\begin{table}[!htbp]\centering\small
\captionsetup{width=.96\linewidth}\caption{Size-adjusted rejection rates (\%) in 1,000 partitions of the 62 patients on log CPM, with nonzero shifts of length $1.5\delta_\star$.}\label{tab:patient-power}
\setlength{\tabcolsep}{2.5pt}\begin{tabular*}{.96\linewidth}{@{\extracolsep{\fill}}lrrrrrrrr@{}}\toprule
 & \multicolumn{4}{c}{Normal-reference methods} & \multicolumn{4}{c}{Other methods} \\

\cmidrule(lr){2-5}\cmidrule(l){6-9}
Shift direction & $F_{n,p}$ & NR--3c & $F_W$ & WF-GM & SKK & AY & ARHT & WX \\
\midrule
No shift & 5.7 & 5.3 & 6.9 & 6.6 & 5.6 & 5.8 & 5.1 & 5.3 \\
Orthogonal & 63.1 & 62.6 & 100.0 & 100.0 & 100.0 & 100.0 & 100.0 & 57.8 \\
SD-scaled, then projected & 63.0 & 62.7 & 100.0 & 100.0 & 57.6 & 100.0 & 100.0 & 58.1 \\
Observed mean difference & 51.4 & 50.7 & 90.0 & 95.0 & 40.4 & 76.9 & 100.0 & 47.7 \\
First patient PC & 48.7 & 48.5 & 20.4 & 21.7 & 45.8 & 3.8 & 39.8 & 47.1 \\
\bottomrule\end{tabular*}
\par\smallskip\begin{minipage}{.96\linewidth}\footnotesize Groups contain 24 and 38 patients. Each adjusted cutoff uses 5,000 separate unshifted partitions.\end{minipage}
\end{table}

\subsubsection{Shifts within the observed patient subspace}
Let $X$ contain the 62 centered patient profiles in its rows. Write
$v_1,\dots,v_{61}$ for the orthonormal eigenvectors of $S_P=X^\top X/61$
with positive eigenvalues in decreasing order, and let
$P_{a:b}=\sum_{j=a}^b v_jv_j^\top$. For the Gaussian vector $g$ used
in the preceding comparisons, take $z=g$ or $z=Dg$, where $D$ is
diagonal with the patient standard deviations. In each case the two
unit directions are
\[
 u_{\perp}=\frac{(I-P_{1:10})z}{\|(I-P_{1:10})z\|},
 \qquad
 u_{\rm row}=\frac{P_{11:61}z}{\|P_{11:61}z\|}.
\]
For $z=g$ and $Dg$, respectively, $\|P_{1:61}u_\perp\|^2=0.00265$
and $0.00443$. The cosine between the two $u_\perp$ directions was
0.941. Projecting onto PCs 11--61 raised the empirical directional
variance $u^\top S_Pu$ from 0.071 to 26.88 for $g$ and from
0.115 to 25.84 for $Dg$. The population covariance can have positive
variance outside this sample subspace. Table~\ref{tab:s-patient-scaled}
uses the original partitions and cutoffs for all three methods.
\begin{table}[!htbp]\centering\small
\captionsetup{width=.88\linewidth}\caption{Size-adjusted power (\%) for shifts formed after coordinatewise scaling by the patient standard deviations.}\label{tab:s-patient-scaled}
\setlength{\tabcolsep}{3.5pt}\begin{tabular*}{.88\linewidth}{@{\extracolsep{\fill}}lrrrrrr@{}}\toprule
 & \multicolumn{3}{c}{Shift length $0.5\delta_\star$} & \multicolumn{3}{c}{Shift length $1.5\delta_\star$} \\
\cmidrule(lr){2-4}\cmidrule(l){5-7}
Shift direction & $F_{n,p}$ & $F_W$ & ARHT & $F_{n,p}$ & $F_W$ & ARHT \\
\midrule
Perpendicular to PC1--10 & 8.1 & 24.9 & 93.5 & 63.0 & 100.0 & 100.0 \\
Restricted to PC11--61 & 8.0 & 23.1 & 16.2 & 63.7 & 100.0 & 52.9 \\
\bottomrule\end{tabular*}
\par\smallskip\begin{minipage}{.88\linewidth}\footnotesize The Gaussian draw, shift lengths and partitions match the unscaled experiment in Section~\ref{sec:data}. Each method uses its cutoff from 5,000 independent unshifted partitions.\end{minipage}
\end{table}

\paragraph{Ordering at the decision threshold.}
The geometric mean WF-GM in Section~\ref{sec:s-observed} summarizes the fitted tails
over the ten orderings. Its null distribution depends on their joint
law, and comparing it directly with 0.05 has no general finite-sample
level guarantee \citep{VovkWang2020}. Under $H_0$ and
Conditions~\ref{cond:spike} and~\ref{cond:spikebulk}, however,
$\max_{1\le j\le10}|p_W^{(j)}-p_W^{(1)}|\to_P0$ for ten fixed orders
(Appendix~\ref{app:repeated-orders}).
At level 5\%, $F_W$ and WF-GM rejected 70 and 56 of the 1,000
unshifted partitions, respectively. The two discordant counts were
27 ($F_W$ alone) and 13 (WF-GM alone). Across the ten individual
orderings, 7 partitions rejected in every order and 826 in none.
The remaining 167 gave both decisions. If $r_b$ of the ten orders
reject in partition $b$, its number of discordant order pairs is
$r_b(10-r_b)$. The average disagreement rate was
\[
 \frac{1}{1000}\sum_{b=1}^{1000}
       \frac{r_b(10-r_b)}{\binom{10}{2}}=5.94\%.
\]

\paragraph{Conditional calibration and power.}
Given the 62 profiles and fixed directions, the 5,000 calibration
partitions and 1,000 evaluation partitions are independent draws.
Within a partition the groups are complementary, and methods, shifts
and orders use the same subjects. The paired standard errors describe
Monte Carlo variation conditional on the profiles and cutoffs.
Variation across cohorts or calibration runs requires separate replication.

The independent calibration partitions gave cutoffs of 0.04946 for $F_W$
and 0.05947 for WF-GM, with held-out null rejection rates of 6.9\% and 6.6\%.
For the unscaled perpendicular shift at $\ell=0.5$, their nominal
powers were 24.9\% and 24.3\%, and their adjusted powers 24.7\% and
28.8\%. At $\ell=1.5$, the adjusted powers were 90.0\% and 95.0\%
along the observed mean difference, and 20.4\% and 21.7\% along PC1.
The original $F_{n,p}$ had 48.7\% adjusted power along PC1.

\paragraph{Third-trace bounds in the observed comparison.}
Table~\ref{tab:s-patient-trace-bounds} fixes the subject order and the
fitted means and variances. The lower bounds on the third traces were
inactive on all four scales. The upper bounds determined both
degrees of freedom on each log scale and the denominator degrees of
freedom on raw counts. On filtered log counts, imposing the upper
bounds changed the fitted tail by a factor exceeding $10^8$ for the same
statistic. All four scales support rejection at conventional levels,
while the fitted tail magnitudes are sensitive to the bounds.

\begin{table}[!htbp]\centering\small
\captionsetup{width=.96\linewidth}\caption{Fitted degrees of freedom and upper-tail probabilities for $F_W$ in the supplied subject order.}
\label{tab:s-patient-trace-bounds}
\setlength{\tabcolsep}{3pt}
\begin{tabular*}{.96\linewidth}{@{\extracolsep{\fill}}lrrlrrl@{}}\toprule
 & \multicolumn{3}{c}{Lower bounds only} & \multicolumn{3}{c}{Both bounds} \\
\cmidrule(lr){2-4}\cmidrule(l){5-7}
Preprocessing & $\widehat d_T$ & $\widehat d_S$ & $p$-value & $\widehat d_T$ & $\widehat d_S$ & $p$-value \\
\midrule
Filtered log CPM & 0.852 & 4.356 & $9.67\times10^{-18}$ & 1.000 & 17 & $6.96\times10^{-19}$ \\
Filtered log counts & 0.206 & 0.920 & $9.55\times10^{-11}$ & 1.000 & 17 & $2.92\times10^{-19}$ \\
Nonzero-gene log counts & 0.203 & 0.811 & $8.62\times10^{-11}$ & 1.000 & 17 & $1.64\times10^{-19}$ \\
Raw counts & 1.391 & 13.459 & $3.01\times10^{-11}$ & 1.391 & 17 & $3.07\times10^{-11}$ \\
\bottomrule\end{tabular*}
\end{table}

\subsubsection{Order aggregation and matched empirical size}\label{sec:s-order46}
We applied the combined tests of Section~\ref{sec:combined46} to the same
5,000 calibration and 1,000 evaluation partitions. The first weighted fit
used the order drawn with the partition. The same nine additional
within-group permutations were then used for all partitions. Let $s_b^0$ and
$s_b^h$ be the lower-tail scores on the unshifted and shifted versions of
evaluation partition $b$, and $s_j^{\rm cal}$ the calibration scores.
Table~\ref{tab:order46-patient} compares nominal cutoffs with two rank tests,
\[
 p_{b,h}^{\rm ind}
 =\frac{1+\sum_{j=1}^{5000}\mathbf1\{s_j^{\rm cal}\le s_b^h\}}{5001},
 \qquad
 p_{b,h}^{\rm loo}
 =\frac{1+\sum_{j\ne b}\mathbf1\{s_j^0\le s_b^h\}}{1000}.
\]
Conditional on the fixed patient panel, directions and permutation bank,
the original and weighted $F$ scores and their combinations are exchangeable
across independent ordered partitions under the unshifted design.
For these scores the rank tests therefore control rejection probability
over random partitions, including ties with the displayed rule.
The leave-one-out ranks exclude the paired null observation. All six
methods rejected exactly 50 of the 1,000 evaluation nulls at this cutoff.
The leave-one-out rejection indicators share their calibration scores.

\begin{table}[!htbp]\centering
\captionsetup{width=.94\linewidth}\caption{Rejections (\%) after order and direction aggregation in the patient partitions.}\label{tab:order46-patient}
\small\begin{tabular*}{.94\linewidth}{@{\extracolsep{\fill}}llrrrrr@{}}\toprule
 & & & \multicolumn{4}{c}{Shift of length $1.5\delta_\star$} \\
\cmidrule(l){4-7}Cutoff & Method & Null & Off PC1--10 & PC11--61 & Observed & PC1 \\\midrule
Nominal & $F_{n,p}$ & 6.4 & 67.3 & 67.3 & 52.8 & 49.3 \\
 & $F_W$ & 7.0 & 100.0 & 100.0 & 90.0 & 20.4 \\
 & $p_B$ & 5.9 & 100.0 & 99.8 & 82.6 & 43.4 \\
 & $p_{\rm ord}$ & 2.5 & 100.0 & 100.0 & 85.1 & 13.8 \\
 & $p_{\rm both}$ & 4.2 & 100.0 & 99.9 & 77.2 & 43.1 \\
 & ARHT & 6.0 & 100.0 & 55.4 & 100.0 & 41.4 \\
\midrule
Independent rank & $F_{n,p}$ & 5.7 & 63.1 & 62.3 & 51.4 & 48.7 \\
 & $F_W$ & 6.9 & 100.0 & 100.0 & 90.0 & 20.4 \\
 & $p_B$ & 5.4 & 100.0 & 99.8 & 81.2 & 42.8 \\
 & $p_{\rm ord}$ & 6.1 & 100.0 & 100.0 & 95.2 & 22.3 \\
 & $p_{\rm both}$ & 5.8 & 100.0 & 100.0 & 82.2 & 46.3 \\
 & ARHT & 5.1 & 100.0 & 51.7 & 100.0 & 39.8 \\
\midrule
Leave-one-out rank & $F_{n,p}$ & 5.0 & 59.3 & 58.7 & 49.2 & 47.0 \\
 & $F_W$ & 5.0 & 100.0 & 99.8 & 83.9 & 15.0 \\
 & $p_B$ & 5.0 & 100.0 & 99.7 & 80.0 & 42.2 \\
 & $p_{\rm ord}$ & 5.0 & 100.0 & 100.0 & 92.3 & 18.8 \\
 & $p_{\rm both}$ & 5.0 & 100.0 & 99.9 & 80.1 & 45.0 \\
 & ARHT & 5.0 & 100.0 & 49.7 & 100.0 & 38.5 \\
\bottomrule\end{tabular*}
\par\smallskip\begin{minipage}{.94\linewidth}\footnotesize
Each row uses the same 1,000 evaluation partitions. Independent ranks use 5,000 null partitions. Leave-one-out ranks use the other 999 evaluation null scores. All methods use a 5\% cutoff.\end{minipage}\end{table}

At this common empirical size, the observed mean-difference direction
gave powers of 49.2\%, 83.9\% and 80.1\% for $F_{n,p}$, $F_W$ and
$p_{\rm both}$ at $1.5\delta_\star$. Along PC1 the corresponding powers
were 47.0\%, 15.0\% and 45.0\%. For a second set of ten prespecified permutations, all ten relative
orders were redrawn, including the first. We compared null decisions
under the two sets on the same 1,000 partitions.
At nominal cutoffs, the two banks disagreed on 6.5\% of partitions for
single-order $F_W$, 1.3\% for $p_{\rm ord}$ and 0.7\% for $p_{\rm both}$.
At a common empirical size of 5\% in each bank, disagreement occurred on
58, 22 and 6 partitions, respectively.

For the observed case--control comparison, using the original file row
identifiers to establish the initial order gives
$p_{\rm ord}=7.94\times10^{-27}$ and
$p_{\rm both}=2p_F=5.08\times10^{-56}$ on the log CPM scale.
Across the 100 archived batches of ten within-group orders, the 5th and
95th percentiles of $\log_{10}p_{\rm ord}$ were $-32.68$ and $-25.03$,
compared with $-40.78$ and $-19.22$ for a single order. These fitted tails
use the heteroscedastic reference distributions. The random-partition
calibration above applies to the experiment within the 62 patients.

\FloatBarrier

\Needspace{8\baselineskip}
\subsection{Sensitivity to trace constraints and tuning choices}\label{sec:s-constraints}
The reference fit for $F_W$ bounds the estimated third traces above and
below. The lower bounds yield nonnegative shifts in the two fitted
chi-square distributions. The upper bounds impose the degrees-of-freedom
limits $\widehat d_T\ge 1$ and $\widehat d_S\ge\min(r_1,r_2)$, where
$r_i$ is the number of reserved contrasts in group $i$.
Table~\ref{tab:s-patient-trace-bounds} gives the effect of the upper
bounds in the whole-blood data. For the lower-bound-only fit in D1
at $p=1000$, adjusted power was 45.62\% along the common spike and
99.73\% in the alternating direction, compared with 48.06\% and 74.22\%
for $F_{n,p}$. All six settings, including the subject-split comparator,
are in \nolinkurl{numtabs/baseline_direction.csv}.

\subsubsection{Sensitivity to the choice of weight and training contrasts}\label{sec:s-sensitivity46}
We varied one element of $F_W$ at a time at $(n_1,n_2,p)=(30,50,500)$.
Writing $g=\hat\xi_+/(1+\hat\xi_+)$, we compared $g$ with the
default $g^2$ and ridge scales $\lambda/2$ and $2\lambda$ with
$\lambda=\tr(M)/p$. For a training fraction $f$ we retained
$2\lfloor f(n_i-1)/2\rfloor$ contrast rows per group. The fractions
$1/4$, $1/3$ and $2/5$ give training ranks $(6,12)$, $(8,16)$ and $(10,18)$,
respectively. We also replaced the lowest complete Fourier pairs by
the same number of highest complete pairs, reserving the alternating
contrast. For each split the reserved projector was recomputed. Its
diagonal equals $r_i/n_i>1/2$ throughout.

Table~\ref{tab:s-sensitivity46} uses Gaussian D1 and equal-correlation D2
from Section~\ref{sec:sim-direction}. For skewed D1, we kept the Gaussian D1 covariances and
directions and applied the symmetric square root of $\Sigma_i$ to
independent $(\chi^2_1-1)/\sqrt{2}$ innovations. All seven variants use
the same independent calibration and evaluation banks.

\begin{table}[!htbp]\centering\small
\captionsetup{width=.92\linewidth}\caption{Sensitivity of the weighted test to the gate, ridge and training contrasts (in \%).}\label{tab:s-sensitivity46}
\begin{tabular*}{.92\linewidth}{@{\extracolsep{\fill}}lrrrrrr@{}}\toprule
 & \multicolumn{2}{c}{Size} & \multicolumn{4}{c}{Size-adjusted power} \\
\cmidrule(lr){2-3}\cmidrule(l){4-7}
Choice & Nominal & Empirical & Linear & Spike & Perpendicular & SD-scaled \\
\midrule
\multicolumn{7}{@{}l}{\textit{D1, Gaussian}} \\
Default & 4.50 & 4.15 & 99.50 & 16.40 & 100.00 & --- \\
Linear gate $g$ & 4.60 & 4.20 & 99.80 & 13.50 & 100.00 & --- \\
$\lambda/2$ & 4.55 & 4.05 & 99.60 & 15.80 & 100.00 & --- \\
$2\lambda$ & 4.90 & 4.45 & 99.20 & 17.15 & 100.00 & --- \\
Training fraction $1/4$ & 4.95 & 4.40 & 98.70 & 17.00 & 100.00 & --- \\
Training fraction $2/5$ & 4.80 & 4.30 & 99.75 & 16.85 & 100.00 & --- \\
High frequencies & 5.45 & 5.95 & 99.15 & 18.70 & 100.00 & --- \\
\midrule
\multicolumn{7}{@{}l}{\textit{D1, standardized $\chi^2_1$}} \\
Default & 4.75 & 4.45 & 99.45 & 13.90 & 100.00 & --- \\
Linear gate $g$ & 4.90 & 4.25 & 99.85 & 11.65 & 100.00 & --- \\
$\lambda/2$ & 4.80 & 4.45 & 99.60 & 13.55 & 100.00 & --- \\
$2\lambda$ & 4.85 & 4.65 & 99.05 & 15.50 & 100.00 & --- \\
Training fraction $1/4$ & 4.85 & 4.35 & 98.40 & 15.00 & 100.00 & --- \\
Training fraction $2/5$ & 4.85 & 4.35 & 99.40 & 14.05 & 100.00 & --- \\
High frequencies & 4.60 & 4.30 & 99.25 & 14.55 & 100.00 & --- \\
\midrule
\multicolumn{7}{@{}l}{\textit{D2, Gaussian, equal correlations}} \\
Default & 5.05 & 4.15 & 26.35 & --- & --- & 25.55 \\
Linear gate $g$ & 4.60 & 4.20 & 28.40 & --- & --- & 27.00 \\
$\lambda/2$ & 5.00 & 4.35 & 27.25 & --- & --- & 26.00 \\
$2\lambda$ & 5.05 & 3.95 & 25.40 & --- & --- & 24.80 \\
Training fraction $1/4$ & 4.85 & 4.95 & 26.75 & --- & --- & 26.40 \\
Training fraction $2/5$ & 4.80 & 4.15 & 29.55 & --- & --- & 28.00 \\
High frequencies & 4.90 & 4.95 & 29.50 & --- & --- & 28.20 \\
\bottomrule\end{tabular*}
\par\smallskip\begin{minipage}{.92\linewidth}\footnotesize Each size or power uses 2,000 evaluation samples. Empirical cutoffs use 2,000 independent null samples. A dash indicates a direction omitted from that design.\end{minipage}
\end{table}

In D1 the linear gate reduces size-adjusted power along the spike by 2.90 percentage
points for Gaussian observations and 2.25 points for skewed observations.
Paired Monte Carlo standard errors are 0.73 and 0.65 points from 1,000
bootstrap resamples of both banks. Every fit rejects all 2,000
perpendicular shifts in both settings. In D2, increasing the training
fraction to $2/5$ raises power in the linear direction by 3.20 points
(standard error 1.13). The nominal sizes range from 4.50\% to 5.45\%
across these 21 design--variant pairs.

\FloatBarrier
\paragraph{Computation time.}
Median times for the original F test and $F_W$ were 0.27 and 1.43 ms
on an $80\times500$ Gaussian D1 matrix and 3.93 and 5.37 ms on the
$86\times15{,}149$ whole-blood log-CPM matrix. On one AMD EPYC 9V74
thread we alternated 100 single-order calls per test after five warm-ups.
Each call formed the subject Gram matrix, fitted the test and evaluated
its tail, using cached basis matrices and projector factorizations.
$F_W$ used adaptive scalar quadrature. The archive records individual
times and software versions.

\Needspace{5\baselineskip}
\phantomsection
\addcontentsline{toc}{section}{References}
{\small\interlinepenalty=10000\relax\setlength{\bibsep}{0pt plus .4pt}
}
\end{document}